\documentclass[11pt]{article}
\usepackage{jheppub}
\usepackage{graphicx}
\usepackage{amsmath,amssymb}
\usepackage{subcaption}
\usepackage{xcolor}
\usepackage{tikz}
\usepackage{array}
\newcommand{\vev}[1]{\langle #1\rangle}
\newcommand{\eps}{\varepsilon}

\newcommand{\cO}{\mathcal O}
\newcommand{\cT}{\mathcal T}
\newcommand{\sqg}{\sqrt{|g|}}
\newcommand{\sqq}{\sqrt{|\gamma|}}
\newcommand{\dd}{\mathrm d}
\makeatletter\gdef\@fpheader{}\makeatother
\let\originaltableofcontents\tableofcontents
\renewcommand{\tableofcontents}{\begingroup\small\originaltableofcontents\endgroup}

\begin{document}

\title{On dynamical boundaries in 3D gravity and holography} 
\author{Nele Callebaut}\author{and Matteo Selle}
\affiliation{Institute for Theoretical Physics, University of Cologne, Z\"ulpicher Stra\ss e 77, 50937 K\"oln, Germany}
\emailAdd{nele.callebaut@thp.uni-koeln.de}
\emailAdd{mselle@thp.uni-koeln.de}
\abstract{We study 3D Einstein gravity with Dirichlet, Neumann or conformal boundary conditions (DBC, NBC or CBC) imposed on timelike or spacelike end-of-the-world branes at finite cutoff, allowing for arbitrary cosmological constant. Rewriting the bulk Hamiltonian constraint as a generalized $T\bar{T}$-like trace flow, we derive brane effective actions with closed-form potential and curvature coupling. For a variety of examples, we demonstrate that the semiclassical NBC and CBC amplitudes are obtained by setting the corresponding DBC theory free. Evaluating the bulk action up to a fluctuating cutoff, we match the potential and curvature coupling of the effective action and show emergent JT and Liouville descriptions in appropriate asymptotic or small-fluctuation limits. Assuming suitable holographic dictionaries for the DBC theories reveals a common holographic interpretation in terms of a $T\bar T$-like deformed CFT set free, or equivalently as (deformed) conformal matter coupled to dilaton gravity. We argue that the gravitational sector originates from the anomalous Weyl behaviour of the seed theory, with related Liouville and JT-like descriptions. Our holographic proposal reproduces known conformal thermodynamics and central charges associated to non-umbilic CBC branes. For umbilic NBC branes, we establish a boundary--brane--bulk triality relating entanglement or pseudo-entropies of $T\bar{T}$-like deformed CFT$_2$, brane Wald entropies and the lengths of bulk geodesic segments. Finally, we propose an island rule for pseudo-entropy and demonstrate its agreement with the corresponding bulk geodesic result in a dS$_3$/CFT$_2$ braneworld setup.}
\maketitle
\clearpage

\section{Introduction}\label{sec:intro}
The asymptotic boundary of AdS plays a special role in
holography. AdS is in this sense a box: there is a timelike conformal 
boundary at infinity where the geometry can be
held fixed as a source, while the bulk metric remains
dynamical. The dual CFT lives on the fixed geometry. 
But a universe with positive or vanishing cosmological
constant has no such timelike asymptotic boundary:
in dS the future boundary is spacelike and lies beyond
the cosmological horizon of a static-patch observer,
while in flat space the asymptotic boundary is null. Correspondingly, holography in these cases is not as established as AdS/CFT. 
	Independent of the bulk cosmological constant, a 
finite subregion of spacetime generally has no rigid boundary: its geometry fluctuates along with the bulk. A putative holographic description of such a region must therefore also include the geometrical boundary degrees of freedom within its dynamical content. It is then natural to expect gravity
to play a role in both the bulk and boundary descriptions.

At first sight, a holographic correspondence between
two gravitational theories may seem less useful than
one relating gravity to a conventional quantum field
theory. Yet a higher-dimensional gravitational
description can geometrize observables and phenomena
that are difficult to access directly in the
lower-dimensional theory. Entanglement islands
\cite{Almheiri:2019hni,Almheiri:2019qdq,Penington:2019kki}
and their realization in braneworld holography provide
a particularly striking example: contributions to the
entropy of Hawking radiation associated with the
non-local encoding of information, which are difficult
to understand from the perspective of semiclassical
gravity in the lower-dimensional spacetime, admit a simple
geometrical description in terms of extremal surfaces
in the higher-dimensional bulk
\cite{Chen:2020uac,Chen:2020hmv}. In this way, holography has come full circle,
offering a route towards resolving the black hole
information paradox that helped motivate it in
the first place.
Can such a relation between gravitational theories
also teach us something fundamental about the interplay between gravity,
thermodynamics and quantum information in cosmological
spacetimes, without being tied to the AdS box?
The question we pursue here is how to formulate a
holographic description of a finite gravitational
region with a dynamical boundary without committing
from the outset to a particular sign of the bulk
cosmological constant.

The idea that a dynamical brane embedded in AdS
admits an effective description in terms of
lower-dimensional gravity has its origins in
braneworld constructions
\cite{Randall:1999ee,Randall:1999vf,Karch:2000ct}.
Their holographic interpretation relates the
physics on the brane to a cutoff CFT coupled to
the induced braneworld gravity
\cite{Gubser:1999vj,Verlinde:1999fy,Giddings:2000mu,
	Arkani-Hamed:2000ijo}. The revival of braneworld holography in the context
of the black hole information paradox has brought
two questions into focus: what precisely is meant
by the cutoff CFT, and what is the effective gravity
theory to which it is coupled?
In particular, while many island calculations in 2d make
use of Jackiw--Teitelboim (JT) gravity on the brane,
one would like to derive both the matter and gravity
sectors from the underlying bulk theory, rather than
postulate them. An important development in understanding the nature
of this cutoff theory came with the holographic
interpretation of the $T\bar T$ deformation
\cite{McGough:2016lol,Kraus:2018xrn}, which relates
a $T\bar T$-deformed CFT$_2$ to AdS$_3$ gravity with
Dirichlet boundary conditions (DBC) at finite cutoff,
and its higher-dimensional generalizations in terms
of $T^2$ deformations
\cite{Taylor:2018xcy,Hartman:2018tkw}. 

In \cite{Callebaut:2025thw}, we established the
connection between these two holographic proposals
by identifying the cutoff CFT of braneworld holography
with a $T^2$-deformed CFT.
The braneworld theory is obtained by promoting the
background metric of the deformed CFT to a dynamical
field, a procedure we refer to as setting the theory
free, adopting the terminology of \cite{Compere:2008us}.
The effective gravitational action on the brane is
then encoded in the metric dependence of the deformed
theory itself. Specializing to three-dimensional bulk gravity, in
\cite{Callebaut:2025thw} we traced the origin of the
induced braneworld gravity to the Weyl anomaly of
the dual CFT$_2$.
For asymptotic branes, the response of the CFT
generating functional to a finite Weyl transformation
is described by the timelike Liouville action, which
acquires the interpretation of a gravitational action
once the Weyl mode is set free.
We thus investigated how this description extends into
the bulk, both by evaluating the gravitational action
up to a fluctuating radial cutoff and by exploiting
the relation between the gravitational Hamiltonian
constraint and a $T\bar T$-like trace flow.
For unit-tension branes in AdS$_3$, this led to a
description of the induced gravity sector in terms
of a $T\bar T$-like deformation of timelike Liouville
gravity.

While Neumann boundary conditions (NBC) leave the
full induced metric on the brane dynamical, conformal
boundary conditions (CBC) provide another way of
introducing gravitational degrees of freedom on the
boundary: the trace of the extrinsic curvature and the conformal class of the induced metric are held fixed, while its Weyl factor is allowed to fluctuate. A related holographic proposal for AdS$_3$ gravity with CBC
in terms of a deformed matter theory coupled to
timelike Liouville theory was developed in
\cite{Allameh:2025gsa}.

In our subsequent work \cite{Callebaut:2026hso},
we extended the setting-free prescription to timelike
branes of arbitrary tension in AdS$_3$, treating NBC
and CBC within a common framework.
The strategy was to derive the generating functional
of the Dirichlet theory by solving the $T\bar T$-like
trace flow in a derivative expansion, obtaining the
potential and curvature coupling in closed form,
without requiring an asymptotic or small-fluctuation
expansion.
Upon setting the relevant geometrical degrees of
freedom free, this functional acquires the interpretation
of an effective action for the dynamical brane.
We further investigated how the effective brane theory
can be decomposed into a matter sector and a gravity
sector, allowing for different choices as to where
the deformation contributions are incorporated.
In particular, the description in terms of a
$T\bar T$-deformed CFT coupled to $T\bar T$-like
deformed Liouville gravity extends the Liouville
description of the integrated Weyl anomaly to finite
cutoff. An important motivation for this construction was
to formulate an island calculation in which neither
the matter sector nor the induced gravity sector
is introduced by hand, and which does not require
the brane to be close to the asymptotic boundary.
In \cite{Callebaut:2026hso}, we achieved this for
an AdS/bCFT braneworld setup, finding agreement
between the island rule applied to the derived
effective brane theory and the corresponding
Ryu--Takayanagi calculation at finite cutoff.
Along the way, we obtained a Wald entropy
interpretation of $T\bar T$-deformed entanglement
entropy on the brane.

In the present work, we revisit and generalize much
of the construction of \cite{Callebaut:2026hso}
without restricting the sign of the bulk cosmological
constant or the signature of the brane.
While the setting-free prescription was originally
formulated for AdS gravity in arbitrary dimensions,
here we restrict our analysis to three-dimensional
Einstein gravity, where the holographic interpretation
of finite-cutoff deformations is best developed
and the relation between the Weyl response of the
boundary theory and induced gravity is particularly
explicit.
We consider both timelike and spacelike
end-of-the-world (EOW) branes and treat NBC and CBC
within a common framework. The crucial observation underlying this extension
is that the relation between the $T\bar T$ operator
and the Hamiltonian formulation of Einstein gravity
is not specific to AdS/CFT.
For either signature of the brane and any value of
the bulk cosmological constant, the Hamiltonian
constraint can be expressed as a generalized
$T\bar T$-like trace flow for the stress tensor
associated with the gravitational Dirichlet
functional at finite cutoff. This broader applicability is already apparent in
the framework of $T\bar T+\Lambda$ deformations
\cite{Gorbenko:2018oov,Lewkowycz:2019xse,
	Shyam:2021ciy,Coleman:2021nor,Torroba:2022jrk,
	Batra:2024kjl}.
The generalized trace flow thus provides a common
gravitational starting point for extending the
strategy of \cite{Callebaut:2026hso}
to de Sitter and flat spacetimes, and for investigating
which features of the effective brane theory and
its holographic interpretation persist beyond
the AdS setting.

It is important to distinguish this gravitational
construction from its holographic interpretation.
The former relies on the Hamiltonian formulation
of Einstein gravity and can be developed without
assuming the existence of a dual CFT.
The latter requires a holographic dictionary for
the underlying Dirichlet theory, before promoting
its background geometry to a dynamical field.
Depending on the bulk cosmological constant and the
signature of the brane, we draw on the dictionaries
provided or suggested by AdS/CFT, dS/CFT
\cite{Strominger:2001pn}, dS/dS
\cite{Alishahiha:2004md}, Cauchy slice holography
\cite{WallAraujo-Regado:2022gvw} and proposals for
flat-space holography
\cite{Bagchi:2012xr,Duval:2014uva,Hartong:2015usd,
	Bagchi:2022emh,Donnay:2022aba,Nguyen:2025zhg,
	Ruzziconi:2026bix}.
Although these proposals differ considerably in
their interpretation of the boundary theory and
its undeformed seed, the generalized $T\bar T$-like
trace flow provides a common structure through
which we can study their extensions to dynamical
boundaries.

\paragraph{Overview of results} 

The expected gravitational interpretation of the boundary theory in 3D gravity with NBC and CBC suggests an ansatz for the boundary functional (or bulk on-shell action) of the form of a dilaton gravity theory \eqref{eq:ansatz}. 
With this ansatz,  we set out to solve  the bulk Hamiltonian constraint equation or $T\bar T$-like trace flow equation \eqref{eq:weyl-flow} in section \ref{sec:flow}. We use a derivative expansion and obtain the potential \eqref{eq:V} and curvature coupling \eqref{eq:Dgeneral} in closed form, as well as contributions to the higher-derivative and
non-local sectors. 

The resulting functional \eqref{eq:eff} acquires
the interpretation of an effective brane action
upon setting the relevant geometrical degrees of
freedom free according to our NBC/CBC prescription
\eqref{eq:setfree}. 
In section \ref{sec:settingfree}, we demonstrate
that this prescription reproduces the semiclassical
gravitational amplitudes \eqref{eq:boundary-qplus-amplitudes}
for a variety of umbilic branes with constant Weyl
factor, represented in figures \ref{fig:ads-timelike}-\ref{fig:flat}, by direct comparison with the corresponding
on-shell bulk actions \eqref{eq:onshell-universal}.

In section \ref{sec:fluct}, we derive the brane
effective action from a complementary bulk
perspective, which is the more common approach in braneworld literature, by evaluating the gravitational 
action up to a fluctuating cutoff \eqref{eq:bulk-fluct}.
Besides matching the potential and curvature
coupling obtained from the trace flow, we identify
asymptotic descriptions in terms of Liouville
gravity for timelike branes in AdS$_3$ and
spacelike branes in dS$_3$ \eqref{eq:asyLioufluct},
and JT gravity for curved branes in flat bulk
\eqref{eq:flatJTasymptotic}.
At finite cutoff, we obtain JT and Liouville
descriptions \eqref{eq:bulk-small-JT} and
\eqref{eq:bulk-small-Liouville} at linear and
quadratic order, respectively, in fluctuations
around constant-cutoff NBC/CBC saddles with nonzero
tension, for either brane signature and all signs
of the bulk cosmological constant.

In section \ref{sec:holo}, assuming the appropriate
Dirichlet dictionaries, we develop the holographic
interpretation of these gravitational results in
terms of a $T\bar{T}$-like deformed CFT set free
\eqref{eq:holographicsetfree}.
We recover the asymptotic Liouville and JT-type
descriptions \eqref{eq:liouville} and
\eqref{eq:flatWeylJT} from the Weyl response of the
boundary functional and investigate how the
finite-cutoff boundary theory can be organized
in terms of (deformed) conformal matter coupled
to dilaton gravity.
Different choices of matter sector give rise to
different gravitational actions, providing
complementary descriptions of the same
boundary theory set free
\eqref{eq:TTlikeLiouvillesplit},
\eqref{eq:dSgravity} and \eqref{eq:undeformed-gravity}.

As an important application in which non-local
contributions to the boundary functional play
an essential role, we study globally identified
geometries in section \ref{sec:spectrum}.
We derive the cylinder energy spectrum and torus generating
functionals from the generalized trace flow and reproduce known
CBC amplitudes \eqref{eq:acbcth}--\eqref{eq:acbcsp}
and conformal thermodynamics, including the CBC
central charge \eqref{eq:spectrumceffpartition}
and Cardy-like entropy \eqref{eq:SconfCardy}, by
setting the corresponding $T\bar{T}$-like deformed CFT free.
This provides a test of our prescription beyond
the class of umbilic branes considered previously.

In section \ref{sec:entanglement},
we extend the entanglement considerations of
\cite{Callebaut:2026hso} to establish a
boundary--brane--bulk triality \eqref{eq:waldunified}
relating the local contributions to entanglement
or pseudo-entropies of $T\bar T$-like deformed
CFT$_2$, brane Wald entropies and bulk geodesic
lengths, with the results summarized in
Table \ref{tab:waldexamples}.
Finally, we propose an island rule for pseudo-entropy and demonstrate its
agreement in \eqref{eq:dsislandbulkmatch} with the corresponding bulk geodesic
calculation in a
dS$_3$/CFT$_2$ braneworld setup.

\section{Brane effective action from a $T\bar{T}$-like flow}\label{sec:flow}
We consider three-dimensional Lorentzian manifolds $\mathcal{M}$ with bulk cosmological constant $\Lambda$, whose boundary includes a non-null end-of-the-world (EOW) brane. We set the (A)dS$_3$ curvature radius to unity and adopt the conventions
\begin{equation}\label{eq:signs}
 n^Mn_M=\eps=\pm1,\qquad \Lambda\in \{-1,0,+1\},
\end{equation}
with the unit normal $n^M$ pointing towards the portion of the bulk excised by the brane, such that $\eps=+1$ corresponds to a timelike brane and $\eps=-1$ to a spacelike brane. The total gravitational action consists of an Einstein--Hilbert term and a boundary term for the brane, which includes the Gibbons--Hawking term and a tension contribution:
\begin{equation}\label{eq:action}
 S_{tot}[G]=\frac1{2\kappa}\int_{\mathcal M} d^3X\sqrt{-G}(R_G-2\Lambda)
 +\frac{\eps}{\kappa}\int_{EOW} d^2x\sqg\,(K-T_0).
\end{equation}
Here $G_{MN}$ and $g_{\mu\nu}$ denote the bulk and induced brane metrics, with Ricci scalars $R_G$ and $R$, respectively. We use capital Latin indices for the bulk coordinates $X^M$ and Greek indices for the brane coordinates $x^\mu$. The extrinsic curvature on the brane is defined as $K_{\mu\nu}=\tfrac12\mathcal L_n g_{\mu\nu}$, with $K=g^{\mu\nu}K_{\mu\nu}$ its trace. The brane tension is denoted by $T_0$, and $\kappa=8\pi G$, where $G$ is the three-dimensional Newton constant.
Throughout, we disregard 1-dimensional boundary-of-boundary terms (such as corner terms associated with potential intersections of the brane with other boundaries). The on-shell variation  of the total gravitational action \eqref{eq:action} is
\begin{equation}\label{eq:variation}
 \delta S_{tot}\big|_{EOM}=-\frac{\eps}{2\kappa}\int_{EOW} d^2x\sqg\,
 (K^{\mu\nu}-Kg^{\mu\nu}+T_0g^{\mu\nu})\delta g_{\mu\nu}.
\end{equation}
Initially, we impose Dirichlet boundary conditions at the EOW brane, fixing the brane's metric: $\delta g_{\mu\nu}=0$ (DBC). The corresponding gravitational path integral, weighted by the total action \eqref{eq:action}, defines the following functional of the fixed boundary data $g$:
\begin{equation}\label{eq:Dirichlet}
 \mathcal A_D(g)=e^{iW[g]}=
 \int_{G|_{EOW}=g}\mathcal DG\,e^{iS_{tot}[G]}.
\end{equation}
Depending on the brane's signature, this functional corresponds to a gravitational partition function $\mathcal{A}_D(g)\equiv Z_{D}(g)$ ($\eps=1$) (in loose holographic terminology applying also for Lorentzian signature) or to a universe wavefunctional $\mathcal{A}_D(g)\equiv \Psi_{D}(g)$ ($\eps=-1$). Whenever a holographic dictionary is available, $W[g]$ denotes the generating functional of connected correlators of the corresponding boundary theory.\footnote{We denote the field dependencies of generating functionals with square brackets, although these fields are initially fixed by DBC. They will be promoted to dynamical fields by setting the boundary theory free in section \ref{sec:settingfree}, such that $W[g]$ will take on the role of an effective action. Otherwise, parametric dependence of partition functions or wavefunctions is denoted by round brackets.}
In the semiclassical limit, we have
\begin{equation}\label{eq:Wsemiclassical}
 W[g]=S_{tot}[G^\star]\equiv S_{tot}(g),
\end{equation}
with $G^\star$ a solution to the bulk Einstein equations with the specified boundary data $g$. We restrict to this limit throughout and omit the star notation on the on-shell bulk metric.

\subsection{From Hamilton--Jacobi to a $T\bar T$-like flow}\label{subsec:fromhamilton}
The contracted Gauss-Codazzi equation on a vacuum solution gives the Hamiltonian constraint
\begin{equation}\label{eq:gauss}
	\eps R+K_{\mu\nu}K^{\mu\nu}-K^2-2\eps\Lambda=0.
\end{equation}
It constrains the bulk evolution on spacelike slices ($\varepsilon=-1$) along a timelike direction or on timelike slices ($\varepsilon=1$) along a spacelike direction.
In terms of the Brown--York tensor \cite{Brown:1992br} evaluated at the brane,
\begin{equation}\label{eq:BY}
 T^{BY}_{\mu\nu}=-\frac{4\pi}{\sqg}\frac{\delta S_{tot}}{\delta g^{\mu\nu}}
 =-\frac{\eps}{4G}(K_{\mu\nu}-Kg_{\mu\nu}+T_0g_{\mu\nu}),
\end{equation}
it takes the form of a Hamilton--Jacobi equation for the on-shell gravitational action,
\begin{equation}\label{eq:HJBY}
 T_0T^{\mu\nu}_{BY}g_{\mu\nu}
 =\frac{R}{8G}-\frac{\eps T_0^2+\Lambda}{4G}
 +2\eps G\left(T^{\mu\nu}_{BY}T^{\alpha\beta}_{BY}g_{\alpha\mu}g_{\beta\nu}
 -(T^{\mu\nu}_{BY}g_{\mu\nu})^2\right),
\end{equation}
constraining the dependence of $S_{tot}(g)$ on the fixed boundary data $g$. Using \eqref{eq:Wsemiclassical}, we introduce the boundary stress tensor:
\begin{equation}\label{eq:boundaryT}
 \vev{\cT_{\mu\nu}}=\frac{4\pi}{\sqg}\frac{\delta W[g]}{\delta g^{\mu\nu}}
 =-T^{BY}_{\mu\nu}.
\end{equation}
The Hamilton--Jacobi equation \eqref{eq:HJBY} can thus be rewritten as a generalized $T\bar{T}$-trace flow for the boundary stress tensor
\begin{equation}\label{eq:trace-general}
 \boxed{T_0\vev{\cT^\mu{}_{\mu}}=-\frac c{12}R
 +\frac c6(\eps T_0^2+\Lambda)
 +t\vev{\cO_{\cT\bar{\cT}}}}
\end{equation}
where we identified the following parameters and operator\footnote{Indices on $\mathcal{T}_{\mu\nu}$ are raised with $g^{\mu\nu}$.}
\begin{equation}\label{eq:coupling}
 c=\frac3{2G},\qquad t=-2\eps G=-\frac{3\eps}{c},\qquad
 \cO_{\cT\bar{\cT}}=\cT_{\mu\nu}\cT^{\mu\nu}-(\cT^\mu{}_{\mu})^2.
\end{equation}
Here $\mathcal O_{\mathcal T\bar{\mathcal T}}$ denotes the composite $T\bar T$ operator of \cite{Zamolodchikov:2004ce,Smirnov:2016lqw,Cavaglia:2016oda}.\footnote{Its expectation value factorizes exactly in translationally invariant states on flat backgrounds, i.e. $\langle \cO_{\cT\bar{\cT}}\rangle =\langle \cT_{\mu\nu}\rangle \langle \cT^{\mu\nu}\rangle -\langle \cT^\mu{}_{\mu} \rangle^2$. On general curved backgrounds and for states admitting a semiclassical holographic description, factorization holds in the semi-classical limit. We therefore assume its factorized form throughout.} For timelike EOW branes in AdS$_3$ with unit tension ($\Lambda=-1$, $\eps=1$, $T_0=1$), the simplified trace flow $\vev{\cT^\mu{}_{\mu}}=-\frac c{12}R
+t\vev{\cO_{\cT\bar{\cT}}}$ reveals a holographic duality between the gravitational theory and a $T\bar{T}$ deformation of the holographic CFT$_2$ \cite{McGough:2016lol}, with Brown-Henneaux central charge $c=3/2G$ \cite{Brown:1986nw}. In this case, the tension term becomes the Balasubramanian-Kraus counterterm for holographic renormalization \cite{Balasubramanian:1999re}. The extension to arbitrary tension for ($\Lambda=-1$, $\eps=1$) was already developed in \cite{Callebaut:2026hso}. For general $(\Lambda,\varepsilon,T_0)$, the additional potential term $\frac{c}{6}(\eps T_0^2+\Lambda)$ on the r.h.s. of \eqref{eq:trace-general} is reminiscent of the $T\bar T+\Lambda$ deformation of \cite{Gorbenko:2018oov}. However, here the potential depends also on the brane tension and signature, in addition to the bulk cosmological constant.\footnote{When $K_{\mu\nu}=T_0g_{\mu\nu}$, as required by pure-tension NBC saddles,
the combination that appears in the potential will take on the physical interpretation of intrinsic brane curvature, $\eps T_0^2+\Lambda=R/2$.} 
The overall factor $T_0$ multiplying the trace on the l.h.s. of \eqref{eq:trace-general} is another departure from the usual $T\bar T$ flow. A similar multiplicative factor arises from 
matter counterterms for additional bulk scalars in the finite-cutoff deformation of \cite{Callebaut:2025uye}.

We write the induced metric on the brane in conformal gauge
\begin{equation}\label{eq:conformal}
 \boxed{g_{\mu\nu}(x)=e^{\Phi(x)}\gamma_{\mu\nu}(x)}
\end{equation}
in terms of a reference metric $\gamma$ and a Weyl factor $\Phi$. For convenience, we choose a reference geometry with constant curvature
\begin{equation}
	R_\gamma=2k, \qquad \qquad k\in \{-1,0,1\}.
\end{equation}
The sign of $k$, together with the brane signature $\varepsilon$, specifies the local reference geometry, as summarized in Table \ref{tab:reference-geometries}.
\begin{table}[t]
	\centering
	\small
	\renewcommand{\arraystretch}{1.2}
	\setlength{\extrarowheight}{2pt}
	\setlength{\tabcolsep}{6pt}
	\begin{tabular}{|c|c|c|c|}
		\cline{2-4}
		\multicolumn{1}{c|}{}
		& $k=+1$ & $k=0$ & $k=-1$ \\
		\hline
		$\eps=+1$
		& $dS_2$ & $\mathrm{Mink}_2$ & $AdS_2$ \\
		\hline
		$\eps=-1$
		& $S_2$ & $E_2$ & $H_2$ \\
		\hline
	\end{tabular}
	\caption{Maximally symmetric reference geometries $\gamma$, classified
		by the brane signature $\eps$ and intrinsic curvature sign $k$.}
	\label{tab:reference-geometries}
\end{table}
The table does not specify
global identifications. For example, suitable periodic
identifications of the flat reference metric (or their analytic continuation) give cylinders
or tori.\footnote{A Euclidean cylinder with periodic Euclidean time, or a torus, may describe a thermal preparation after Wick rotation of a timelike brane. These geometries may also be used directly as spacelike reference metrics, with a different physical interpretation.} 
We will consider non-trivial global identifications in section \ref{sec:spectrum}. 
Note that the full induced metric
$g_{\mu\nu}=e^\Phi\gamma_{\mu\nu}$ need not have constant
curvature when $\Phi$ varies, since no restriction to constant $\Phi$ is imposed. We define the stress tensor with respect to the reference metric\footnote{The full functional $W[g]$, including its non-local contributions, depends on $g=e^\Phi\gamma$. For either signature, $\sqrt{|g|}=e^\Phi\sqrt{|\gamma|}$ and
	\[
	\delta W=\frac1{4\pi}\int\!\dd^2x\sqq
	\left(\vev{\cT_{\mu\nu}}\delta\gamma^{\mu\nu}
	-\vev{\cT_{\mu\nu}}\gamma^{\mu\nu}\delta\Phi\right).
	\]
	Consequently \eqref{eq:referenceT} holds and
	$\vev{T_{\mu\nu}}\gamma^{\mu\nu}=-4\pi\delta W/(\sqq\,\delta\Phi)$.
	Note that this identity applies to the full functional, including both local and non-local contributions.
}
\begin{equation}\label{eq:referenceT}
 \vev{T_{\mu\nu}}=\frac{4\pi}{\sqq}
 \frac{\delta W[\gamma,\Phi]}{\delta\gamma^{\mu\nu}}
 =\vev{\cT_{\mu\nu}}.
\end{equation}
Indices on $T_{\mu\nu}$ are raised and lowered with $\gamma$, rather than $g$ as for $\mathcal{T}_{\mu\nu}$.
In terms of the reference stress-tensor, the generalized $T\bar{T}$-trace flow equation \eqref{eq:trace-general} takes the form
\begin{equation}\label{eq:weyl-flow}
 \boxed{\begin{aligned}
 T_0\vev{T_{\mu\nu}\gamma^{\mu\nu}}={}&-\frac c{12}(R_\gamma-\Box\Phi)
 +\frac c6e^\Phi(\eps T_0^2+\Lambda)\\
 &+t e^{-\Phi}\vev{T_{\mu\nu}T_{\alpha\beta}
 \gamma^{\mu\alpha}\gamma^{\nu\beta}-(T_{\mu\nu}\gamma^{\mu\nu})^2}
 \end{aligned}}
\end{equation}
Here we used that \eqref{eq:conformal} implies $\sqg R=\sqq(R_\gamma-\Box\Phi)$, with $\Box=\gamma^{\mu\nu}\nabla_\mu\nabla_\nu$. As in \cite{Callebaut:2025thw,Callebaut:2026hso}, we call \eqref{eq:weyl-flow} a (generalized) $T\bar T$-\emph{like} trace flow, to emphasize that the effective deformation coupling is rescaled by a position-dependent Weyl factor, i.e. $t\to t e^{-\Phi(x)}$.

\subsection{Integrating the trace flow}\label{subsec:solving}
We now employ the strategy of \cite{Callebaut:2026hso} to determine the functional form for the local sector of the generating functional $W[\gamma,\Phi]=W_{loc}[\gamma,\Phi]+W_{nonloc}[\gamma,\Phi]$, starting from the derivative expansion ansatz
\begin{equation}\label{eq:ansatz}
 W_{loc}[\gamma,\Phi]=\frac c{48\pi}\int\! d^2x\sqq
 \left[D(\Phi)R_\gamma+\frac12E(\Phi)(\nabla\Phi)^2+V(\Phi)\right]
 +\text{higher derivatives}.
\end{equation}
The first, second and third terms in square brackets are respectively the curvature-coupling, the Weyl kinetic term and the potential. The first two terms contain two spacetime derivatives each, while the potential contains none. The remaining higher derivative terms include four or more spacetime derivatives. At lowest order in derivatives, the corresponding local stress tensor is $\vev{T_{\mu\nu}}=-cV\gamma_{\mu\nu}/24+\text{derivatives}$. 
Substitution of the expression of $\vev{T_{\mu\nu}}$ in \eqref{eq:weyl-flow}, with $R_{\gamma}=2k$, gives the local trace flow at zero derivatives of the Weyl factor 
\begin{equation}\label{eq:quadratic}
 -T_0V=-2k+2e^\Phi(\eps T_0^2+\Lambda)
 +\frac{\eps}{8}e^{-\Phi}V^2.
\end{equation}
The solution to this quadratic equation is given by
\begin{equation}\label{eq:V}
	V(\Phi)=4\eps e^\Phi(F(\Phi)-T_0),
\end{equation}
with two branches for the functional $F(\Phi)$,
\begin{equation}\label{eq:F}
	F(\Phi)=\pm\sqrt{\eps(k e^{-\Phi}-\Lambda)}.
\end{equation}
Reality requires $\varepsilon k e^{-\Phi}\ge\varepsilon \Lambda$. In the following, we
restrict to the positive sign unless otherwise stated.\footnote{ Switching between the two branches corresponds to reversing the retained side of the brane. As we will see, the positive sign reproduces the Weyl anomaly in the known AdS/CFT and dS/CFT asymptotic limits.} The local stress tensor through two derivatives is
\begin{align}\label{eq:localstress}
 \vev{T_{\mu\nu}}=\frac c{12}\Bigg[&\frac12E(\Phi)\nabla_\mu\Phi\nabla_\nu\Phi
 -\frac12\gamma_{\mu\nu}\big(\tfrac12E(\Phi)(\nabla\Phi)^2+V(\Phi)\big)\nonumber\\
 &+\gamma_{\mu\nu}\Box D(\Phi)-\nabla_\mu\nabla_\nu D(\Phi)\Bigg]
 +\text{higher derivatives}.
\end{align}
Inserting this stress tensor and the solution \eqref{eq:V} for $V(\Phi)$ in the trace flow yields
\begin{equation}\label{eq:Dprime}
 \Box\Phi=F(\Phi)\Box D(\Phi)+\text{non-local contributions}
 +\text{higher derivatives}.
\end{equation}
Matching the $\Box\Phi$ coefficients sets 
$D'(\Phi)=1/F(\Phi)$ whenever $F(\Phi)\neq 0$. The additional $D''(\Phi)(\nabla\Phi)^2$ term requires a non-local contribution, to which we will come back shortly. The details of the trace flow at second order in derivatives are discussed in appendix \ref{app:derivative}.
The solution for the curvature coupling function is given by
\begin{equation}\label{eq:Dgeneral}
 F(\Phi)\neq 0: \qquad D(\Phi)=D_0+\int^\Phi\frac{\dd u}{F(u)}.
\end{equation}
The potential and curvature coupling are thus obtained in closed form. Together, these give
\begin{equation}\label{eq:eff}
 \boxed{\begin{aligned}
 W[\gamma,\Phi]=\frac c{48\pi}\int\!\dd^2x\sqq
 \Big[D(\Phi)R_\gamma+4\eps e^\Phi(F(\Phi)-T_0)\Big]\\
 +\text{derivatives and non-local terms}.
 \end{aligned}}
\end{equation}
We now spell out the solution for $D(\Phi)$, given by \eqref{eq:Dgeneral} with \eqref{eq:F}, for various $(\Lambda,\varepsilon,k)$ cases.\footnote{The following curvature couplings correspond to the positive branch $F>0$, unless otherwise stated. For the remaining cases, the negative branch $F<0$ simply corresponds to a flip of overall sign on the curvature coupling function (up to constant shifts that can be repackaged into $D_0$).} We already make a choice of integration constant $D_0$, which will be justified by the bulk comparison of section \ref{sec:geometries}. For the cases with $\eps\Lambda=-1$, i.e.~timelike branes in AdS$_3$ and spacelike branes in dS$_3$, we have the general logarithmic expression
\begin{equation}\label{eq:Dlogfixed}
	\eps\Lambda=-1: \qquad D(\Phi)=2\log\left(\frac{e^{\Phi/2}+\sqrt{e^\Phi+\eps k}}{2-k^2}\right),
\end{equation}
or equivalently
\begin{equation}\label{eq:Dqplus}
 	\eps\Lambda=-1: \qquad D(\Phi)=\begin{cases}
 2\sinh^{-1}
 \!\left(e^{\Phi/2}\right),&\qquad (\eps k=1),\\[2mm]
 \displaystyle\Phi,&\qquad (k=0),\\[2mm]
 2\cosh^{-1}
 \!\left(e^{\Phi/2}\right),&\qquad (\eps k=-1).
 \end{cases}
\end{equation}
When $\eps k=-1$, reality of $F(\Phi)$ requires $\Phi>0$.

In the cases with $\eps\Lambda=1$, i.e.~spacelike branes in $AdS_3$ and timelike branes in $dS_3$, reality of $F(\Phi)$ requires $\eps k=1$ and $\Phi < 0$. The corresponding results are
\begin{equation}
	\varepsilon \Lambda=1: \qquad D(\Phi)=
	\begin{cases}
		2 \sin^{-1}
		\!\left(e^{\Phi/2}\right),
		&\qquad (\varepsilon k=1),\\[8pt]
		2\cos^{-1}
		\!\left(e^{\Phi/2}\right),
		&\qquad (\varepsilon k=1,  F(\Phi)<0).
	\end{cases}
\end{equation}
As we will see, the two expressions describe different choices of retained region.

For a flat bulk ($\Lambda=0$) and $\eps k=1$, we have
\begin{equation}\label{eq:Dflat}
 \Lambda=0: \qquad D(\Phi)=2e^{\Phi/2},\qquad \qquad  (\eps k=1).
\end{equation}
If $\Lambda=k=0$, then $F(\Phi)=0$ and \eqref{eq:Dgeneral} cannot be used. In this case, the solution for the potential takes the form $V(\Phi)=-4\eps T_0e^\Phi$. An arbitrary constant curvature coupling $D(\Phi)=D_0$ is compatible with constant-Weyl factor branes, but it does not solve the general two-derivative trace flow for arbitrary $\Phi(x)$.  

Determining the terms involving derivatives of $\Phi$ in \eqref{eq:ansatz} demands more information. While at second derivative order the trace flow still leaves $E(\Phi)$ undetermined, it requires the following non-local contribution
\begin{equation}\label{eq:nonlocal-main}
 W_{nonloc}\supset-\frac c{48\pi}\int\!\dd^2x\sqq\,
 D''(\Phi)(\nabla\Phi)^2\Box^{-1}R_\gamma,
 \qquad D''(\Phi)=\frac{\eps k e^{-\Phi}}{2F(\Phi)^3}.
\end{equation}
This coefficient follows for either sign of $F(\Phi)$, provided $F(\Phi)\ne0$.  Appendix \ref{app:derivative} justifies the need for this non-local term by determining its contribution to the two-derivative trace flow from its localized form. Still in appendix \ref{app:derivative}, we derive
a contribution to the local four-derivative
sector obtained from the two-derivative
local stress tensor \eqref{eq:localstress}.
Although this does not constitute the full
four-derivative result, for timelike branes in
AdS$_3$ and spacelike branes in dS$_3$, i.e.
$\varepsilon\Lambda=-1$, it is sufficient to
determine the leading asymptotic behaviour
of the local higher-derivative sector.
To see this, we introduce the shifted Weyl mode $\sigma$ and the constant cutoff parameter $\epsilon$ as follows
\begin{equation} \label{eq:Phisigmaeps}
	\Phi(x)=\sigma(x)-2\log\epsilon,
\end{equation} 
allowing us to study the asymptotic large-$\Phi$ ($\epsilon \rightarrow 0$) behaviour without restricting to constant Weyl factor. For the $\eps \Lambda=-1$ cases, whose reality condition admits this asymptotic limit, we assume the $\epsilon \rightarrow 0$ behaviour\footnote{From the gravitational perspective, this assumption is justified by the bulk comparison of sections \ref{sec:geometries} and \ref{sec:fluct} and is associated to the asymptotic timelike or spacelike structures of AdS$_3$ and dS$_3$ respectively. From the holographic perspective, discussed in section \ref{sec:holo}, it is tied to the holographic renormalization of the asymptotic CFT in (A)dS/CFT and to the Liouville description of its integrated Weyl anomaly.}
\begin{equation}
	\varepsilon \Lambda=-1: \qquad
	T_0=1+O(\epsilon^2),\qquad E(\Phi)=1+O(\epsilon^2). \label{T0Easycurved}
\end{equation}
The resulting leading local higher-derivative contribution
is of order $\mathcal{O}(\epsilon^2)$,
contains four derivatives, and takes the form
\begin{align}\label{eq:fourderivative}
 \varepsilon \Lambda=-1: \qquad \text{higher derivatives in }W_{loc}=-\frac{\eps c}{48\pi}&\int\!\dd^2x\sqq\,
 \frac{e^{-\Phi}}{32}\Big[(\nabla\Phi)^4
 -4\Box\Phi(\nabla\Phi)^2\nonumber\\
 &-8R_{\mu\nu}[\gamma]\nabla^\mu\Phi\nabla^\nu\Phi\Big]+O(e^{-2\Phi}).
\end{align}
The feedback from the stress tensor generated by these four-derivative terms and by the explicit non-local contribution \eqref{eq:nonlocal-main} is subleading in this asymptotic expansion. 
The trace flow \eqref{eq:weyl-flow}, together with
the asymptotics \eqref{T0Easycurved}, implies recursively
that terms at order $\mathcal{O}(\epsilon^{2n})$
contain at most $2+2n$ derivatives. In other words, each successive order in the asymptotic expansion
allows for two additional derivatives. 

Flat bulk with $\Lambda=0$, $k=\eps$ also admits a real
large-$\Phi$ limit, but in this case the asymptotics are qualitatively different. We assume the following $\epsilon \rightarrow 0$ behaviour\footnote{The given asymptotic behaviour is related to the asymptotic structure of null infinity and is justified by the bulk comparison of sections \ref{sec:geometries} and \ref{sec:fluct}.}
\begin{equation}
 \Lambda=0, \; k=\varepsilon: \qquad
 T_0\sim \mathcal{O}(\epsilon),\qquad E(\Phi) = e^{\Phi/2}+\mathcal O(1)=\frac{e^{\sigma/2}}{\epsilon}+O(1). \label{T0Easyflat}
\end{equation}
The contribution derived in appendix
\ref{app:derivative} then gives the power-counting estimate
\begin{align}\label{eq:fourderivativeflatasym}
	&\Lambda=0, \; k=\varepsilon: \qquad \text{higher derivatives in }W_{loc}
	\sim \frac{\eps c}{192\pi T_0}
	\int\!\dd^2x\sqq \Bigg[
	R_{\mu\nu}[\gamma]\nabla^\mu\Phi\nabla^\nu\Phi
	\nonumber\\
	&+\frac12(\nabla\Phi)^2\Box\Phi
	+\frac18(\nabla\Phi)^4+\text{remaining 4 derivatives + 6 or more derivatives}
	\Bigg]+\mathcal O(1).
\end{align}
In this case, the asymptotically leading contribution to the higher derivative sector at fixed finite $\sigma$ is of order $\mathcal{O}(1/\epsilon)$ and can contain contributions at all orders in derivatives, as follows recursively from the trace flow
\eqref{eq:weyl-flow} and the assumed asymptotics
\eqref{T0Easyflat}.
The indicated four derivative terms are the ones generated by the two-derivative local-stress tensor \eqref{eq:localstress} through the auxiliary prescription described in appendix
\ref{app:derivative}.
Additional four-derivative terms at the same asymptotic order are produced by the stress-tensor contribution from $W_{loc}^{(4)}$ and from the non-local term \eqref{eq:nonlocal-main}.

The remaining $\eps\Lambda=1$ cases do not
admit a real $\Phi\to\infty$ limit.
The exact potential and curvature coupling in \eqref{eq:eff} nevertheless
suffice to discuss all constant-$\Phi$ saddles considered in the next section.

\section{Setting the brane free for NBC and CBC}\label{sec:settingfree}
Having considered the boundary functional $W[g]$ defined by the gravitational path integral with Dirichlet boundary conditions (DBC) at the EOW brane, we now ask how imposing Neumann (NBC) or conformal boundary conditions (CBC) at the brane is reflected on the boundary side. Writing $g=e^\Phi\gamma$, the variation of the brane's metric decomposes as $\delta g=e^\Phi\delta\gamma+g\delta\Phi$, while the on-shell variation \eqref{eq:variation} of the gravitational action becomes
\begin{align}\label{eq:splitvariation}
 \delta S_{tot}\big|_{EOM}={}&-\frac{\eps}{2\kappa}\int\!\dd^2x\sqg\,e^\Phi
 (K^{\mu\nu}-Kg^{\mu\nu}+T_0g^{\mu\nu})\delta\gamma_{\mu\nu}\nonumber\\
 &+\frac{\eps}{2\kappa}\int\!\dd^2x\sqg\,(K-2T_0)\delta\Phi.
\end{align}
This conformal-gauge notation is helpful in distinguishing the full NBC metric variation from the CBC Weyl variation. We denote the gravitational path integral with NBC at the brane by
\begin{equation}\label{eq:NBCpath}
 \mathcal A_{\text{NBC}}=\int_{\text{NBC}}\mathcal DG\,e^{iS_{tot}[G]},
 \qquad \text{NBC}: \;\; K_{\mu\nu}-Kg_{\mu\nu}+T_0g_{\mu\nu}=0.
\end{equation}
This NBC equation, for a pure-tension brane in vacuum Einstein gravity, sets the extrinsic curvature to $K_{\mu\nu}=T_0g_{\mu\nu}$.
In other words, the phase space of branes satisfying NBC is restricted to umbilic branes, i.e. satisfying $K_{\mu\nu}=\frac{1}{2}Kg_{\mu\nu}$. On a semi-classical bulk saddle, the momentum constraint $\nabla^\mu(K_{\mu\nu}-Kg_{\mu\nu})=0$ then requires a constant tension $\partial_\nu T_0=0$, while the Hamiltonian constraint further restricts the phase space to branes of constant curvature  
\begin{equation}\label{eq:Rg}
	R=2(\eps T_0^2+\Lambda).
\end{equation}
A non-constant brane tension or intrinsic curvature requires additional brane or bulk matter contributions \cite{Fujita:2011fp}. 

On the other hand, conformal boundary conditions 
fix the brane's conformal class $\gamma$ and the trace of the extrinsic curvature $K$ \cite{Anderson:2006lqb,Witten:2018lgb}. In this case, as demanded by the appropriate variational problem, we use $T_0=K/2$ in the action \eqref{eq:action}, such that the entire boundary term equals half of the ordinary Gibbons--Hawking term, and keep $K$ fixed from the outset. Thus, we define
\begin{equation}\label{eq:CBCpath}
 \mathcal A_{\text{CBC}}(\gamma)=\int_{\text{CBC}}\mathcal DG\,e^{iS_{tot}[G]},
 \qquad \text{CBC}: \;\; K=2T_0, \;\;\; \delta\gamma=0.
\end{equation}
Our simplified notation suppresses the parametric dependence on $K$, i.e. $\mathcal A_{\text{CBC}}(\gamma)\equiv \mathcal A_{\text{CBC}}(\gamma,K)$. 
Contrary to NBC, CBC admits a position-dependent $T_0\equiv T_0(x)=\frac{1}{2}K(x)$. Moreover, the corresponding phase space is not restricted to umbilic branes, as the extrinsic curvature $K_{\mu\nu}=\frac{1}{2}Kg_{\mu\nu}+K_{\mu\nu}^{\text{(traceless)}}$ is allowed to have a non-vanishing traceless part. Depending on the brane's signature $\eps$, the NBC and CBC amplitudes \eqref{eq:NBCpath} and \eqref{eq:CBCpath} correspond to a gravitational partition function  ($\varepsilon=1$) or a gravitational wavefunction ($\varepsilon=-1$)
\begin{equation}\label{eq:ZPsi}
	\mathcal A_{\text{NBC/CBC}}=\begin{cases}
		Z_{\text{NBC/CBC}},&\eps=+1,\\
		\Psi_{\text{NBC/CBC}},&\eps=-1.
	\end{cases}
\end{equation}

At leading semiclassical order, we propose that these amplitudes can be obtained by setting the Dirichlet theory \eqref{eq:Dirichlet} free \cite{Callebaut:2025thw,Callebaut:2026hso}, i.e.\footnote{This terminology is borrowed from \cite{Compere:2008us}.}
\begin{equation}\label{eq:setfree}
	\boxed{\begin{aligned}
			\mathcal A_{\text{NBC}}&=\int\mathcal D\gamma\,\mathcal D\Phi\,
			e^{iW[\gamma,\Phi]},\\
			\mathcal A_{\text{CBC}}(\gamma)&=\int\mathcal D\Phi\,
			e^{iW[\gamma,\Phi]\big|_{T_0=K/2}}.
	\end{aligned}}
\end{equation}
The generating functional $W[\gamma,\Phi]$ thus becomes an effective brane gravity action as its sources are promoted to dynamical fields by our set-free prescription. More generally, the prescription \eqref{eq:setfree} can
be understood as an integral transform of the
Dirichlet amplitude
\cite{Coleman:2020jte,Callebaut:2025zpc,Allameh:2025gsa}. 
For CBC, it exchanges the boundary volume density
for the trace of the extrinsic curvature at fixed
conformal class, while for NBC it exchanges
the boundary metric for its conjugate stress-tensor
density.
At the semiclassical level, these reduce to the
corresponding Legendre transforms. 
Here we consider the set-free prescription at the level of semiclassical saddles:
\begin{equation}\label{eq:boundarysaddleamplitudes}
	\mathcal A_{\text{NBC}}= e^{iW[\gamma^\star,\Phi^\star]},
	\qquad\mathcal A_{\text{CBC}}(\gamma)= e^{iW[\gamma,\Phi^\star]\big|_{T_0=K/2}}.
\end{equation}
Since $W$ is of order $1/G$, a saddle-point
	approximation of the $\mathcal D\Phi$ integral
	imposes the boundary equation of motion $K=2T_0$.
	For NBC, the independent variations of the conformal
	class additionally impose the traceless part of the
	boundary equation of motion conjugate to
	$\delta\gamma^{\mu\nu}$ in \eqref{eq:splitvariation},
	i.e.~$K_{\mu\nu}-\frac12 K g_{\mu\nu}=0$.
	Together, these reproduce the full NBC equation
	$K_{\mu\nu}=T_0g_{\mu\nu}$.
	We thus follow the procedure of \cite{Callebaut:2026hso}: setting only $\Phi$ free gives CBC, whereas the full NBC requires integrating over the conformal class as well.

\subsection{Semiclassical saddles and the boundary amplitudes}\label{subsec:boundarysaddles}
In the following, we consider a special class of NBC/CBC saddles \eqref{eq:boundarysaddleamplitudes} with constant Weyl factor solutions $\Phi^{\star}$ and no global identifications on $\gamma$, corresponding to umbilic branes of constant curvature. These special saddles are fully determined by the local expression \eqref{eq:eff}, i.e. they are unaffected by the non-local contributions to the effective action $W$ and by terms involving derivatives of the Weyl factor. The equation of motion conjugate to $\delta\Phi$ derived from \eqref{eq:eff}, $\delta W[\gamma,\Phi]/\delta\Phi=0$, is imposed for both CBC and NBC:
\begin{equation}\label{eq:boundaryEOM}
 \left(\frac{R_\gamma-2k}{F(\Phi)}
 +V(\Phi)+\text{derivatives}\right)=0.
\end{equation}
For NBC we also impose the equation of motion conjugate to $\delta\gamma^{\mu\nu}$, $\delta W[\gamma,\Phi]/\delta\gamma^{\mu\nu}=0$:
\begin{equation}\label{eq:boundarymetricEOM}
 V(\Phi)\gamma_{\mu\nu}
 +\text{derivatives}=0.
\end{equation}
We leave the terms involving derivatives of $\Phi$ unspecified. 
For constant Weyl factor solutions, we must have
\begin{equation} \label{eq:setfreeeq}
	R_{\gamma^{\star}}=R_{\gamma}=2k, \qquad \qquad V(\Phi^{\star})=0\implies T_0=F(\Phi^{\star}),
\end{equation}
and thus
\begin{equation}\label{eq:Phistar}
	\begin{array}{r@{\quad}c@{\quad}c}
		k\neq0:
		& \qquad \displaystyle\Phi^\star=\log\left(\frac{k}{\Lambda+\eps T_0^2}\right)
		& \qquad \text{with } \, k(\Lambda+\eps T_0^2)>0,
		\\[8pt]
		k=0:
		& \qquad \Phi^\star=\Phi_0
		&\qquad  \text{with } \, \Lambda+\eps T_0^2=0.
	\end{array}
\end{equation}
Here $\Phi_0$ denotes an arbitrary constant, and the last column implies the correct signs of the intrinsic curvature \eqref{eq:Rg}. The resulting NBC and CBC amplitudes $\log \mathcal{A}_{\text{NBC}}=iW[\gamma^{\star},\Phi^{\star}]$ and $\log \mathcal{A}_{\text{CBC}}=iW[\gamma,\Phi^{\star}]\big|_{T_0=K/2}$ are
\begin{equation}\label{eq:boundary-qplus-amplitudes}
	\boxed{\begin{aligned}k\neq0:\quad \quad &\begin{array}{@{}l@{}l@{}}\qquad \log\mathcal A_{NBC}&{}=\displaystyle\frac{ick}{24\pi}V_2 D\big(\Phi^{\star}(T_0)\big),\\[6pt]\;\;\; \log\mathcal A_{CBC}(\gamma)&{}=\displaystyle\frac{ick}{24\pi}V_2 D\big(\Phi^{\star}(K/2)\big),\end{array}\end{aligned}}
\end{equation}
with $V_2=\int\dd^2x\sqq$ the reference volume, while for vanishing brane curvature $k=0$ we simply get $
\log\mathcal A_{NBC} 
=\log\mathcal A_{CBC}(\gamma)=0$. For NBC, $\gamma$ in $V_2$ is evaluated on the reference-metric saddle $\gamma^{\star}=\gamma$, while for CBC it is simply the prescribed conformal class. 

More explicitly, our results for curved timelike branes in $AdS_3$ and curved spacelike branes in $dS_3$ are
\begin{equation}
	\varepsilon\Lambda=-1,\ k\neq0:\quad
	\begin{gathered}
		\Phi^\star=\log\left(\frac{\varepsilon k}{T_0^2-1}\right),
		\qquad
		D(\Phi^\star)=\log\left[\eps k\frac{T_0+1}{T_0-1}\right],
		\\[6pt]
		\log\mathcal A_{NBC}
		=\frac{ick}{24\pi}V_2
		\log\left[\eps k\frac{T_0+1}{T_0-1}\right],
		\\[6pt]
		\log\mathcal A_{CBC}(\gamma)
		=\frac{ick}{24\pi}V_2
		\log\left[\eps k\frac{K+2}{K-2}\right].
	\end{gathered}
\end{equation}
For curved spacelike branes in $AdS_3$ and curved timelike branes in $dS_3$ we have
\begin{equation}
	\varepsilon\Lambda=1,\ k=\varepsilon:\quad
	\begin{gathered}
		\Phi^\star=-\log(1+T_0^2),
		\qquad D(\Phi^\star)=2\arctan(T_0^{-1}),
		\\[6pt]
		\log\mathcal A_{NBC}
		=\frac{i\varepsilon c}{12\pi}V_2\arctan(T_0^{-1}),
		\\[6pt]
		\log\mathcal A_{CBC}(\gamma)
		=\frac{i\varepsilon c}{12\pi}V_2\arctan(2/K),
	\end{gathered}
\end{equation}
while their negative tension version yields
\begin{equation}
	\varepsilon\Lambda=1,\ k=\varepsilon,\ T_0<0:\quad
	\begin{gathered}
		\Phi^\star=-\log(1+T_0^2),
		\qquad D(\Phi^\star)=-2\arctan T_0,
		\\[6pt]
		\log\mathcal A_{NBC}
		=-\frac{i\varepsilon c}{12\pi}V_2\arctan T_0,
		\\[6pt]
		\log\mathcal A_{CBC}(\gamma)
		=-\frac{i\varepsilon c}{12\pi}V_2\arctan(K/2).
	\end{gathered}
\end{equation}
Finally, our results for curved branes in flat space are
\begin{equation}
	\Lambda=0,\ k=\varepsilon:\quad
	\begin{gathered}
		\Phi^\star=-2\log T_0,
		\qquad D(\Phi^\star)=\frac{2}{T_0},
		\\[6pt]
		\log\mathcal A_{NBC}
		=\frac{i\varepsilon c}{12\pi T_0}V_2,
		\\[6pt]
		\log\mathcal A_{CBC}(\gamma)
		=\frac{i\varepsilon c}{6\pi K}V_2.
	\end{gathered}
\end{equation}
These are the predictions from our set-free prescription \eqref{eq:setfree}. In the next section, we match them to the results obtained by direct evaluation of the on-shell gravitational action on the corresponding bulk saddles.

\subsection{Bulk geometries and on-shell actions}\label{sec:geometries}
\begin{figure}[p]
\centering
\begin{subfigure}[b]{0.32\textwidth}\centering\includegraphics[width=\textwidth,height=0.48\textheight,keepaspectratio]{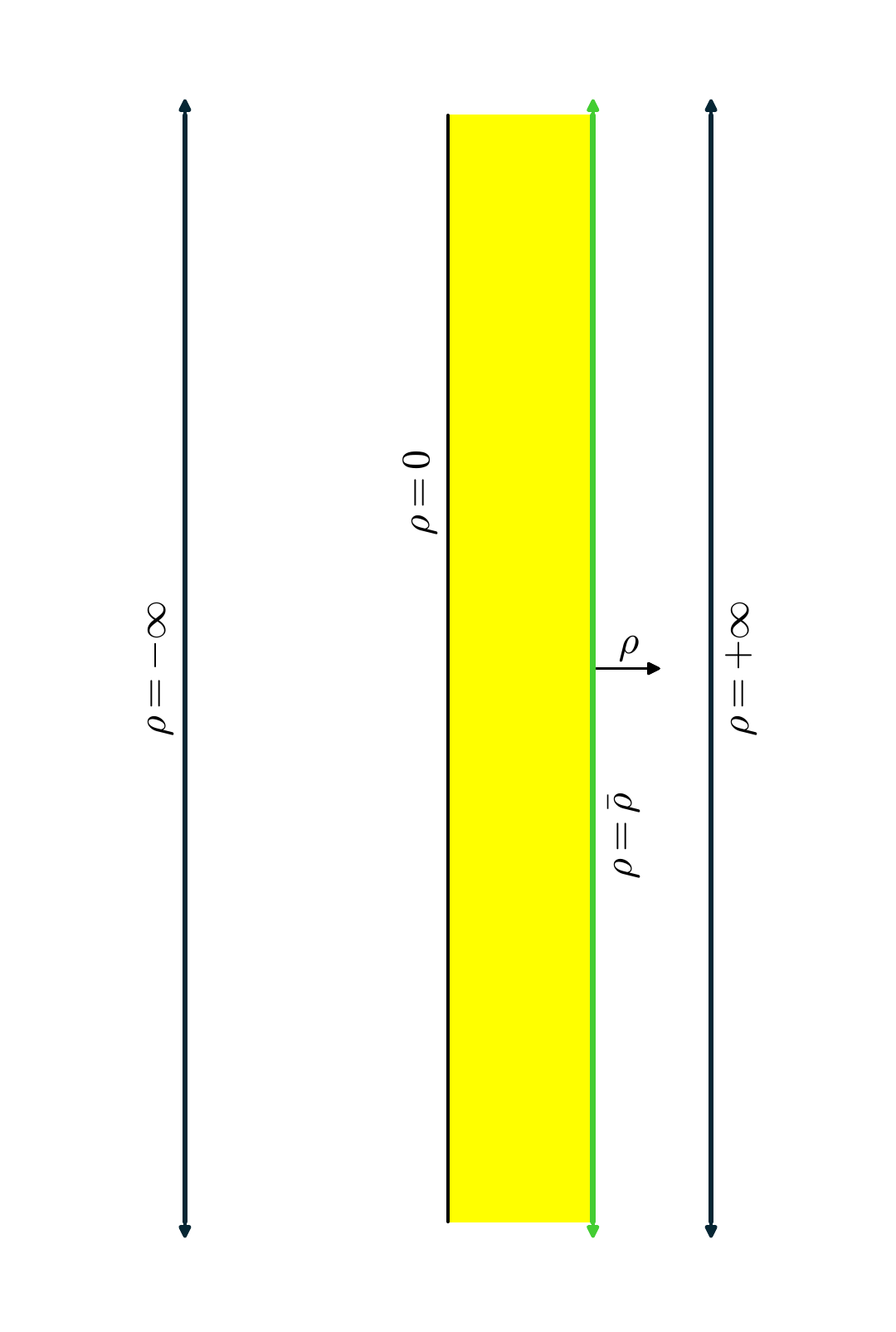}\caption{AdS$_3$/$AdS_2$ ($e^A=\cosh\rho$)}\end{subfigure}\hfill
\begin{subfigure}[b]{0.32\textwidth}\centering\includegraphics[width=\textwidth,height=0.48\textheight,keepaspectratio]{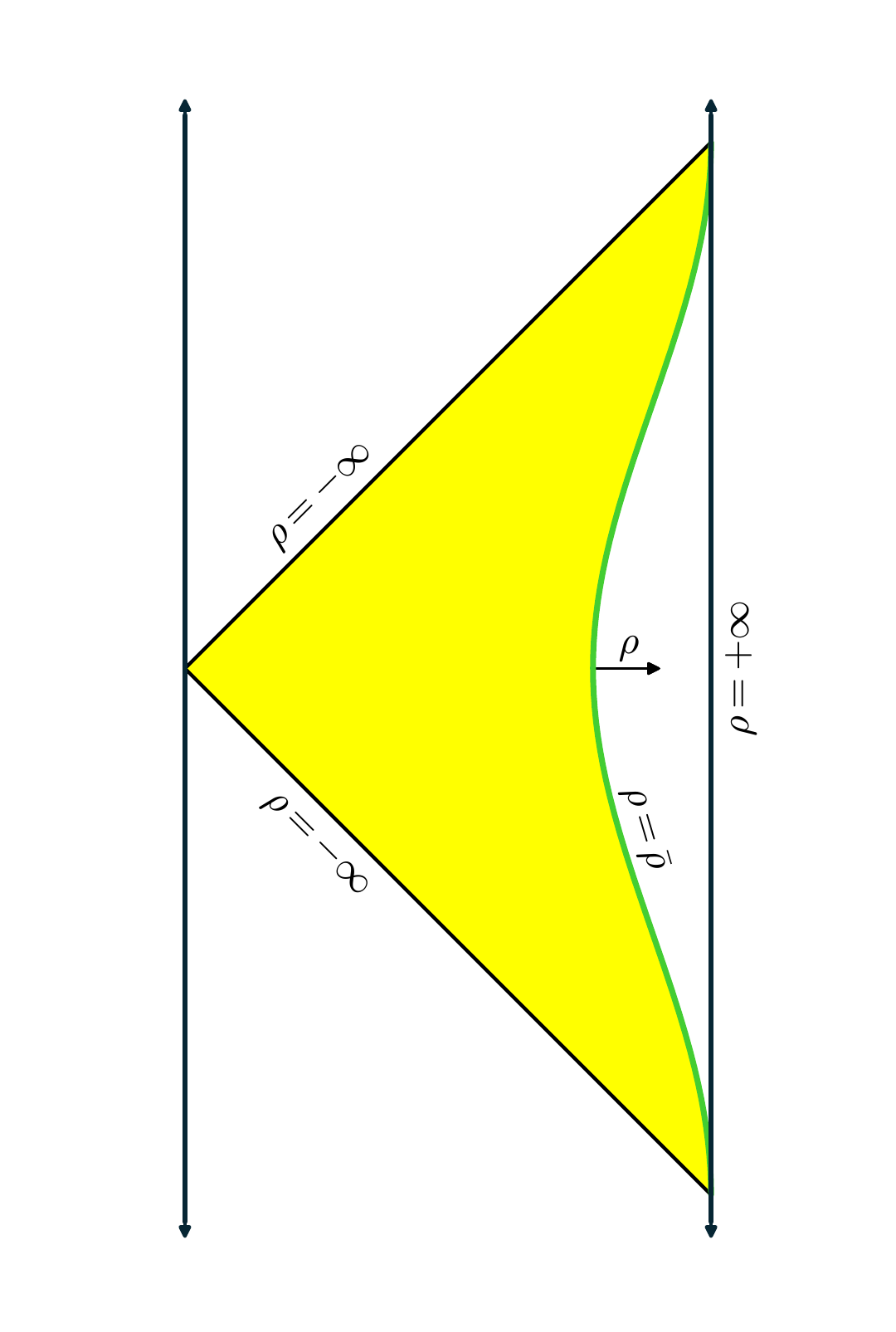}\caption{AdS$_3$/$Mink_2$ ($e^A=e^\rho$)}\end{subfigure}\hfill
\begin{subfigure}[b]{0.32\textwidth}\centering\includegraphics[width=\textwidth,height=0.48\textheight,keepaspectratio]{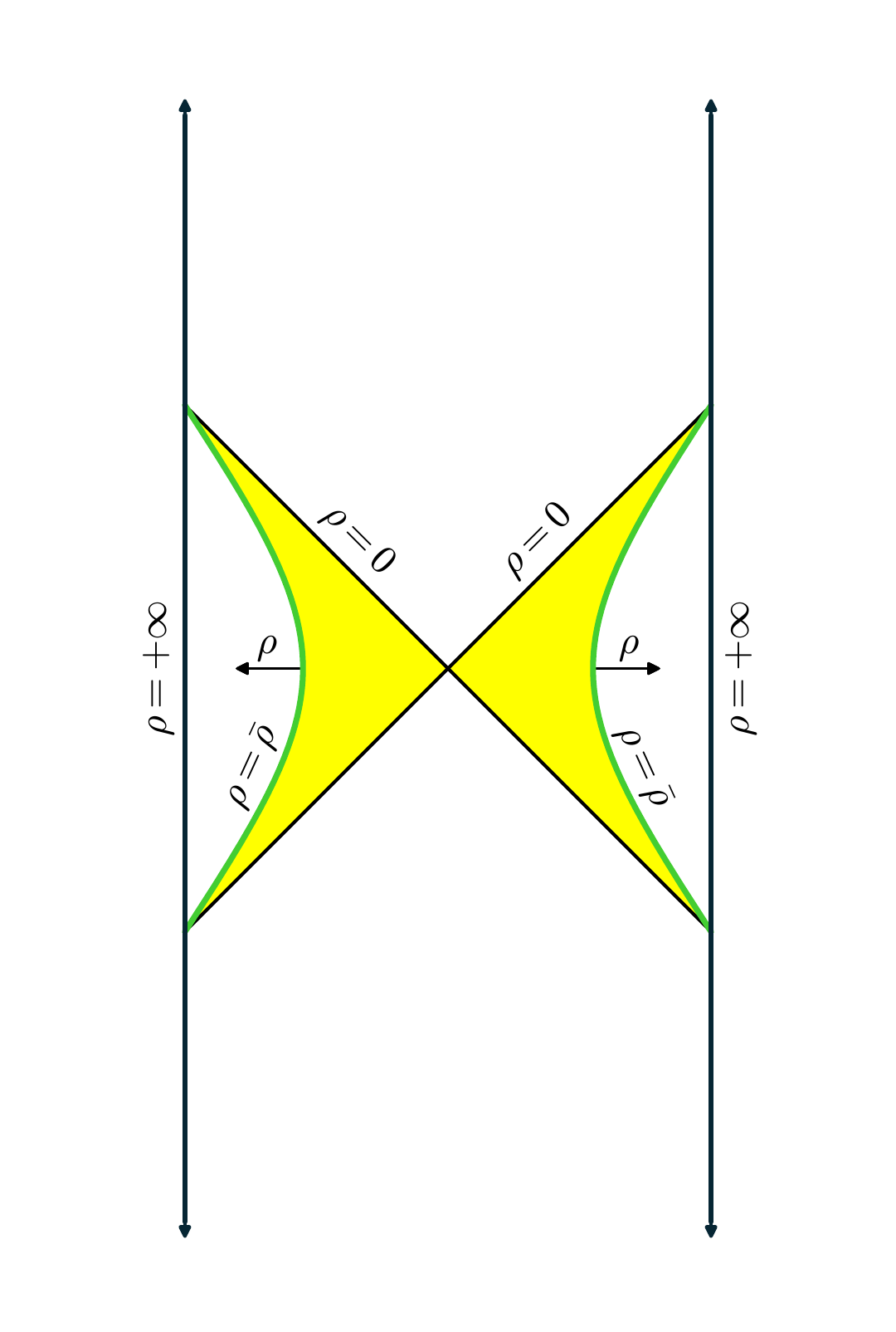}\caption{AdS$_3$/$dS_2$ ($e^A=\sinh\rho$)}\end{subfigure}
\caption{$(\varepsilon=1,\Lambda=-1)$: Penrose diagrams for constant-curvature timelike EOW branes in AdS$_3$, located at $\rho=\bar\rho$ (green). Yellow denotes the retained region. The left and right edges represent the asymptotic timelike boundary of AdS$_3$. Global time remains unbounded, as indicated by the continuation arrows. The brane geometry is (a) $AdS_2$ ($k=-1$), (b) $Mink_2$ ($k=0$) and (c) $dS_2$ ($k=1$). 
}\label{fig:ads-timelike}
\end{figure}

\begin{figure}[p]
\centering
\begin{subfigure}[b]{0.32\textwidth}\centering\includegraphics[width=\textwidth]{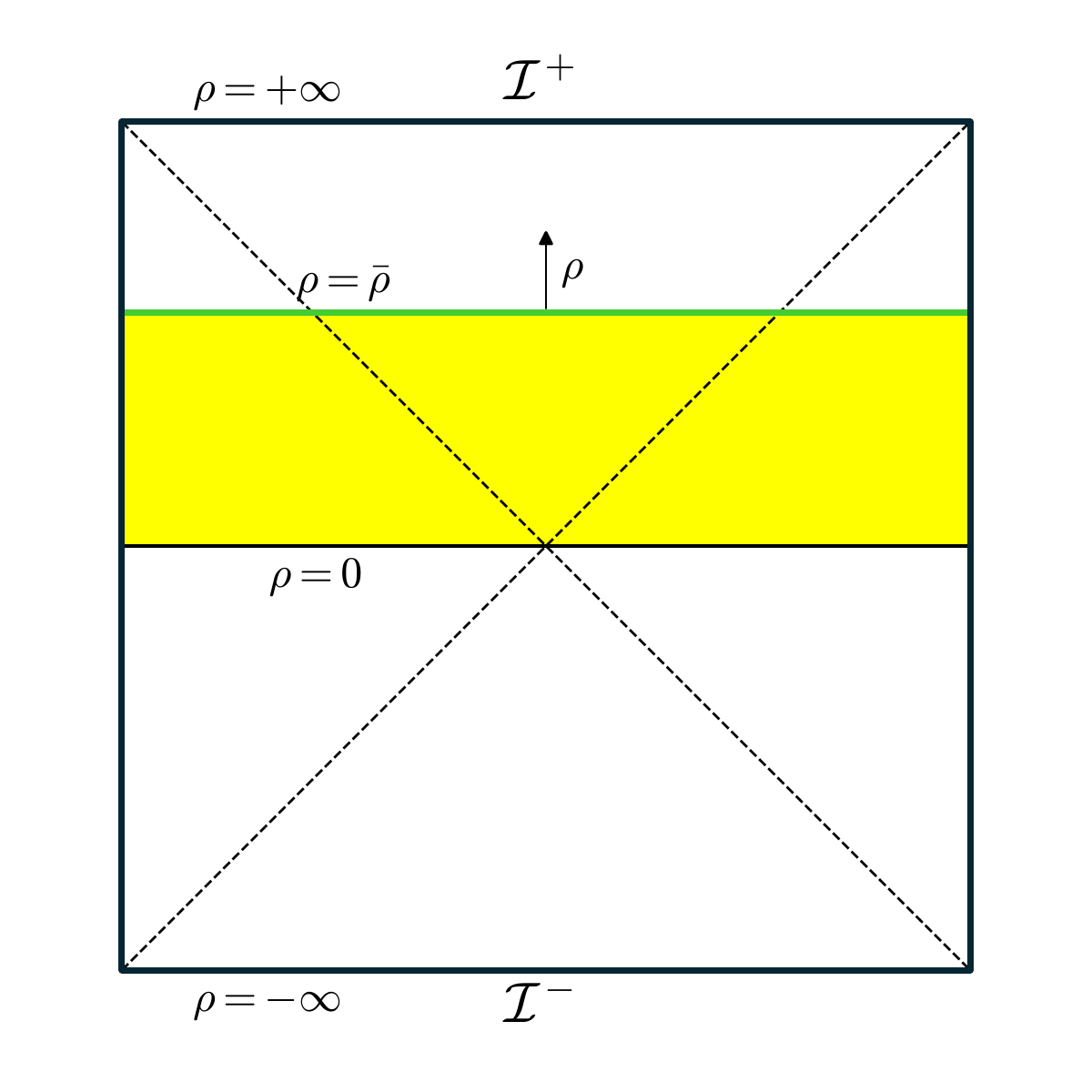}\caption{dS$_3$/$S_2$ ($e^A=\cosh\rho$)}\end{subfigure}\hfill
\begin{subfigure}[b]{0.32\textwidth}\centering\includegraphics[width=\textwidth]{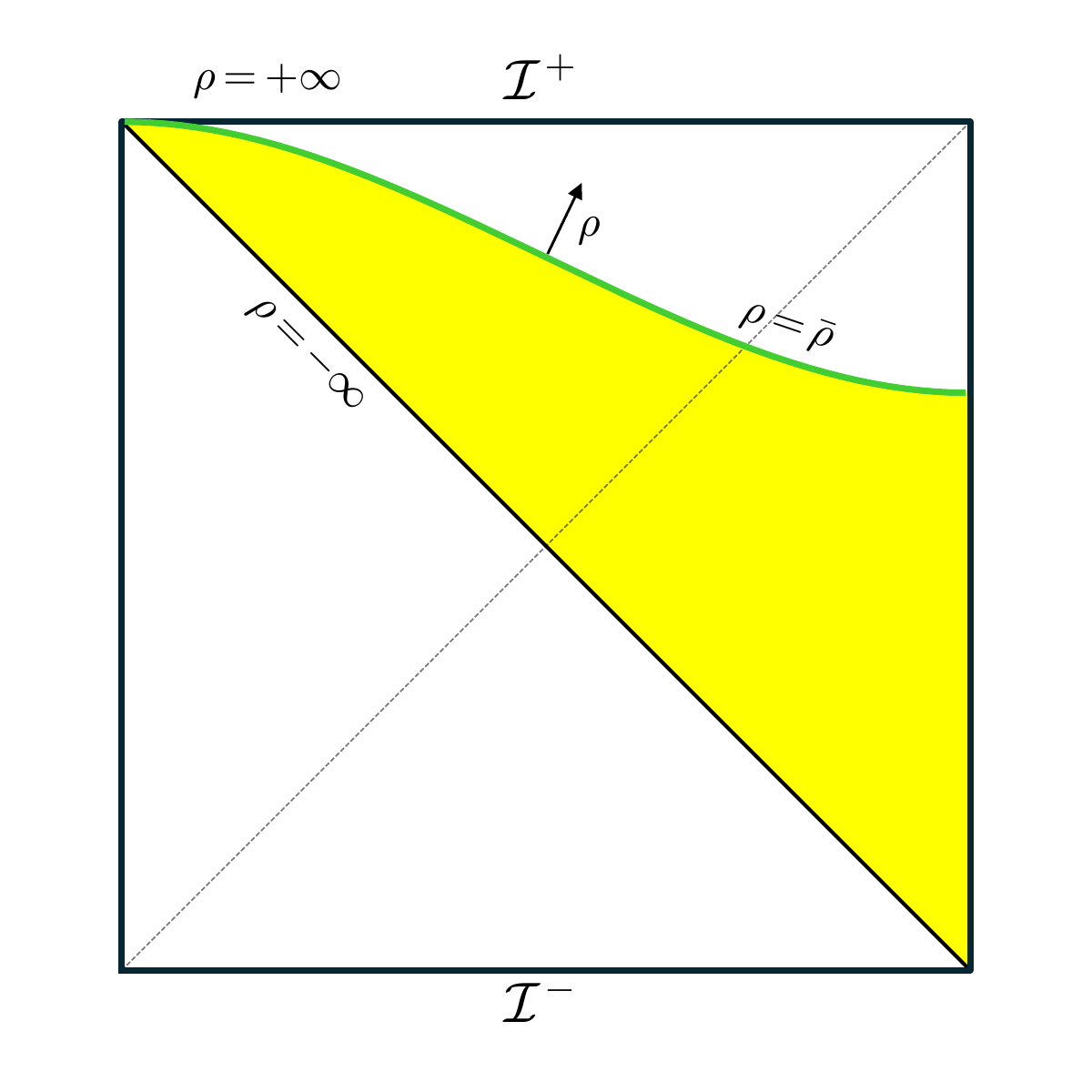}\caption{dS$_3$/$E_2$ ($e^A=e^\rho$)}\end{subfigure}\hfill
\begin{subfigure}[b]{0.32\textwidth}\centering\includegraphics[width=\textwidth]{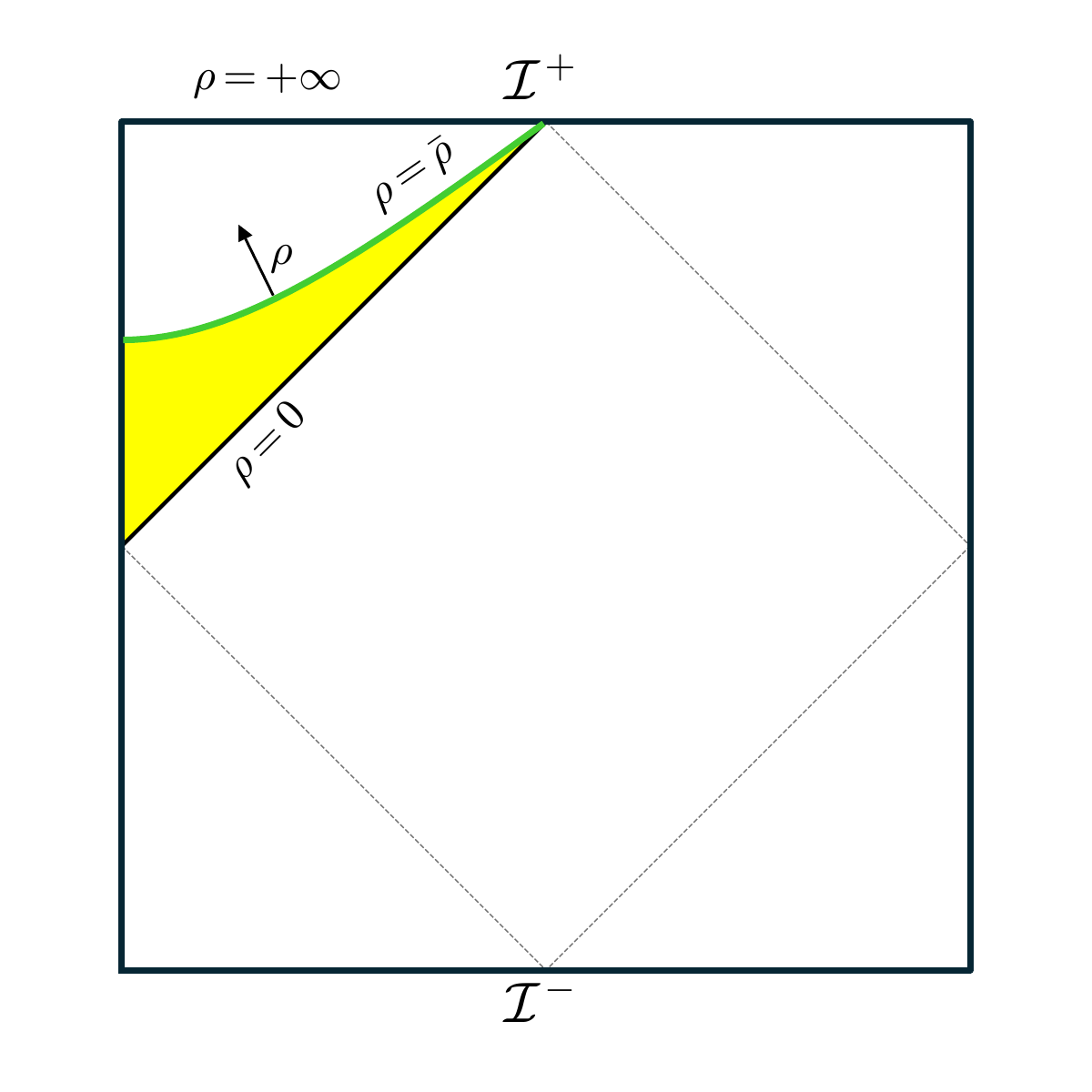}\caption{dS$_3$/$H_2$ ($e^A=\sinh\rho$)}\end{subfigure}
\caption{$(\varepsilon=-1,\Lambda=1)$: Penrose diagrams for constant-curvature spacelike EOW branes in dS$_3$, located at $\rho=\bar\rho$ (green). Yellow denotes the retained region. The top and bottom edges represent the asymptotic spacelike boundary of dS$_3$. The left and right edges represent the global poles. The brane geometry is (a) $S_2$ ($k=1$), (b) $E_2$ ($k=0$) and (c) $H_2$ ($k=-1$). 
}\label{fig:ds}
\end{figure}

\begin{figure}[p]
	\centering
	\begin{subfigure}[b]{0.32\textwidth}
		\centering
		\includegraphics[width=\textwidth]{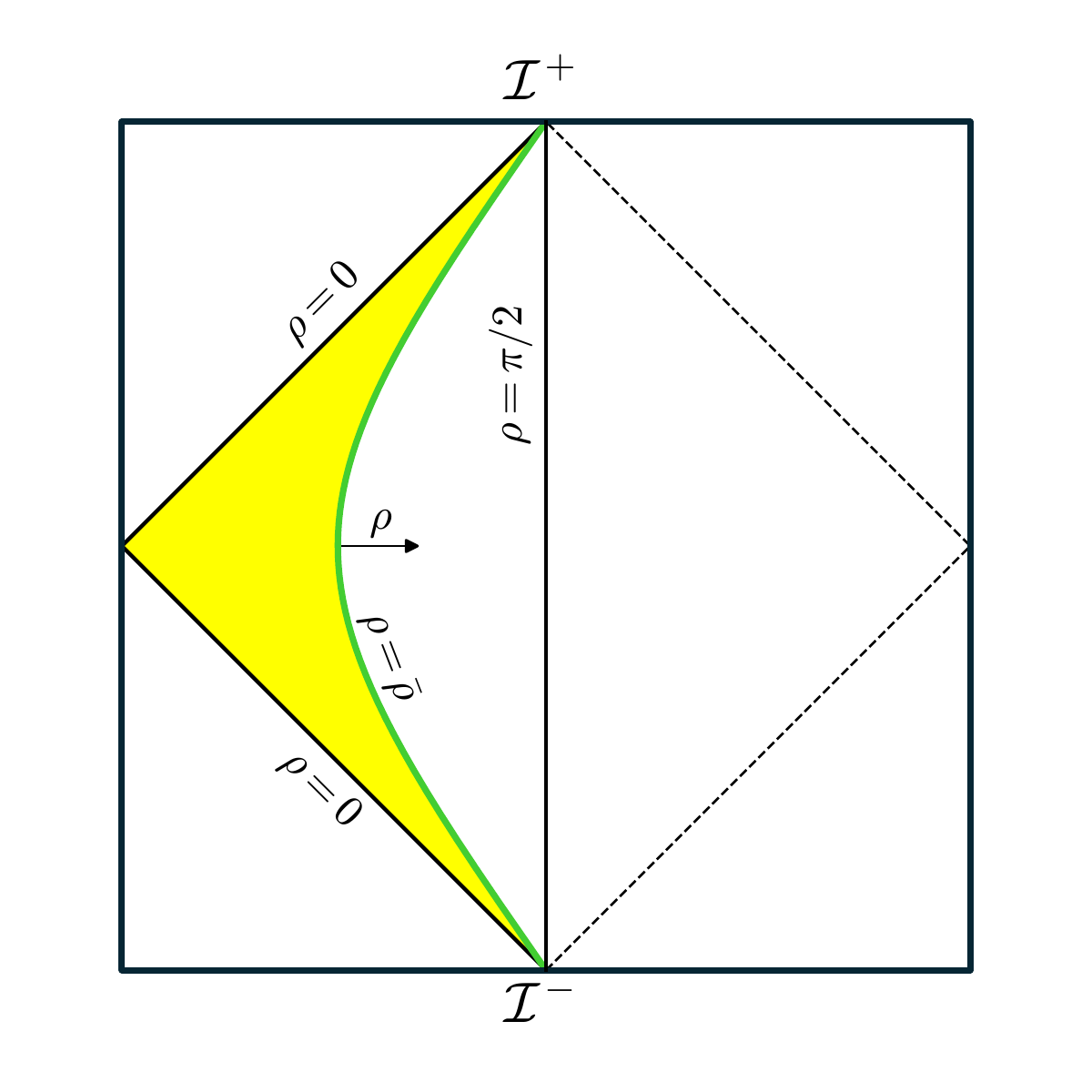}
		\caption{dS$_3$/$dS_2$ ($e^{A}=\sin\rho$)}
	\end{subfigure}%
	\hspace{0.04\textwidth}%
	\begin{subfigure}[b]{0.32\textwidth}
		\centering
		\includegraphics[width=\textwidth]{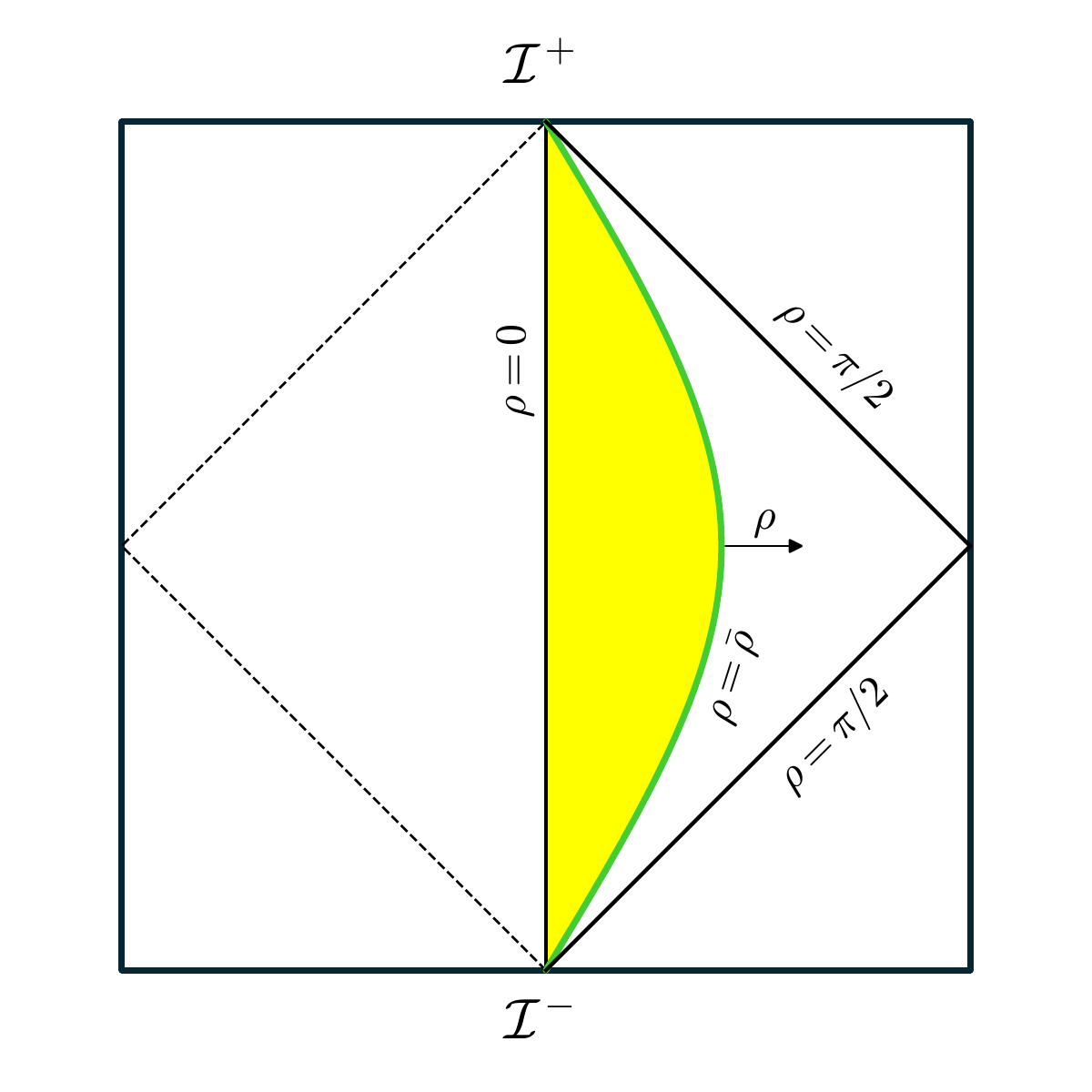}
		\caption{dS$_3$/$dS_2$ ($e^{A}=\cos\rho$)}
	\end{subfigure}
	\caption{$(\varepsilon=1,\Lambda=1)$: Penrose diagrams for timelike $dS_2$ EOW branes in dS$_3$, located at $\rho=\bar\rho$ (green). Yellow denotes the retained region. The top and bottom edges represent the asymptotic spacelike boundary of dS$_3$. The left and right edges represent the global poles. 
}
	\label{fig:ds-timelike}
\end{figure}

\begin{figure}[p]
	\centering
	\begin{subfigure}[b]{0.32\textwidth}
		\centering
		\includegraphics[width=\textwidth,height=0.52\textheight,keepaspectratio]{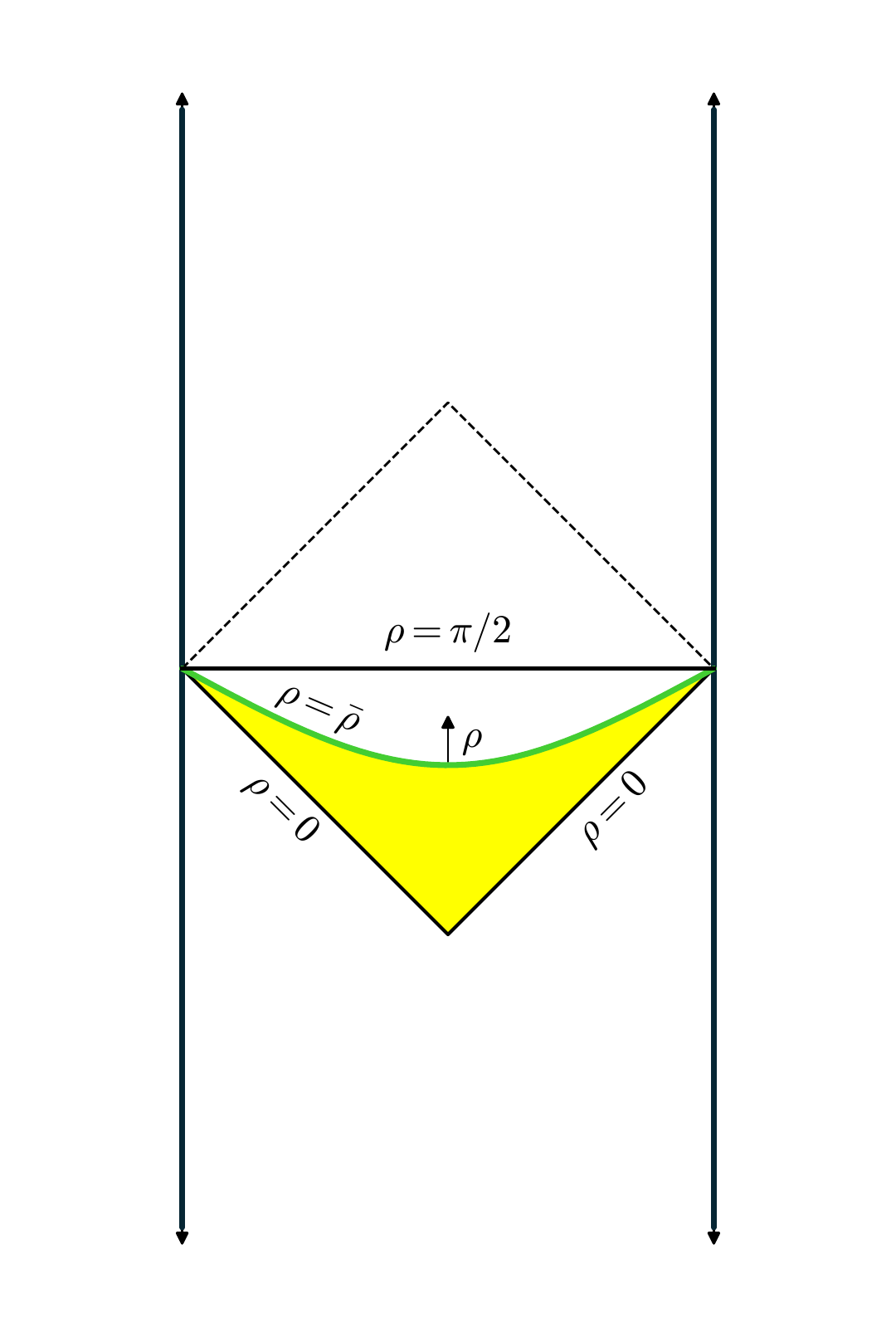}
		\caption{AdS$_3$/$H_2$ ($e^{A}=\sin\rho$)}
	\end{subfigure}%
	\hspace{0.04\textwidth}%
	\begin{subfigure}[b]{0.32\textwidth}
		\centering
		\includegraphics[width=\textwidth,height=0.52\textheight,keepaspectratio]{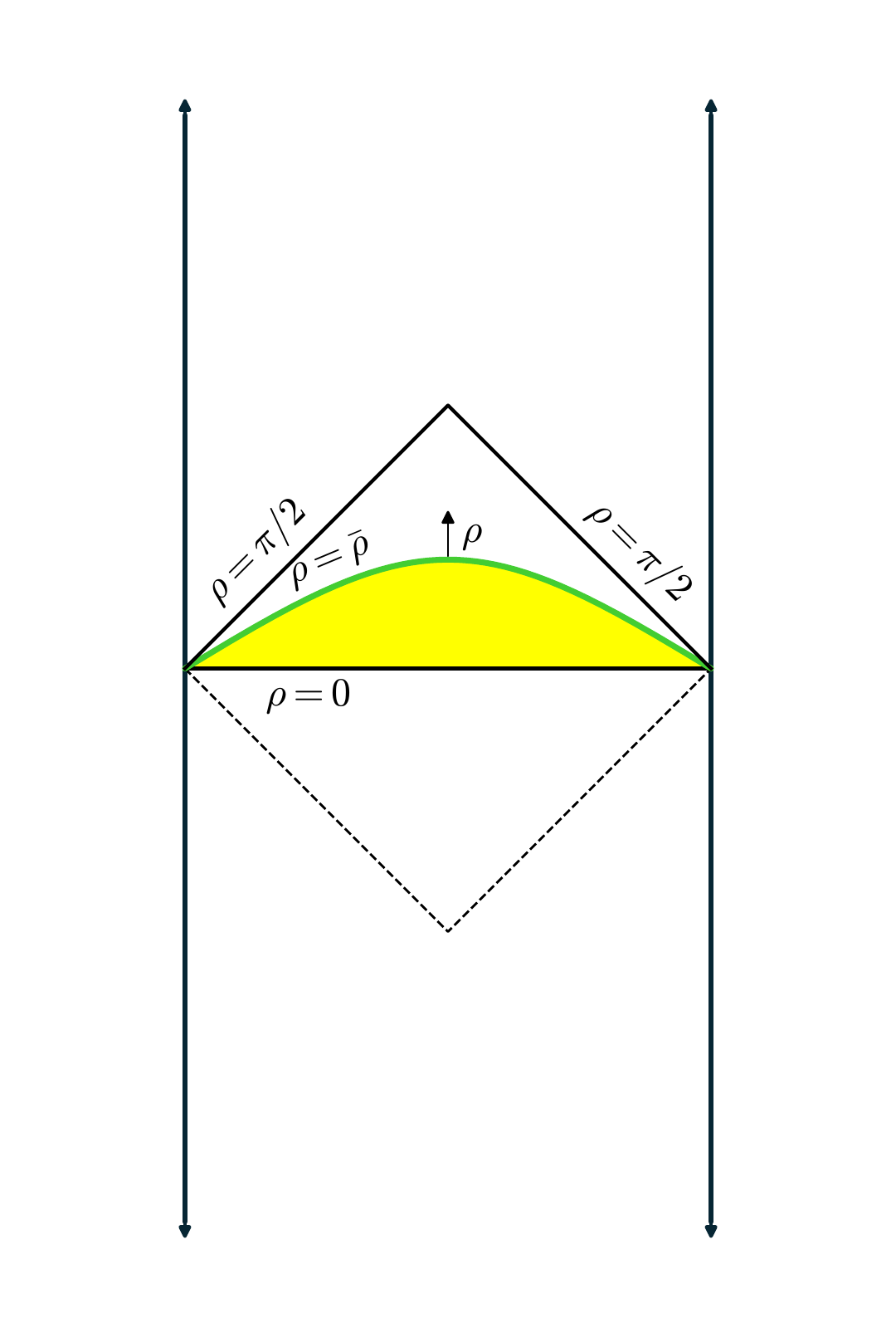}
		\caption{AdS$_3$/$H_2$ ($e^{A}=\cos\rho$)}
	\end{subfigure}
	\caption{$(\varepsilon=-1,\Lambda=-1)$: Penrose diagrams for spacelike $H_2$ EOW branes in AdS$_3$, located at $\rho=\bar\rho$ (green). Yellow denotes the retained region. The left and right edges represent the asymptotic timelike boundary of AdS$_3$. Global time remains unbounded, as indicated by the continuation arrows. 
	}
	\label{fig:ads-spacelike}
\end{figure}

\begin{figure}[p]
	\centering
	\begin{subfigure}[b]{0.42\textwidth}
		\centering
		\includegraphics[width=\textwidth,height=0.31\textheight,keepaspectratio]{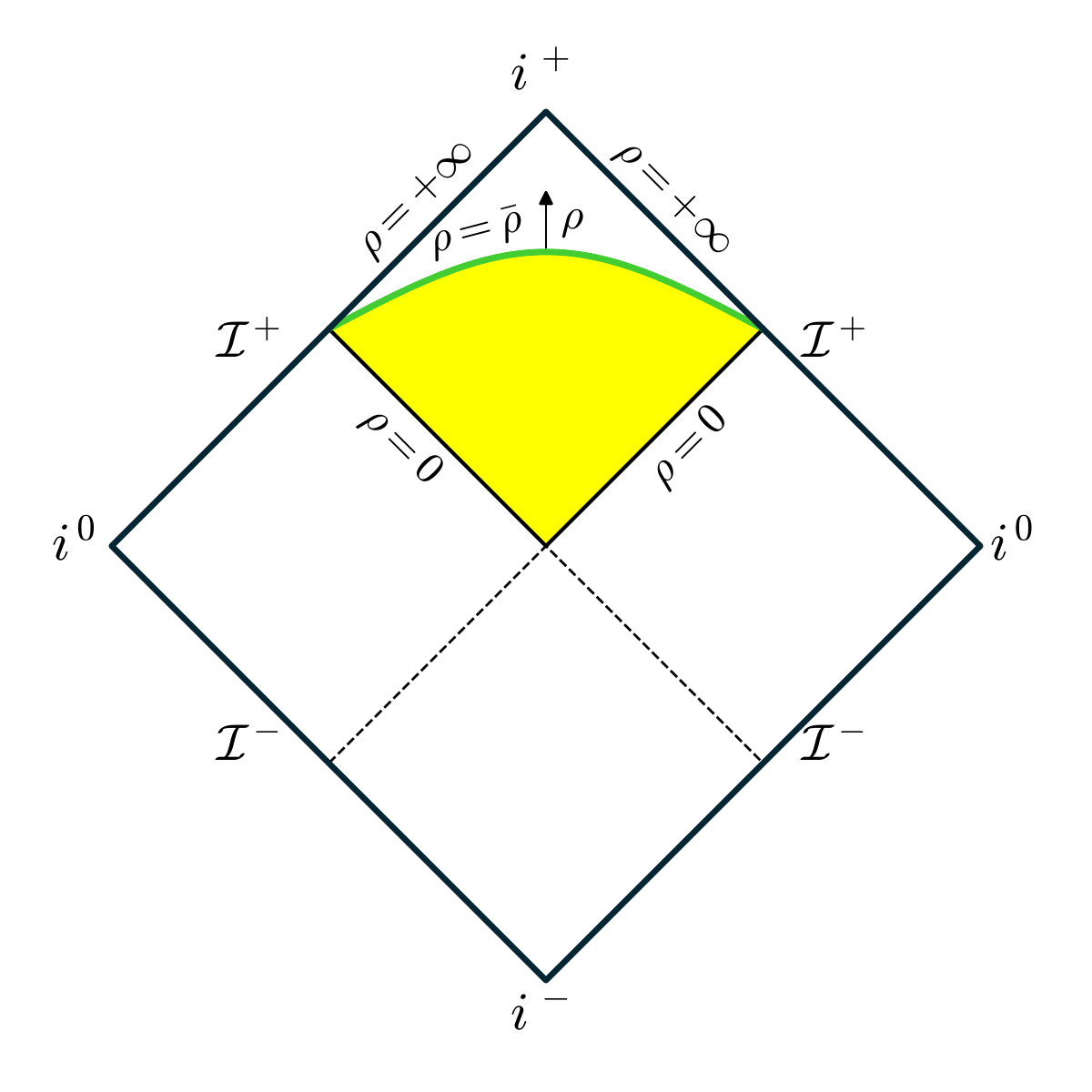}
		\caption{Mink$_3$/$H_2$ ($e^A=\rho$)}
	\end{subfigure}%
	\hspace{0.04\textwidth}%
	\begin{subfigure}[b]{0.42\textwidth}
		\centering
		\includegraphics[width=\textwidth,height=0.31\textheight,keepaspectratio]{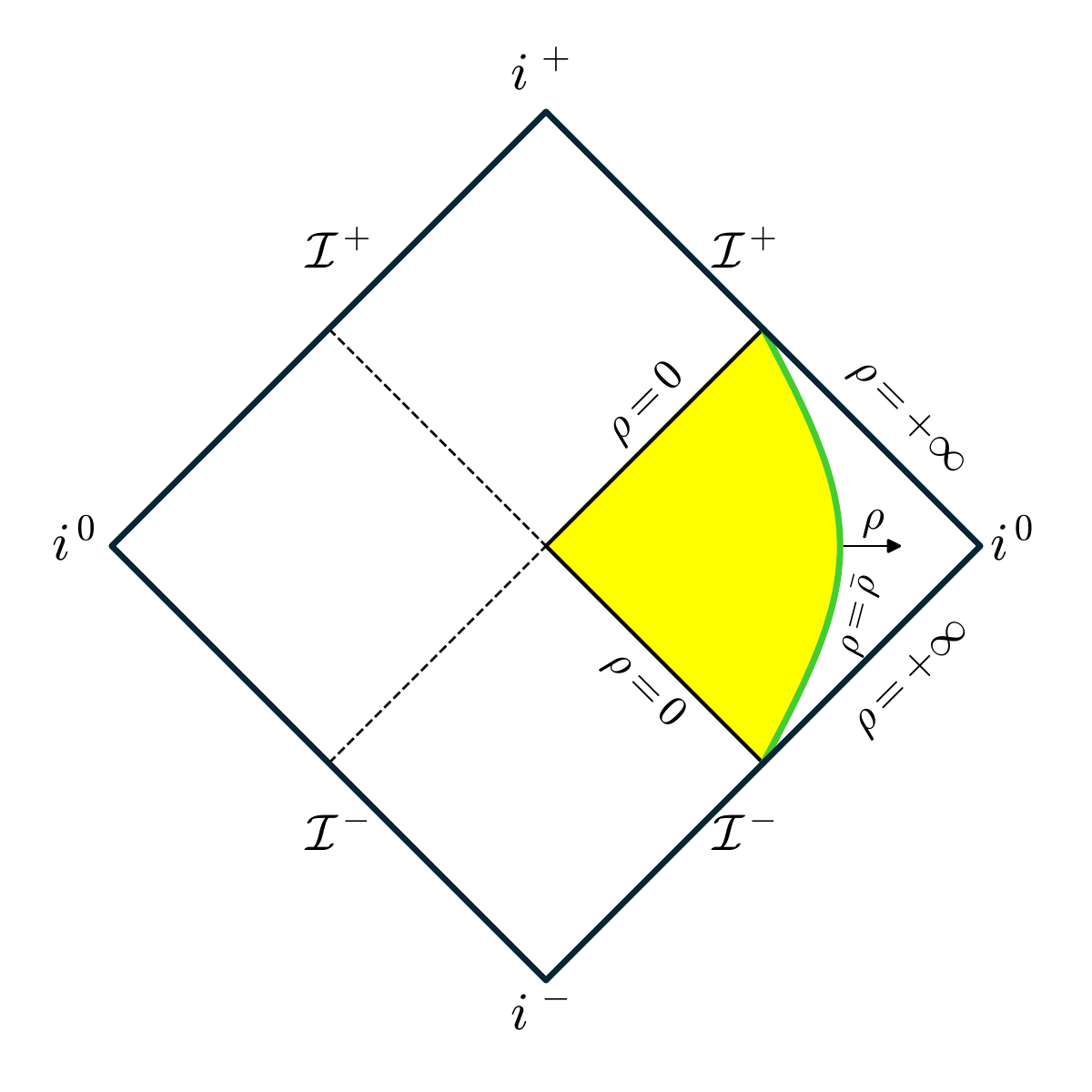}
		\caption{Mink$_3$/$dS_2$ ($e^A=\rho$)}
	\end{subfigure}
	
	\par\medskip
	
	\begin{subfigure}[b]{0.42\textwidth}
		\centering
		\includegraphics[width=\textwidth,height=0.31\textheight,keepaspectratio]{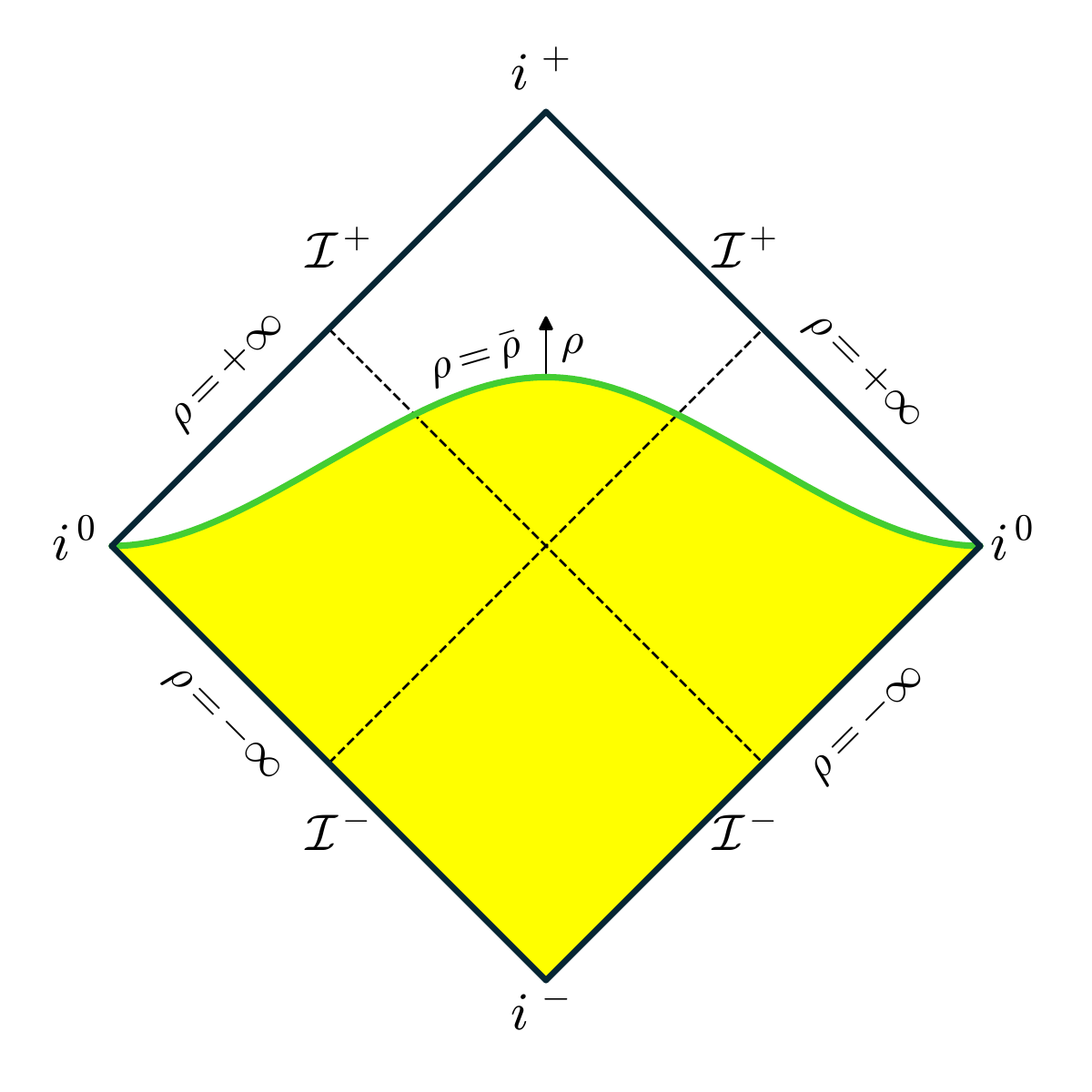}
		\caption{Mink$_3$/$E_2$ ($e^{A}=e^{A_0}$)}
	\end{subfigure}%
	\hspace{0.04\textwidth}%
	\begin{subfigure}[b]{0.42\textwidth}
		\centering
		\includegraphics[width=\textwidth,height=0.31\textheight,keepaspectratio]{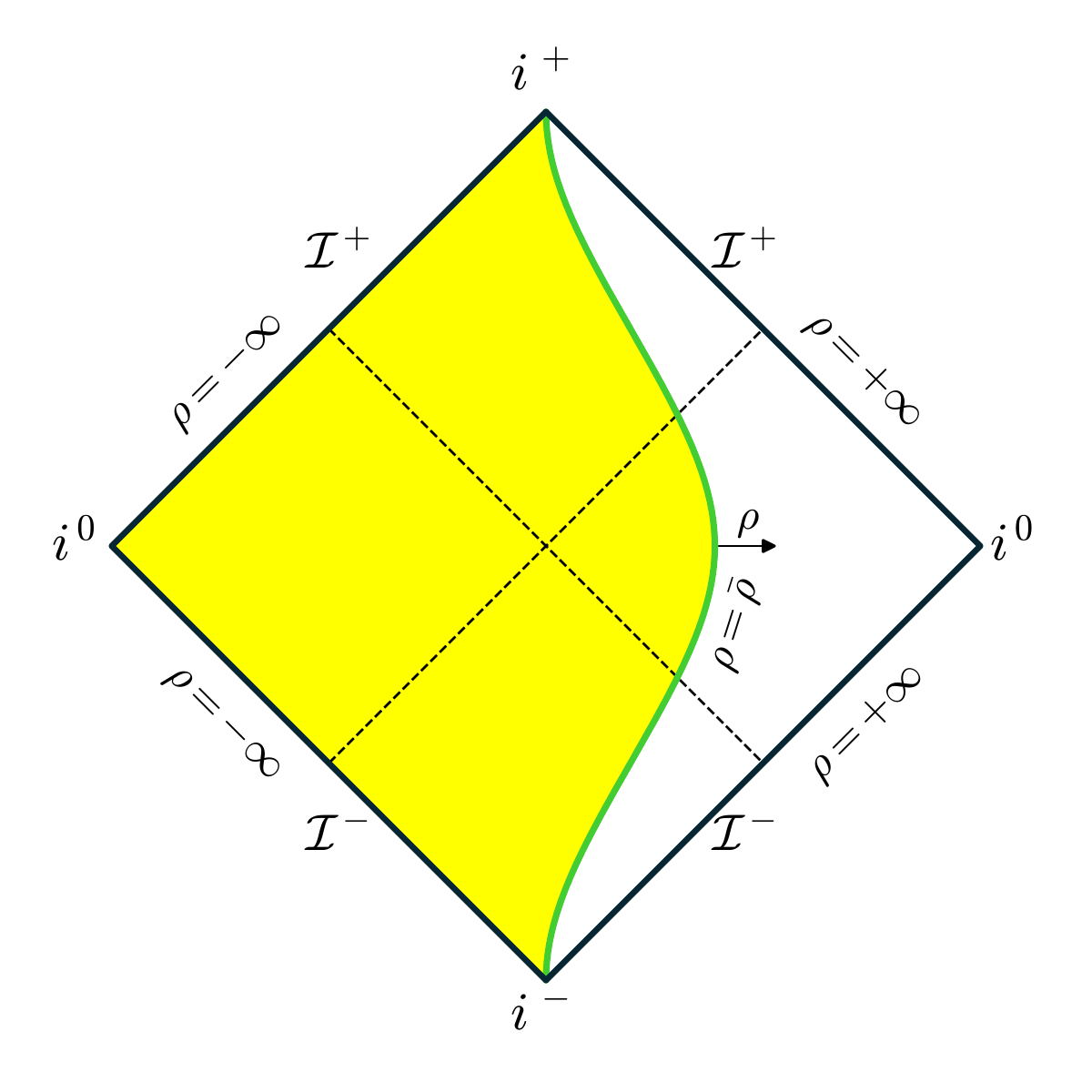}
		\caption{Mink$_3$/$Mink_2$ ($e^{A}=e^{A_0}$)}
	\end{subfigure}
	\caption{$\Lambda=0$: Penrose diagrams for constant-curvature EOW branes in Mink$_3$, located at $\rho=\bar\rho$ (green). Yellow denotes the retained region. The diagonal edges represent null infinity. The brane geometry is (a) $H_2$ ($k=-1$), (b) $dS_2$ ($k=1$), (c) $E_2$ ($k=0$) and (d) $Mink_2$ ($k=0$). 
}
	\label{fig:flat}
\end{figure}

Let us now introduce the bulk solutions that correspond through \eqref{eq:Wsemiclassical} to the set-free saddles discussed in section \ref{subsec:boundarysaddles} 
They are described by the following warped ansatz for the bulk geometry:
\begin{equation}\label{eq:warp}
 G_{MN}(X)dX^MdX^N=\eps\dd\rho^2+e^{2A(\rho)}\gamma_{\mu\nu}(x)\dd x^\mu\dd x^\nu,
 \qquad R_\gamma=2k.
\end{equation}
Here $\rho$ is a spacelike (radial) coordinate when $\varepsilon=1$ and a timelike coordinate when $\varepsilon=-1$, whereas $x^{\mu}$ denote its transverse directions. The warp factor $A(\rho)$ depends only on $\rho$, while the constant-curvature reference metric $\gamma_{\mu\nu}(x)$ depends only on $x^\mu$. The bulk Einstein equations or Hamiltonian constraint impose the following conditions on the warp factor:
\begin{equation}\label{eq:warp-eq}
 (\dot A)^2=\eps(k e^{-2A}-\Lambda),\qquad
 \ddot A=-\eps k e^{-2A}.
\end{equation}
We use dots to denote differentiation with respect to the radial or time coordinate, i.e. $\dot A(\rho)=\partial_\rho A(\rho)$ and $\ddot A(\rho)=\partial_\rho^2 A(\rho)$. We insert the EOW brane at the constant location 
\begin{equation}
	\text{EOW}: \qquad \rho=\bar\rho>0,
\end{equation}
retaining the bulk region on its lower-$\rho$ side. Its induced metric $g_{\mu\nu}\equiv \hat{g}_{\mu\nu}$ and extrinsic curvature are\footnote{We introduce the notation $\hat{g}_{\mu\nu}$ to distinguish the induced metric on the constant cutoff brane, corresponding to the given set-free saddles, from the induced metric on  the fluctuating brane that we discuss in section \ref{sec:fluct}, which is instead off-shell w.r.t. the set-free equations.}
\begin{equation}\label{eq:hatg-general}
 \hat g_{\mu\nu}=e^{2A(\bar\rho)}\gamma_{\mu\nu}
 =\frac{\gamma_{\mu\nu}}{\epsilon^2},\qquad
 \epsilon=e^{-A(\bar\rho)},\qquad K_{\mu\nu}=\dot A(\bar\rho)\hat g_{\mu\nu}.
\end{equation}
We use $\epsilon$ to express the Weyl factor at constant cutoff, which should not be confused with the signature $\eps$. 
The notation $\epsilon$ does not imply a small
	cutoff parameter: many of our results hold at
	arbitrary finite cutoff.
	Whenever an asymptotic limit is available,
	$\epsilon\to0$ provides the corresponding
	expansion parameter, consistent with
	\eqref{eq:Phisigmaeps}. 
Both CBC and (the trace of) NBC enforce
\begin{equation}\label{eq:saddle}
  K=2T_0 \implies 
T_0=\dot A(\bar\rho)=\pm\sqrt{\eps(k \epsilon^2-\Lambda)}.
\end{equation}
The relevant warp factors and tensions for the given $(\Lambda,\varepsilon,k)$ cases are summarized in Table \ref{tab:warps-table}.
\begin{table}[t]
	\centering
	\small
	\renewcommand{\arraystretch}{1.35}
	\setlength{\tabcolsep}{6pt}
	\makebox[\textwidth][c]{%
\begin{tabular}{|c|c|c|c||c|c|c|c|}
	\hline
	$(\Lambda,\eps,k)$ & Bulk/brane & $e^{A(\rho)}$ & $T_0=\dot A(\bar\rho)$
	& $(\Lambda,\eps,k)$ & Bulk/brane & $e^{A(\rho)}$ & $T_0=\dot A(\bar\rho)$ \\
	\hline
	$(-1,+1,-1)$ & AdS$_3$/$AdS_2$ & $\cosh\rho$ & $\tanh\bar\rho$
	& $(-1,-1,-1)$ & AdS$_3$/$H_2$ & $\sin\rho$ & $\cot\bar\rho$ \\
	\hline
	$(-1,+1,0)$ & AdS$_3$/$Mink_2$ & $e^\rho$ & $1$
	& $(-1,-1,-1)$ & AdS$_3$/$H_2$ & $\cos\rho$ & $-\tan\bar\rho$ \\
	\hline
	$(-1,+1,+1)$ & AdS$_3$/$dS_2$ & $\sinh\rho$ & $\coth\bar\rho$
	& $(+1,+1,+1)$ & dS$_3$/$dS_2$ & $\sin\rho$ & $\cot\bar\rho$ \\
	\hline
	$(+1,-1,+1)$ & dS$_3$/$S_2$ & $\cosh\rho$ & $\tanh\bar\rho$
	& $(+1,+1,+1)$ & dS$_3$/$dS_2$ & $\cos\rho$ & $-\tan\bar\rho$ \\
	\hline
	$(+1,-1,0)$ & dS$_3$/$E_2$ & $e^\rho$ & $1$
	& $(0,+1,+1)$ & Mink$_3$/$dS_2$ & $\rho$ & $\bar\rho^{-1}$ \\
	\hline
	$(+1,-1,-1)$ & dS$_3$/$H_2$ & $\sinh\rho$ & $\coth\bar\rho$
	& $(0,-1,-1)$ & Mink$_3$/$H_2$ & $\rho$ & $\bar\rho^{-1}$ \\
	\hline
	$(0,+1,0)$ & Mink$_3$/$Mink_2$ & $e^{A_0}$ & $0$
	& $(0,-1,0)$ & Mink$_3$/$E_2$ & $e^{A_0}$ & $0$ \\
	\hline
\end{tabular}%
}
	\caption{Warp factors $e^{A(\rho)}$ and corresponding brane tensions
		$T_0=\dot A(\bar\rho)$ for the different values of $(\Lambda,\eps,k)$.
		$A_0$ is an arbitrary constant.
		Non-negative tensions are obtained for $\rho\geq0$ when
		$e^{A}=\{\sinh\rho,\cosh\rho,\rho\}$,
		for $\rho\in\mathbb R$ when
		$e^{A}=\{e^\rho,e^{A_0}\}$,
		and for $0\leq\rho\leq\pi/2$ when $e^{A}=\sin\rho$.
		The $\cos\rho$ branch instead has non-positive tension
		for $0\leq\rho\leq\pi/2$.
		The slicing-coordinate ranges considered here,
			restricted by the
			chosen tension branch, need not cover the
			complete spacetime. }
	\label{tab:warps-table}
\end{table}
The on-shell bulk action can be evaluated for all cases at once. Since the bulk Einstein equations fix $R_G=6\Lambda$, the Einstein--Hilbert density is proportional to $4\Lambda e^{2A}$. Then, equation \eqref{eq:warp-eq} implies
\begin{equation}\label{eq:identity}
 \frac{d}{d\rho}\left(\rho R_\gamma-2\eps e^{2A}\dot A\right)
 =4\Lambda e^{2A}.
\end{equation}
Integrating over $\rho$ from the lower endpoint of the coordinate range,
specified in the caption of Table \ref{tab:warps-table}, to the brane at $\rho=\bar\rho$, the lower EH contribution
vanishes. Combining its upper contribution with the EOW Gibbons--Hawking and tension terms gives
\begin{align}\label{eq:Wconstant}
 S_{tot}[G(\rho<\bar\rho,x)]
 &=S_0[\gamma]+\frac{\eps}{8\pi G}\int\! d^2x\sqq\,
 e^{2A}(\dot A-T_0)\big|_{\bar\rho},\\
 S_0[\gamma]&=\frac{\bar\rho}{16\pi G}
 \int\! d^2x\sqq R_\gamma.\label{eq:S0-general}
\end{align}
Comparing with the generating functional \eqref{eq:eff}, we can identify the following relation between the bulk and boundary variables\footnote{The relation $\Phi=2A(\bar{\rho})$ follows from identifying the brane metric in the forms \eqref{eq:conformal} and \eqref{eq:hatg-general} . A direct comparison between \eqref{eq:F} and \eqref{eq:warp-eq} implies $F(\Phi)=\dot{A}(\bar{\rho})$. Thus, we have that $\dot{\Phi}=2\dot{A}(\bar{\rho})$ and $d(2\bar{\rho})/d\Phi=1/F(\Phi)$, leading via \eqref{eq:Dgeneral} to the identification $D(\Phi)=2\bar{\rho}$. Note that the integration constants $D_0$ in section \ref{subsec:solving} are fixed precisely to account for the
prescribed lower-bound contribution in the evaluation of the on-shell action.}
\begin{equation}\label{eq:Dtobarrho-general}
	\Phi=2A(\bar\rho),\qquad 
	F(\Phi)=\dot A(\bar\rho), \qquad D(\Phi)=2\bar\rho. 
\end{equation}
Thus, we find that the generating functional matches the on-shell gravitational action with DBC\footnote{For $\Lambda=k=0$, we may identify $D_0=2\bar\rho$ and $\Phi^\star=\Phi_0=2A_0$ by matching the curvature coefficient and induced brane metric respectively.}
\begin{equation}\label{eq:Dirichletmatch}
	W[\gamma,\Phi]
	=S_{tot}[G(\rho<\bar\rho,x)].
\end{equation}
As one can see from \eqref{eq:saddle}, both NBC and CBC require the vanishing of the second term in \eqref{eq:Wconstant}, which in terms of the effective action is equivalent to the vanishing of the potential $V(\Phi)$ imposed by the set-free equation \eqref{eq:setfreeeq}, i.e.
\begin{equation}
	F(\Phi^{\star})=T_0.
\end{equation}
Therefore, the on-shell gravitational action with NBC or CBC evaluates to
\begin{equation}\label{eq:onshell-universal}
 S_{tot}[G(\rho<\bar\rho,x)]\big|_{\text{NBC/CBC}}
 =\frac{\bar\rho}{2 \kappa}\int\!\dd^2x\sqq R_\gamma=\begin{cases}& \frac{ck}{24\pi}V_2
 	D\big(\Phi^{\star}(T_0)\big) , \qquad k\neq 0,
 \\
& 0, \qquad  \qquad \qquad \qquad \;\;\, k=0,\end{cases}
\end{equation}
with $T_0= K/2$ for CBC, reproducing the set-free amplitudes \eqref{eq:boundary-qplus-amplitudes}:
\begin{equation}
	\boxed{S_{tot}[G(\rho<\bar\rho,x)]\big|_{\text{NBC/CBC}}=-i\log\mathcal A_{\text{NBC/CBC}}}
\end{equation}
Figures \ref{fig:ads-timelike}--\ref{fig:flat} collect the Penrose diagrams for the fourteen bulk geometries, indicating the constant curvature EOW branes and retained bulk regions used in the match above. We refer to \cite{Karch:2020iit,Spradlin:2001pw,Maldacena:2012xp,Gaur:2022yal,Gorbenko:2018oov,Lewkowycz:2019xse,Liu:2025cml,Ball:2019atb,Bhattacharjee:2022pcb} for a collection of works that have previously considered the shown slicings.


\clearpage
\section{Brane effective action from a fluctuating bulk cutoff}\label{sec:fluct}
In the previous section, we considered a special class of set-free saddles
with constant Weyl factor, corresponding to the warped bulk geometries \eqref{eq:warp} cut-off by an EOW brane inserted at a constant location. Terms involving spacetime derivatives of the Weyl factor (or cutoff
location) vanish on these saddles, allowing us to match exactly the on-shell
gravitational actions with DBC, NBC and CBC to the corresponding
boundary generating functional \eqref{eq:eff} and set-free amplitudes \eqref{eq:boundary-qplus-amplitudes}. In the set-free prescription \eqref{eq:setfree}, however, the previously fixed boundary data $\Phi(x)$ (and $\gamma(x)$ for NBC) are promoted to dynamical fields, with unrestricted spacetime dependence, and the generating functional $W[\gamma,\Phi]$ to an effective action. In the following, we argue that, from the bulk perspective, a more general strategy to derive the generating functional and corresponding effective action consists in extending the previous gravitational on-shell action calculation to a
position-dependent (i.e. fluctuating) cutoff.

Restricting again to the warped bulk ansatz \eqref{eq:warp}, with the warp factors and coordinate ranges specified in Table \ref{tab:warps-table},
we now place the brane at a cutoff location $\tilde{\rho}(x)$
with arbitrary dependence on the transverse coordinates
\begin{equation}\label{eq:graphdef}
	\text{EOW}: \qquad \rho=\tilde\rho(x)=\bar\rho+\tilde\phi(x).
\end{equation}
Here $\tilde\phi(x)$ denotes a fluctuation of the radial ($\varepsilon=1$) or time ($\varepsilon=-1$)
position around the constant $\bar\rho$. The induced
metric on the brane is
\begin{equation} \label{eq:gfluct}
	g_{\mu\nu}
	=e^{2A(\tilde\rho)}\gamma_{\mu\nu}
	+\eps\partial_\mu\tilde\rho\,\partial_\nu\tilde\rho.
\end{equation}
The on-shell bulk action \eqref{eq:action} with DBC thus defines the semi-classical generating functional
\begin{equation}
	S_{tot}[G(\rho<\tilde{\rho}(x),x)]=W[\gamma,\tilde{\rho}].
\end{equation}
Evaluating the Einstein--Hilbert, Gibbons--Hawking and tension terms gives\footnote{The lower bound of integration in the EH term is again chosen to be the lower endpoint of the slicing coordinate range, where its contribution vanishes.}
\begin{equation}\label{eq:bulk-fluct}
\boxed{\begin{aligned}
 W[\gamma,\tilde\rho]=\frac1{16\pi G}\int\!\dd^2x\sqq\Bigg[&\tilde\rho R_\gamma+2\eps\dot A e^{2A}-2\eps T_0e^{2A}\sqrt{1+\eps e^{-2A}(\nabla\tilde\rho)^2}
 \\
 &+\frac{2\dot A(\nabla\tilde\rho)^2}{1+\eps e^{-2A}(\nabla\tilde\rho)^2}
 +\frac{\eps e^{-2A}\nabla^\mu\tilde\rho\nabla_\mu((\nabla\tilde\rho)^2)}
 {1+\eps e^{-2A}(\nabla\tilde\rho)^2}\Bigg]\Bigg|_{\rho=\tilde\rho}
\end{aligned}}
\end{equation}
Appendix \ref{app:bulk} provides some details regarding this calculation for general
$(\Lambda,\eps,k)$. Note that, in deriving \eqref{eq:bulk-fluct}, we have assumed neither small fluctuations
nor a large value for the constant $\bar\rho$. Given the closed-form result \eqref{eq:bulk-fluct}, we identify three physically interesting regimes:
\begin{enumerate}
	\item Derivative expansion: the position-dependent cutoff location $\tilde{\rho}(x)$ varies
	slowly over the transverse coordinates $x^{\mu}$, i.e. $|\nabla_{\mu}\tilde\rho|\ll1$.
	\item Asymptotic expansion: the brane is close to an asymptotic boundary, i.e. large $\bar\rho\gg1$
	or equivalently small $\epsilon=e^{-A(\bar{\rho})}\ll1$. Note that this expansion is not available for all $(\Lambda,\eps,k)$ cases without some additional analytic continuation.
	\item Small fluctuation expansion: the brane fluctuations around the constant cutoff $\bar{\rho}$ are small, i.e. $|\tilde\phi|\ll1$.
\end{enumerate}
To compare \eqref{eq:bulk-fluct} to the results of section
\ref{subsec:solving},
where we used a derivative expansion ansatz, we first consider the first of the three regimes. 
Expanding
\eqref{eq:bulk-fluct} through four derivatives of the
cutoff position and integrating by parts a four derivative term gives
\begin{align}\label{eq:bulkderivativegeneral}
	W[\gamma,\tilde{\rho}]=\frac1{16\pi G}\int\!\dd^2x\sqq\Bigg[
	&\tilde\rho R_\gamma
	+2\eps e^{2A}(\dot A-T_0)
	+(2\dot A-T_0)(\nabla\tilde\rho)^2\nonumber\\
	&+\eps e^{-2A}\left(
	\frac{T_0}{4}(\nabla\tilde\rho)^4
	-(\nabla\tilde\rho)^2\Box\tilde\rho
	\right)\Bigg]\Bigg|_{\rho=\tilde{\rho}}
	\nonumber\\
	&+\text{six and higher derivatives}.
\end{align}
Comparing the induced metric on the brane in the forms \eqref{eq:conformal} and \eqref{eq:gfluct}, we infer that, \emph{at lowest order in derivatives}, $\Phi=2A(\tilde\rho)$
and, using \eqref{eq:F}, \eqref{eq:Dgeneral} and \eqref{eq:warp-eq},
\begin{equation}\label{eq:Dmatch}
	\tilde\rho=A^{-1}(\Phi/2)=\frac{1}{2}D(\Phi),\qquad
	4\eps e^{2A}(\dot A-T_0)\big|_{\rho=\tilde{\rho}}=V(\Phi).
\end{equation}
This allows us to match the curvature coupling and potential of the generating functional
\eqref{eq:eff}. Notice also the analogous derivative structures in $W[\gamma,\Phi]$: the term proportional to $(\nabla\tilde\rho)^2$ in \eqref{eq:bulkderivativegeneral} relates to the kinetic sector $\sim E(\Phi) (\nabla \Phi)^2$, while the quartic-gradient and gradient--Laplacian terms in \eqref{eq:bulkderivativegeneral} correspond to the curvature-independent structures in \eqref{eq:fourderivativegeneral}. To compare the derivative terms between
$W[\gamma,\tilde\rho]$ and $W[\gamma,\Phi]$ exactly,
it is necessary to determine the derivative corrections in the relation between the Weyl factor and cutoff location
\begin{equation} \label{eq:Phi2Aderivatives}
	\Phi=2A(\tilde\rho)+\text{derivatives}
\end{equation}
by solving for $x(w)$ and $\Phi(\tilde{\rho})$ in\footnote{The change to conformal
	gauge is local. Global identifications and moduli must also
	be retained when present.}
\begin{equation} \label{eq:confgaugefluct}
	e^{\Phi(w)}\gamma_{\mu\nu}(w)\dd w^\mu\dd w^\nu
	=\Big[
	e^{2A(\tilde\rho(x))}\gamma_{\mu\nu}(x)
	+\eps\partial_\mu\tilde\rho(x)\partial_\nu\tilde\rho(x)
	\Big]\dd x^\mu\dd x^\nu
\end{equation}
Moreover, more information is needed about the function $E(\Phi)$, which is left undetermined by the strategy of section \ref{subsec:solving}.
Assuming the complete functionals $W[\gamma,\Phi]$ and $W[\gamma,\tilde{\rho}]$ match after this change
of variables, the set-free proposal \eqref{eq:setfree} can  be recast in the form
\begin{equation}\label{eq:setfreetilderho}
	\begin{aligned}
		\mathcal A_{\text{NBC}}
		&=\int\mathcal D\gamma\,\mathcal D\tilde\rho\,
		e^{iW[\gamma,\tilde\rho]},\\
		\mathcal A_{\text{CBC}}(\gamma)
		&=\int\mathcal D\tilde\rho\,
		e^{iW[\gamma,\tilde\rho]\big|_{T_0=K/2}}.
	\end{aligned}
\end{equation}
Note that we dropped the Jacobian between $\mathcal{D}\tilde{\rho}$ and $\mathcal{D}\Phi$. In the semi-classical limit, this is a reasonable assumption, because it is of order $\mathcal{O}(1)$, while $W$ is of order $\mathcal{O}(1/G)\sim\mathcal{O}(c)$. Having shown that $W[\gamma,\Phi]=W[\gamma,\tilde{\rho}]$ at least \emph{up to derivative corrections}, it is no surprise that the constant Weyl factor/cutoff location set-free amplitudes \eqref{eq:boundary-qplus-amplitudes} can be equivalently obtained through \eqref{eq:setfreetilderho}.

\subsection{Asymptotic limit and small fluctuations: JT and Liouville gravity}\label{subsec:smallfluct}

\paragraph{Asymptotic expansion.} We next consider the cases $\eps\Lambda=-1$ and $\Lambda=0$, $k=\eps$, which admit a real large $A(\bar{\rho})$
limit. For $\eps \Lambda=-1$, the asymptotic timelike boundary of AdS$_3$ ($\Lambda=-1$, $\eps=1$) or the asymptotic future spacelike boundary of dS$_3$ ($\Lambda=1$, $\eps=-1$) is reached as $\bar{\rho}\rightarrow \infty$, while the same limit reaches (portions of) the null asymptotic boundary for $\Lambda=0$, $k=\eps$, as shown in figures \ref{fig:ads-timelike}, \ref{fig:ds} and \ref{fig:flat} respectively. The remaining $\eps\Lambda=1$ and $\Lambda=k=0$ cases do not possess this limit within their real slicing ranges.
For $\eps\Lambda=-1$, the asymptotic expansion of
\eqref{eq:bulk-fluct} takes the form\footnote{Using $e^{A(\bar\rho)}=\epsilon^{-1}$,
	we have the exact identity
	$e^{A(\tilde\rho)}
	=\epsilon^{-1}(\cosh\tilde\phi
	+\sqrt{1+\eps k\epsilon^2}\sinh\tilde\phi)$,
	which we expand for small $\epsilon$.}

\begin{align} \label{eq:Wtilderhoasym}
	\varepsilon \Lambda=-1: \qquad W[\gamma,\tilde{\rho}]
	=&\frac{1}{16\pi G}\int\!\dd^2x\sqq\Bigg\{
	(\bar\rho+\tilde\phi)R_\gamma
	+\frac{2\eps(1-T_0)}{\epsilon^2}e^{2\tilde\phi}
	+k+k(1-T_0)(e^{2\tilde\phi}-1)
	\nonumber\\
	&+(2-T_0)(\nabla\tilde\phi)^2+\epsilon^2 \eps \Bigg[
	-\frac{k^2}{4}\big[e^{-2\tilde\phi}+(1-T_0)\sinh(2\tilde\phi)\big]
	+k e^{-2\tilde\phi}(\nabla\tilde\phi)^2
	\nonumber\\
	&\qquad\qquad
	+e^{-2\tilde\phi}\left(
	\frac{T_0}{4}(\nabla\tilde\phi)^4
	-(\nabla\tilde\phi)^2\Box\tilde\phi
	\right)\Bigg]\Bigg\}
	+O(\epsilon^4).
\end{align}
For $\Lambda=0$, $k=\eps$, we instead have
\begin{align}\label{eq:Wtilderhoasymflat}
	\Lambda=0, \; k=\varepsilon: \qquad W[\gamma,\tilde{\rho}]
	=&\frac1{16\pi G}\int\!\dd^2x\sqq\Bigg\{
	(\bar\rho+\tilde\phi)R_\gamma+2\eps\left[\frac{\epsilon-T_0}{\epsilon^2}
	+\left(1-\frac{2T_0}{\epsilon}\right)\tilde\phi
	-T_0\tilde\phi^2\right]\nonumber\\
	&+\left(-T_0+2\epsilon-2\epsilon^2\tilde\phi
	+2\epsilon^3\tilde\phi^2\right)(\nabla\tilde\phi)^2\nonumber\\
	&+\epsilon^2 \eps(1-2\epsilon\tilde\phi)
	\left[\frac{T_0}{4}(\nabla\tilde\phi)^4
	-(\nabla\tilde\phi)^2\Box\tilde\phi\right]\Bigg\}
	+O(\epsilon^4).
\end{align}
To compare the asymptotic behaviour of the higher derivative terms between $W[\gamma,\Phi]$ (given by \eqref{eq:fourderivative} and \eqref{eq:fourderivativeflatasym}) and $W[\gamma,\tilde{\rho}]$, we use \eqref{eq:Phisigmaeps} and \eqref{eq:Phi2Aderivatives}, which combine to
\begin{equation} \label{eq:sigmatildephirel}
	\sigma=2\log\epsilon +\Phi=2\log\epsilon+2A(\bar{\rho}+\tilde{\phi})+\text{derivatives}.
\end{equation}
The derivative corrections in this relation, including those arising
from the change to conformal gauge in
\eqref{eq:confgaugefluct}, start at order
$\mathcal{O}(\epsilon^2)$ for both asymptotic regimes $\eps \Lambda=-1$ and $\Lambda=0$, $k=\eps$.

For $\eps\Lambda=-1$, the value \eqref{eq:saddle} of the tension on an NBC/CBC saddle and the relation \eqref{eq:sigmatildephirel} between the cutoff fluctuation $\tilde{\phi}$ and the shifted Weyl mode $\sigma$ have the following asymptotic behaviour
\begin{equation}
	\varepsilon \Lambda=-1: \qquad T_0=1+\mathcal{O}(\epsilon^2), \qquad \sigma=2\tilde{\phi}+\mathcal{O}(\epsilon^2).
\end{equation} 
The kinetic term in \eqref{eq:Wtilderhoasym} thus starts at order $\mathcal{O}(1)$ and justifies our previous assumption $E(\Phi)=1+\mathcal{O}(\epsilon^2)$ in \eqref{T0Easycurved}. The four-derivative terms in \eqref{eq:Wtilderhoasym} are suppressed by $e^{-\Phi}=O(\epsilon^2)$, consistent with \eqref{eq:fourderivative}. Each further order in the asymptotic expansion \eqref{eq:Wtilderhoasym} brings another power of $\epsilon^2$ and new derivative structures involving two additional derivatives of the cutoff fluctuation. In other words, terms of order $\mathcal{O}(\epsilon^{2n})$ contain at most $2+2n$ derivatives. As we observed just after \eqref{eq:fourderivative}, the $T\bar{T}$-like trace flow equation \eqref{eq:weyl-flow} implies the same asymptotic derivative counting for $W[\gamma,\Phi]$. 

From \eqref{eq:saddle} and \eqref{eq:sigmatildephirel}, we infer that the $\Lambda=0$, $k=\varepsilon$ case has the following asymptotics
\begin{equation} \label{eq:flatsigmatildephi}
	 \Lambda=0, \; k=\varepsilon: \qquad T_0\sim\mathcal{O}(\epsilon),\qquad \sigma=2\epsilon \tilde{\phi}+\mathcal{O}(\epsilon^2).
\end{equation}
It is therefore not possible to keep both the Weyl mode $\sigma$ and cutoff fluctuation $\tilde{\phi}$ finite and non-zero as $\epsilon \rightarrow 0$. To establish a comparison with the findings of section \ref{subsec:solving}, here we consider holding the cutoff fluctuation $\tilde{\phi}$ fixed while taking $\epsilon$ and thus $\sigma$ small.
Thus, the kinetic term in \eqref{eq:Wtilderhoasymflat} starts at order $\mathcal{O}(\epsilon)$, consistent with our assumption $E(\Phi)=e^{\sigma/2}\epsilon^{-1}+\mathcal{O}(1)$ in \eqref{T0Easyflat}. The gradient-Laplacian and quartic-gradient terms in \eqref{eq:Wtilderhoasymflat} are suppressed by $O(\epsilon^2)$ and $O(\epsilon^3)$ respectively. More generally, terms of order $\mathcal{O}(\epsilon^{n})$ in $W[\gamma,\tilde{\rho}]$ contain at most $1+n$ derivatives of the cutoff fluctuation for odd $n$ and $2+n$ for even $n>0$. The curvature-independent higher derivative terms in \eqref{eq:fourderivativeflatasym} reproduce this counting through four derivatives, since $\nabla\Phi \sim \mathcal{O}(\epsilon)$. 

We now investigate the strict asymptotic limit $\epsilon \rightarrow 0$. We define the action $\hat{S}$ by subtracting from the full functional \eqref{eq:bulk-fluct} its restriction to constant cutoff and unit tension,
\begin{equation} \label{eq:hatSWWT01}
	\hat S[\gamma,\tilde\phi]
	=W[\gamma,\bar\rho+\tilde\phi]
	-\left.W[\gamma,\bar\rho]\right|_{T_0=1}.
\end{equation}
For $\eps \Lambda=-1$, its asymptotic limit is given by the Liouville action
\begin{equation} \label{eq:asyLioufluct}
	\varepsilon \Lambda=-1: \qquad \lim_{\epsilon\to0}\hat S[\gamma,\tilde\phi]
	=\frac1{16\pi G}\int\!\dd^2x\sqq
	\left[
	\tilde\phi R_\gamma
	+(\nabla\tilde\phi)^2
	-2\eps\tau e^{2\tilde\phi}
	\right]=S_L[\gamma,\tilde{\phi}],
\end{equation}
where we let $T_0=1+\epsilon^2 \tau +\mathcal{O}(\epsilon^4)$ for general real $\tau$. The cutoff fluctuation $\tilde{\phi}$ takes the role of the Liouville field. On the constant-cutoff NBC/CBC saddles \eqref{eq:saddle}, $T_0=\sqrt{1+\eps k\epsilon^2}$ and $\tau=\eps k/2$. For the asymptotic limit of the $\Lambda=0$, $k=\eps$ case, the appropriate reference
tension is the background value $\epsilon$, rather than unity.
We thus define the reference-subtracted action
\begin{equation} \label{eq:hatSepsilon}
\hat S_{\epsilon}[\gamma,\tilde\phi]
=W[\gamma,\bar\rho+\tilde\phi]
-\left.W[\gamma,\bar\rho]\right|_{T_0=\epsilon},
\end{equation}
whose asymptotic limit yields instead the Jackiw-Teitelboim (JT) action
\begin{equation}\label{eq:flatJTasymptotic}
	\Lambda=0,\; k=\varepsilon \qquad
\lim_{\epsilon\to0}\hat S_{\epsilon}[\gamma,\tilde\phi]
=\frac1{16\pi G}\int\!\dd^2x\sqq
\left[\tilde\phi(R_\gamma-2\eps)-2\eps\tau\right].
\end{equation}
Here we let $T_0=\epsilon+\tau\epsilon^2+O(\epsilon^3)$. The cutoff fluctuation $\tilde{\phi}$ plays the role of the JT dilaton. On the constant-cutoff NBC/CBC saddles \eqref{eq:saddle},
$T_0=\epsilon$ and $\tau=0$. 

\paragraph{Small fluctuations.} We can identify a common small-fluctuation limit at finite
constant cutoff, i.e. valid even deep inside the bulk, for all $(\Lambda,\eps,k)$ cases considered
in section \ref{sec:geometries}, since the
asymptotic expansion is not required. We expand \eqref{eq:bulk-fluct} about a constant-cutoff brane satisfying NBC/CBC, with $\dot A(\bar\rho)=T_0\ne0$ and $\epsilon=e^{-A(\bar\rho)}$ held finite. For compactness, we use the reference-subtraction \eqref{eq:hatSWWT01} for all cases (including $\Lambda=0$). The expansion through linear order gives the JT theory:
\begin{equation} \label{eq:bulk-small-JT}
	\hat S[\gamma,\tilde\phi]
	=\frac1{16\pi G}\int\!\dd^2x\sqq
	\left[
	2\eps(1-T_0)e^{2A(\bar\rho)}
	+\tilde\phi(R_\gamma-2k)
	\right]+O(\tilde\phi^2).
\end{equation}
The term linear in $\tilde\phi$ is the JT coupling, with the fluctuation taking the role of the dilaton. Through quadratic order, we obtain the additional term
\begin{equation} \label{eq:bulk-small-quadratic}
	\hat S[\gamma,\tilde\phi]
	=\frac1{16\pi G}\int\!\dd^2x\sqq
	\left[
	2\eps(1-T_0)e^{2A(\bar\rho)}
	+\tilde\phi(R_\gamma-2k)
	+T_0\big((\nabla\tilde\phi)^2-2k\tilde\phi^2\big)
	\right]+O(\tilde\phi^3).
\end{equation}
Rewriting the potential in exponential form, we recognize the resulting action as a Liouville theory through quadratic order:
\begin{align} \label{eq:bulk-small-Liouville}
	\hat S[\gamma,\tilde\phi]
	=&\frac1{16\pi G}\int\!\dd^2x\sqq
	\left[
	2\eps(1-T_0)e^{2A(\bar\rho)}
	+\frac{k}{T_0}
	\right] \nonumber
	\\
	&+\frac1{16\pi G}\int\!\dd^2x\sqq
	\left.\left[
	\tilde\phi R_\gamma
	+T_0(\nabla\tilde\phi)^2
	-\frac{k}{T_0}e^{2T_0\tilde\phi}
	\right]\right|_{O(\tilde\phi^2)}+O(\tilde\phi^3).
\end{align}
The divergent part of the fluctuation-independent terms in the first line vanishes on the NBC/CBC saddles \eqref{eq:saddle} for $\eps\Lambda=-1$. Using instead the reference subtraction \eqref{eq:hatSepsilon}, the same Liouville structure arises in $\hat{S}_{\epsilon}[\gamma,\tilde \phi]$, with the fluctuation-independent divergence cancelling between the constant term and the Liouville potential for $\Lambda=0$, $\eps=k$ with \eqref{eq:saddle}.

\paragraph{Summary and relation to previous results.}
For the asymptotic ($\epsilon\rightarrow 0$) timelike branes in AdS$_3$ and spacelike branes in
dS$_3$ ($\eps\Lambda=-1$) considered in section \ref{sec:geometries}, we showed in \eqref{eq:asyLioufluct} that finite fluctuations $\tilde{\phi}$ are governed by a Liouville theory. For timelike $dS_2$ branes and spacelike $H_2$ branes in 3D Minkowski space ($\Lambda=0$, $k=\eps$), also introduced in section \ref{sec:geometries}, finite fluctuations $\tilde{\phi}$ are controlled asymptotically by JT gravity, as found in \eqref{eq:flatJTasymptotic}. On the other hand, at finite cutoff $\bar{\rho}$, small fluctuations $\tilde{\phi}$
about the NBC/CBC backgrounds of
section \ref{sec:geometries} are described by JT at linear
order and Liouville theory through quadratic order, as shown in \eqref{eq:bulk-small-JT} and \eqref{eq:bulk-small-Liouville} respectively. The last statement holds for either signature and all admitted bulk cosmological constants. 

The JT description of
small radial fluctuations for $(A)dS_2$ branes in AdS$_3$ was studied in the wedge setups of
\cite{Geng:2022slq,Geng:2022tfc,Deng:2022yll,Aguilar-Gutierrez:2023tic},
while JT gravity from small fluctuations of hyperbolic
and $dS_2$ branes in flat three-dimensional bulk
was obtained in \cite{Bhattacharjee:2022pcb}. In \cite{Neuenfeld:2024gta}, the JT small-fluctuation limit
was extended to timelike NBC EOW branes with arbitrary
bulk cosmological constant, while an asymptotic
Liouville limit was derived for AdS$_3$ through quadratic order in fluctuations.
Our finite-cutoff analysis extends these small-fluctuation
results to spacelike branes and to include the Liouville description through
quadratic order in $\tilde{\phi}$ for all admitted choices of
$(\varepsilon,\Lambda,k)$. Our asymptotic results, on the other hand,
establish a Liouville theory for $\eps\Lambda=-1$ and
JT gravity for $\Lambda=0$, $k=\eps$, even at finite fluctuations of the bulk cutoff, i.e. \emph{without} requiring a small-fluctuation expansion. A related derivation of a Liouville-like theory
coupled to brane matter, with applications to
inflationary brane cosmology, was presented in
\cite{Fujiki:2026pzs}.

Our derivation for asymptotic timelike branes in AdS$_3$
\cite{Callebaut:2025thw,Callebaut:2026hso} and its
extension to spacelike branes in dS$_3$ (which may also be trivially obtained via analytic continuation of the bulk curvature radius \cite{Skenderis:2002wp}) use general Fefferman-Graham (FG) data and the relation between a fluctuating
cutoff and the (A)dS$_3$ Brown-Henneaux diffeomorphisms \cite{Brown:1986nw,Spradlin:2001pw}, establishing a more rigorous holographic interpretation in terms of the Liouville description of the CFT's integrated Weyl anomaly.
In the following section, dedicated to the holographic interpretation of our set-free proposal, we show how these JT and Liouville
descriptions also emerge from the holographic perspective.

\section{Holographic interpretation}\label{sec:holo}

The Hamiltonian constraint \eqref{eq:gauss} governs the evolution
of the semi-classical gravitational path integral with
DBC \eqref{eq:Dirichlet} along a chosen slicing coordinate.
In section \ref{sec:flow}, we have shown how this constraint can be universally
translated into a generalized $T\bar{T}$ trace flow on $g$,
\eqref{eq:trace-general}, or a $T\bar{T}$-like trace flow
on $\gamma$, \eqref{eq:weyl-flow}, for the stress tensor
of the boundary theory defined by the Dirichlet
gravitational path integral. 
From a boundary QFT perspective, the generalized
	$T\bar T$-like trace flow extends the holographic
	RG description of the asymptotic Hamiltonian
	constraint \cite{deBoer:1999tgo,Freidel:2008sh}
	to finite cutoff. 
A complete holographic interpretation requires
identifying the seed theory, its state or preparation,
and a dictionary relating bulk and boundary observables. The trace flow
constrains the Weyl response of this seed when the
deformation is removed, but does not by itself fully determine
the undeformed theory. In the following, we assume the DBC	 dictionaries discussed
below, which provide a CFT seed, either directly, by joining
different deformation trajectories, or through an
appropriate Carrollian limit.  The deformation of the chosen seed CFT describes
moving the boundary into the bulk, supplemented where
necessary by prescriptions specific to the corresponding
dictionary. The subsequent transition to NBC or CBC
amounts to promoting the corresponding geometric sources
of the boundary theory to dynamical fields.
The finite-cutoff deformation and the setting-free
prescription thus play distinct roles.
Our proposal \eqref{eq:setfree} therefore identifies
NBC/CBC 3D gravity with the corresponding
$T\bar{T}$-like deformed CFT set free: 
\begin{equation}
			\boxed{\text{3D gravity with NBC/CBC}\\=\text{$T\bar T$-like deformed CFT$_2$ set free}} \, . 
\end{equation}
Without assuming a CFT seed for the DBC theories,
a more conservative version of our proposal identifies
the boundary dual as a $T\bar{T}$-like deformed QFT set free.

In section \ref{subsec:common-holo}, we formulate this
proposal more precisely by specifying the Dirichlet
holographic dictionaries, allowing us to recover the previously
obtained effective action \eqref{eq:eff} and NBC/CBC amplitudes \eqref{eq:boundary-qplus-amplitudes} on
maximally symmetric backgrounds through an independent
boundary calculation.
We then study the asymptotic Weyl response in
section \ref{subsec:anomaly-seed}, identifying its
Liouville description for $\eps\Lambda=-1$ and
a JT-type limit for flat bulk.
Section \ref{subsec:matter-gravity} finally presents
three complementary descriptions of the effective
boundary theory as matter coupled to 2d gravity,
with a $T\bar{T}$-like deformed, $T\bar{T}$-deformed
or undeformed CFT matter sector interacting with a
corresponding dilaton gravity theory, whose asymptotic
form is governed by the Weyl response of the seed theory.

\subsection{Setting the $T\bar{T}$-like deformed CFT free for NBC and CBC}\label{subsec:common-holo}
Assuming the corresponding holographic dictionaries,
we identify the Dirichlet gravitational path integral,
defining a gravitational partition function for
$\varepsilon=1$ or wavefunctional for $\varepsilon=-1$,
with the partition function of a $T\bar{T}$-like
deformed CFT on a Lorentzian or Euclidean boundary
geometry respectively,
\begin{equation}\label{eq:DBC-QFT}
	\boxed{\mathcal A_D(\gamma,\Phi)=Z_{T\bar T\text{-like}}(\gamma,\Phi),\qquad W[\gamma,\Phi]=W_{T\bar T\text{-like}}[\gamma,\Phi]}
\end{equation}
The expectation value of the stress-tensor of the $T\bar{T}$-like deformed CFT,
\begin{equation}
	\langle T_{\mu\nu}\rangle=\frac{4\pi}{\sqq}\frac{\delta W_{T\bar{T}\text{-like}}[\gamma,\Phi]}{\delta \gamma^{\mu\nu}},
\end{equation}
obeys the trace flow equation \eqref{eq:weyl-flow}, i.e.
\begin{equation} \label{eq:weyl-flownew}
	\begin{aligned}
			T_0\vev{T_{\mu\nu}\gamma^{\mu\nu}}={}&-\frac c{12}(R_\gamma-\Box\Phi)
			+\frac c6e^\Phi(\eps T_0^2+\Lambda)\\
			&+t e^{-\Phi}\vev{T_{\mu\nu}T_{\alpha\beta}
				\gamma^{\mu\alpha}\gamma^{\nu\beta}-(T_{\mu\nu}\gamma^{\mu\nu})^2}.
	\end{aligned}
\end{equation}
We can thus reformulate the proposal of section \ref{sec:settingfree} as follows: the gravitational path integral with NBC or CBC is obtained by setting the $T\bar{T}$-like deformed CFT free,
\begin{equation}\label{eq:holographicsetfree}
\boxed{\begin{aligned}\mathcal A_{CBC}(\gamma)&=\int\mathcal D\Phi\, Z_{T\bar T\text{-like}}[\gamma,\Phi]\big|_{T_0=K/2},\\
\mathcal A_{NBC}&=\int\mathcal D\gamma\,\mathcal D\Phi\,
  Z_{T\bar T\text{-like}}[\gamma,\Phi].
\end{aligned}}
\end{equation}
For the $\varepsilon \Lambda=-1$ case, 
i.e.~timelike branes in $AdS_3$ and spacelike branes in $dS_3$, the seed theory is identified with a holographic CFT via the asymptotic $\epsilon\rightarrow0$ limit
\begin{equation} \label{varepsilonLambda-1seedCFT}
	\varepsilon\Lambda=-1: \qquad \lim\limits_{\epsilon \rightarrow 0}Z_{T\bar{T}-\text{like}}(\gamma,\Phi=\sigma-2\log\epsilon)=Z^{(T_0)}_{CFT}(\gamma,\sigma).
\end{equation}
From the DBC perspective, the $T_0$ superscript in $Z^{(T_0)}_{CFT}(\gamma,\sigma)$ denotes a particular choice of subtraction scheme. As known from holographic renormalization, requiring $W_{CFT}^{(T_0)}=-i\log Z^{(T_0)}_{CFT}$ to be free of power-law divergences requires $T_0=1+\mathcal{O}(\epsilon^2)$, with $T_0=1$ corresponding to the standard choice \cite{Balasubramanian:1999re,Skenderis:2002wp}.
The $(\Lambda=-1,\varepsilon=1)$ case relies on the standard AdS$_3$/CFT$_2$ dictionary: AdS$_3$ with DBC at the asymptotic timelike boundary is dual to a 2d CFT on the fixed conformal boundary. When the tension is replaced by the standard holographic counterterm ($T_0=1$), the Dirichlet theory at finite cutoff is dual to the holographic $T\bar T$-deformed CFT$_2$ of \cite{McGough:2016lol}. Its general-tension version, setting-free prescription and matter/gravity splits are discussed in \cite{Callebaut:2025thw,Callebaut:2026hso}. The $(\Lambda=1,\varepsilon=-1)$ case assumes the dS$_3$/CFT$_2$ dictionary
of \cite{Strominger:2001pn}: the 3D gravitational path integral with DBC at future spacelike infinity, defining a gravitational wavefunctional, is identified with the partition function of a Euclidean CFT$_2$, generally
non-unitary and potentially possessing complex conformal
data. For some finite time/$T\bar{T}$ constructions, see e.g. \cite{Chen:2023eic,Godet:2024ich,Araujo-Regado:2025elv}.
\par The remaining cases do not admit the same direct
asymptotic identification \eqref{varepsilonLambda-1seedCFT}
and require additional prescriptions.
For $\varepsilon\Lambda=1$, both proposed holographic
dictionaries start from the standard AdS$_3$/CFT$_2$
setup, corresponding to $(\Lambda=-1,\eps=1)$ in our
conventions, and involve joining two deformation
trajectories.

\begin{figure}[t]
	\centering
	\includegraphics[width=0.7\textwidth]{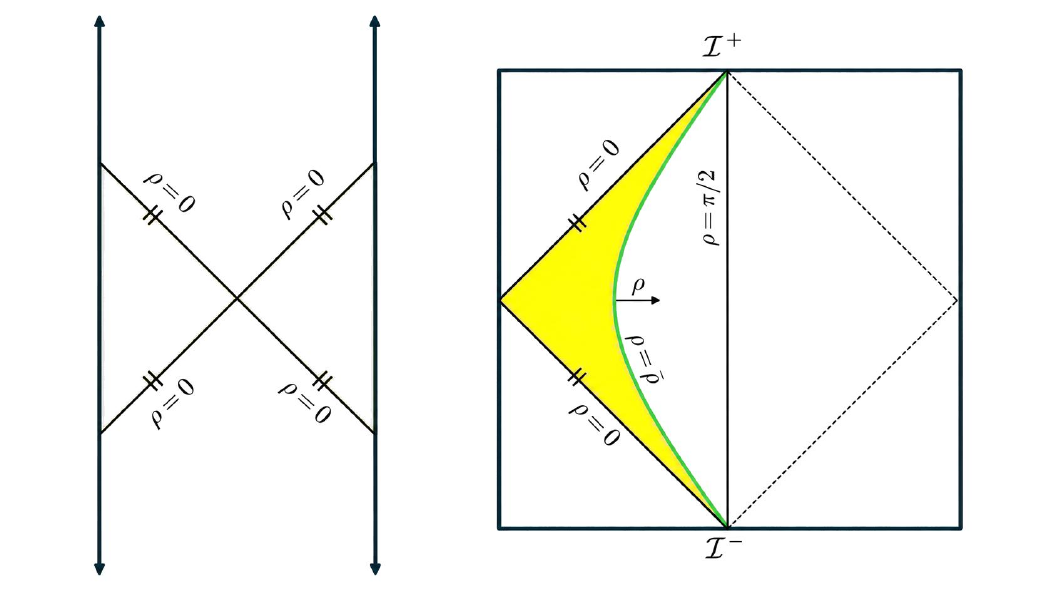}
	\caption{The $T\bar{T}+\Lambda$ implementation of the dS/dS construction joins the
		$(\Lambda,\eps)=(-1,+1)$ and $(+1,+1)$
		$T\bar T$-like flows on $dS_2$ slices ($k=1$).
		The diagrams are adapted from figures
		\ref{fig:ads-timelike}(c) and
		\ref{fig:ds-timelike}(a), respectively.
		The double ticks indicate the identification
		of the shrinking-radius $\rho=0$ boundaries.
		On the $(\Lambda,\eps)=(+1,+1)$ side,
		the green curve represents the cutoff brane
		at $\rho=\bar\rho$, and yellow denotes the
		retained region.}
	\label{fig:dsdsTTbar}
\end{figure}

For timelike branes in dS$_3$ $(\Lambda=1,\eps=1)$, a possible holographic
dictionary is provided by the dS/dS proposal
\cite{Alishahiha:2004md}. Its $T\bar T+\Lambda$
construction starts from an AdS$_3$/CFT$_2$ seed
and joins two deformation flows
\cite{Gorbenko:2018oov,Coleman:2021nor}.
It involves evolving the CFT$_2$ dual to AdS$_3$
on $dS_2$ slices along the
$(\Lambda=-1,\eps=1)$ $T\bar T$-like flow,
with warp factor $e^A=\sinh\rho$ in the bulk geometry \eqref{eq:warp} (see Table \ref{tab:warps-table}), up to the shrinking-radius
limit $\rho\rightarrow0$ ($\epsilon\rightarrow\infty$),
and then switching to the $(\Lambda=1,\eps=1)$
$T\bar T$-like flow, with $e^A=\sin\rho$,
to evolve the $dS_2$ slices into the dS$_3$ throat.
To join the trajectories and fix the reference data,
the partition functions are matched in this
shrinking-radius limit:
\begin{equation}
	\eps=1,\quad k=1:\qquad
	\lim_{\Phi\rightarrow-\infty}
	Z^{(\Lambda=1)}_{T\bar T\text{-like}}(\gamma,\Phi)
	=
	\lim_{\Phi\rightarrow-\infty}
	Z^{(\Lambda=-1)}_{T\bar T\text{-like}}(\gamma,\Phi).
\end{equation}
The corresponding geometric construction is
illustrated in figure \ref{fig:dsdsTTbar}.

\begin{figure}[t]
	\centering
	\includegraphics[width=0.8\textwidth]{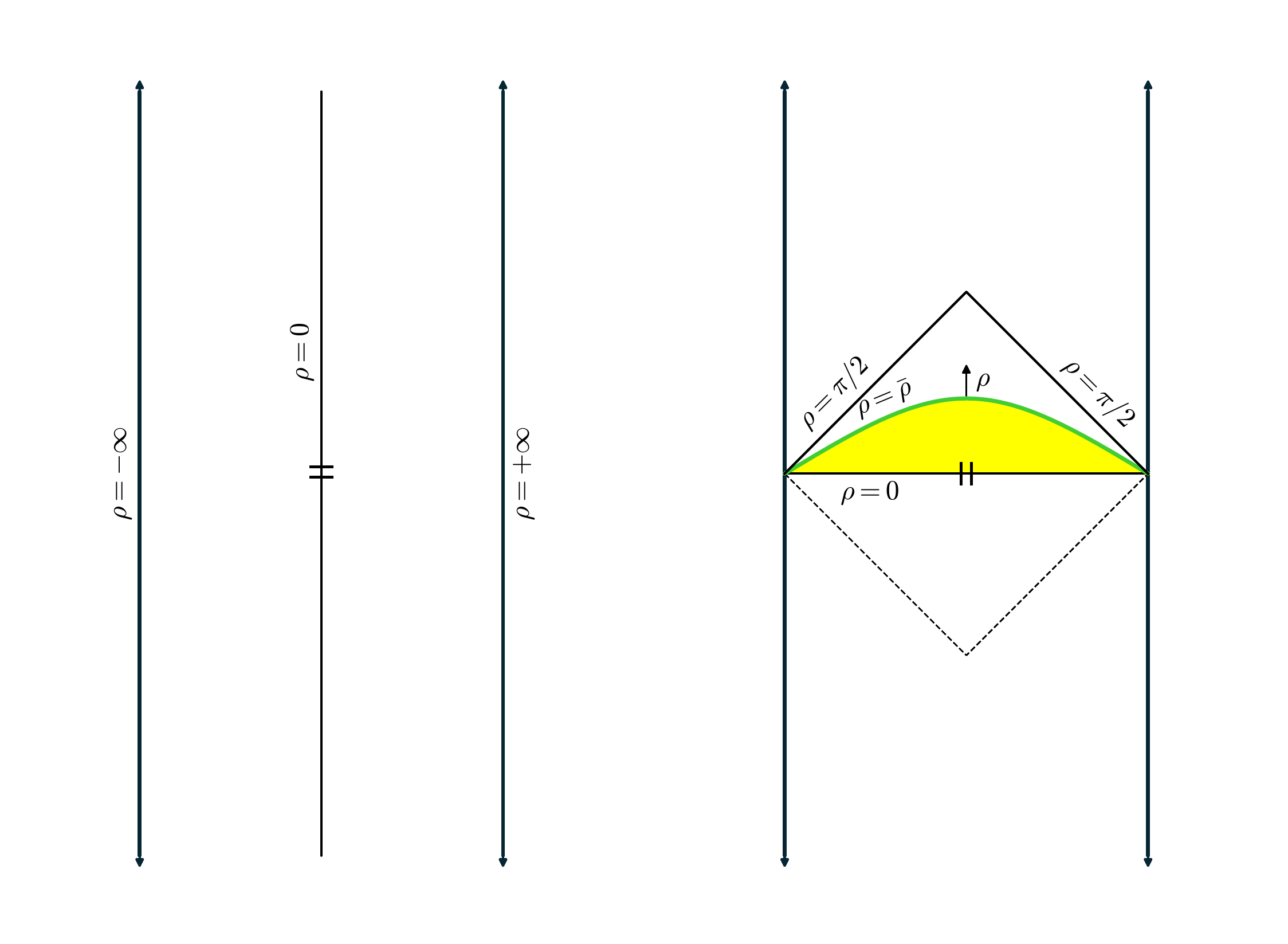}
	
	\caption{Cauchy slice holography construction joining
		the Euclidean continuation of the
		$(\Lambda,\eps)=(-1,+1)$ flow to the
		$(\Lambda,\eps)=(-1,-1)$ Lorentzian flow
		on spacelike $H_2$ slices ($k=-1$).
		The diagrams are adapted from figures
		\ref{fig:ads-timelike}(a) and
		\ref{fig:ads-spacelike}(b), respectively.
		The left panel uses the Lorentzian Penrose diagram
		to represent the geometry underlying the
		Euclidean preparation.
		The double ticks identify the unit-radius
		$\rho=0$ slices, where the extrinsic curvature
		vanishes.
		On the $(\Lambda,\eps)=(-1,-1)$ side,
		the green curve represents the cutoff brane
		at $\rho=\bar\rho$, and yellow denotes the
		retained region.}
	\label{fig:cauchyslice}
\end{figure}

Similarly, within the framework of Cauchy slice holography
\cite{WallAraujo-Regado:2022gvw}, a Lorentzian
bulk wavefunction in AdS$_3$ can be obtained
by sufficiently deforming the Euclidean CFT$_2$
dual to AdS$_3$, thus providing a candidate
DBC dictionary for the $(\Lambda=-1,\eps=-1)$
case, describing spacelike branes in AdS$_3$.
In our conventions, this involves a deformation
along the Euclidean continuation of the
$(\Lambda=-1,\eps=1)$ $T\bar T$-like flow,
which moves the cutoff slice inward through
Euclidean AdS$_3$, followed by a continuation
to the $(\Lambda=-1,\eps=-1)$ Lorentzian
temporal flow.
For hyperbolic slices ($k=-1$), the corresponding warp factors
$\cosh\rho$ and $\cos\rho$ for the bulk geometry \eqref{eq:warp} (see Table
\ref{tab:warps-table}) meet at the unit-radius
time-symmetric slice $\rho=0$, where the
extrinsic curvature vanishes.
The partition
functions can be matched at this joining slice,
provided the tensions on the two sides are
opposite:\footnote{The partition functions are expressed in our common
	Lorentzian convention, prior to including the relative
	Wick-rotation factor between the Euclidean and Lorentzian
	amplitudes. For NBC/CBC saddles, the vanishing
	extrinsic curvature at the joining slice implies
	that the tension approaches $T_0=0$ on both sides,
	so the matching condition is automatically satisfied and also holds for the analytically continued amplitudes.}
\begin{equation}
	\Lambda=-1,\quad k=-1:\qquad
	\lim_{\Phi\rightarrow0^+}
	Z^{(\eps=1,T_0)}_{T\bar T\text{-like}}(\gamma,\Phi)
	=
	\lim_{\Phi\rightarrow0^-}
	Z^{(\eps=-1,-T_0)}_{T\bar T\text{-like}}(\gamma,\Phi).
\end{equation}
The corresponding matching of the two branches
is illustrated in figure \ref{fig:cauchyslice}.

Finally, for $\Lambda=0$, a possible asymptotic seed is a
two-dimensional Carrollian CFT, as proposed in some versions
of flat-space holography
\cite{Bagchi:2012xr,Duval:2014uva,Hartong:2015usd,Bagchi:2022emh,Donnay:2022aba,Bagchi:2025vri,Nguyen:2025zhg,Ruzziconi:2026bix}.
Such theories are naturally formulated on the degenerate
Carrollian geometry of null infinity and exhibit BMS$_3$
symmetry, the asymptotic symmetry
of three-dimensional asymptotically flat gravity
\cite{Barnich:2006av}.
Establishing contact with our finite-cutoff theory would
require taking an appropriate null-boundary limit of the
induced geometry and stress tensor, or possibly using null foliations as in \cite{Ciambelli:2025mex}.

\subsubsection{$T\bar{T}$-like deformed CFT on maximally symmetric backgrounds}
\label{subsec:boundarycomparison}

In section \ref{subsec:solving}, we used a covariant
ansatz for the local part of the generating functional to solve
the trace flow in a derivative expansion for arbitrary
background metrics $g$, obtaining the result \eqref{eq:eff}. 
We now derive the generating functional directly on a
restricted class of background geometries $g=e^\Phi\gamma$
with constant Weyl factor $\Phi$: $S_2$ ($\eps=-1$, $k=1$),
$E_2$ ($\eps=-1$, $k=0$) and $H_2$ ($\eps=-1$, $k=-1$), or their Lorentzian
counterparts $dS_2$ ($\eps=1$, $k=1$), $Mink_2$ ($\eps=1$, $k=0$) and $AdS_2$ ($\eps=1$, $k=-1$). This calculation follows the method introduced for the
AdS$_3$/$dS_2$ case in
\cite{Donnelly:2018bef}, which directly integrates the response of the
generating functional to a constant Weyl rescaling.\footnote{The calculation in \cite{Donnelly:2018bef}
	is performed in Euclidean signature (EAdS$_3$/$S_2$), while we work with Lorentzian bulk signature.} It reproduces the restriction
of \eqref{eq:eff} to the backgrounds considered in
sections \ref{subsec:boundarysaddles} and
\ref{sec:geometries}. Analogous calculations with unit tension are available for AdS$_3$/$AdS_2$ \cite{Deng:2023pjs}, dS$_3$/$S_2$ \cite{Chen:2023eic},
dS$_3$/$dS_2$
\cite{Gorbenko:2018oov} and Mink$_3$/$dS_2$ \cite{Torroba:2022jrk}. To our knowledge, the (A)dS$_3$/$H_2$ and Mink$_3$/$H_2$ derivations are new. The AdS$_3$/$(A)dS_2$ cases were generalized to include the tension contribution in
\cite{Callebaut:2026hso}. Here we provide a unified derivation for the various $(\Lambda,\eps,k)$ cases, allowing for arbitrary tension
throughout.

On the chosen backgrounds, symmetry requires the
stress tensor to be proportional to the metric:\footnote{The
	state or preparation is chosen to preserve the symmetries
	of the background.}
\begin{equation}\label{eq:symmetricboundaryT}
	\vev{T_{\mu\nu}}=\alpha(\Phi)\gamma_{\mu\nu}.
\end{equation}
The $T\bar T$-like trace flow
\eqref{eq:weyl-flownew} therefore simply reduces to the quadratic equation
\begin{equation}\label{eq:symmetricboundaryflow}
	2T_0\alpha
	=-\frac{ck}{6}
	+\frac c6 e^\Phi(\eps T_0^2+\Lambda)
	-2t e^{-\Phi}\alpha^2,
	\qquad t=-\frac{3\eps}{c},
\end{equation}
where we used $R_{\gamma}=2k$ and restricted to constant $\Phi$. The solution is
\begin{equation}\label{eq:symmetricboundaryalpha}
	\alpha(\Phi)
	=\frac{c\eps}{6}e^\Phi
	\left[T_0-F(\Phi)\right],
	\qquad
	F(\Phi)=\pm\sqrt{\eps(k e^{-\Phi}-\Lambda)}.
\end{equation}
Thus, \eqref{eq:symmetricboundaryT} is precisely the zero-derivative stress tensor
obtained from the potential in \eqref{eq:V}-\eqref{eq:F}, since
\begin{equation}\label{eq:symmetricboundaryalphaV}
	\alpha(\Phi)=-\frac{c}{24}V(\Phi).
\end{equation}
In other words, solving \eqref{eq:symmetricboundaryflow} for
$\alpha(\Phi)$ is equivalent to solving the
zero-derivative trace flow for the potential in
section \ref{subsec:solving}.
For $\eps\Lambda=-1$ and $T_0=1$, the positive
square root in $F(\Phi)$ reproduces the CFT Weyl anomaly
$\langle T_{\mu\nu}\gamma^{\mu\nu}\rangle
=-\frac{c}{12}R_{\gamma}$ in the large-$\Phi$ limit,
as we will discuss in the next section.

The response to changing the overall scale follows
from the stress-tensor definition
\begin{equation}\label{eq:symmetricboundaryresponse}
	\frac{\partial W_{T\bar T\text{-like}}[\gamma,\Phi]}
	{\partial\Phi}
	=-\frac{1}{4\pi}\int\!\dd^2x\sqq\,
	\vev{T_{\mu\nu}\gamma^{\mu\nu}}
	=-\frac{V_2}{2\pi}\alpha(\Phi),
\end{equation}
with $	V_2=\int\!\dd^2x\sqq$. Integrating this flow gives
\begin{equation}\label{eq:symmetricboundaryW}
		W_{T\bar T\text{-like}}[\gamma,\Phi]
		=\frac{cV_2}{24\pi}
		\left[
		kD(\Phi)+2\eps e^\Phi(F(\Phi)-T_0)
		\right],
		\qquad D'(\Phi)=\frac1{F(\Phi)}.
	\end{equation}
This reproduces \eqref{eq:eff} on the constant-$\Phi$
backgrounds. Integrating \eqref{eq:symmetricboundaryresponse}
determines the generating functional up to a
$\Phi$-independent constant, which on curved reference
backgrounds can be absorbed into $D_0$.
We therefore adopt the choices of sign and integration
constant for $D$ specified in section \ref{subsec:solving},
with the normalization justified by the bulk comparison
in section \ref{sec:geometries}.

The dependence of the stress tensor \eqref{eq:symmetricboundaryT} on the deformation coupling $t$ can also be made explicit, by rewriting \eqref{eq:symmetricboundaryT} and \eqref{eq:symmetricboundaryalpha} as
\begin{equation}\label{eq:symmetricboundaryalphat}
	\langle T_{\mu\nu} \rangle=\alpha(t)\gamma_{\mu\nu}, \qquad\qquad \alpha(t)
	=\frac{e^\Phi}{2t}
	\left[\pm
	\sqrt{-\eps\Lambda-\frac{ckt}{3}e^{-\Phi}}
	-T_0
	\right].
\end{equation}
The parameter $t$ may be treated as an independent
field-theory coupling at fixed $c$.\footnote{Indeed, restoring
	the bulk curvature radius $\ell$ for $\Lambda=\pm1$,
	the identifications \eqref{eq:coupling} become
	$c=3\ell/(2G)$ and $t=-2\eps G\ell=-3\eps\ell^2/c$.
	More generally, since the parameter $t$ enters the trace flow equation through the combination $te^{-\Phi}$, the dependence on the cutoff scale
	can equivalently be encoded in the scale of the induced
	metric $g$ rather than in the deformation
	coupling of the theory on the fixed reference metric
	$\gamma$ \cite{McGough:2016lol,Kraus:2018xrn}.} For $\eps\Lambda=-1$ and $T_0=1$, the positive
square root in \eqref{eq:symmetricboundaryalphat} reproduces the CFT Weyl anomaly in the undeformed $t\rightarrow0$ limit. The response of the generating functional to a change in the deformation parameter $t$ while keeping $c$ and $\Phi$ fixed is
\begin{equation}\label{eq:symmetricboundaryscaling}
	t\frac{\partial W_{T\bar T\text{-like}}}{\partial t}
	=\frac{V_2}{2\pi}\alpha(t).
\end{equation}
Note that integrating
\eqref{eq:symmetricboundaryresponse} allows for a
$\Phi$-independent but $t$-dependent integration
constant, while integrating
\eqref{eq:symmetricboundaryscaling} allows for a
$t$-independent but $\Phi$-dependent one.
Choosing these integration terms consistently,
with the normalization of
\eqref{eq:symmetricboundaryW}, gives 
\begin{align}\label{eq:symmetricboundaryWt}
	W_{T\bar T\text{-like}}[\gamma,\Phi;t]
	={}&
	\frac{ckV_2}{24\pi}
	D\left(\Phi-\log\left[-\frac{ct}{3\eps}\right]\right)
	\nonumber\\
	&-\frac{V_2e^\Phi}{4\pi t}
	\left[\pm
	\sqrt{-\eps\Lambda-\frac{ckt}{3}e^{-\Phi}}-T_0
	\right].
\end{align}
At $t=-3\eps/c$, this is indeed equivalent to
\eqref{eq:symmetricboundaryW}. Thus, integrating the response to the overall scale
or integrating the coupling dependence gives the
same generating functional, provided a consistent normalization is used.

Setting the corresponding $T\bar{T}$-like deformed CFT free through
\eqref{eq:holographicsetfree} gives precisely the
NBC/CBC saddles and amplitudes obtained in
section \ref{subsec:boundarysaddles} and matched
to the bulk in section \ref{sec:geometries}.
The holographic matching for maximally symmetric
backgrounds by setting the $T\bar{T}$-like deformed CFT
free was established for timelike umbilic branes in AdS$_3$
in \cite{Callebaut:2026hso}. Here this matching is extended
within a common framework to the other admissible bulk
cosmological constants and brane signatures.

\subsection{The asymptotic Weyl response: Liouville and a JT-type limit}\label{subsec:anomaly-seed}
Given the holographic dictionaries discussed in section
\ref{subsec:common-holo}, we now investigate how the
Weyl response of the seed theory is encoded in the
finite-cutoff generating functional \eqref{eq:eff}.
It is well known from the holographic renormalization
group in the standard AdS$_3$/CFT$_2$ setting
$(\Lambda=-1,\eps=1)$ that the bulk radial Hamiltonian
constraint encodes the Weyl anomaly of the seed CFT$_2$
\cite{deBoer:1999tgo,Freidel:2008sh}, whose integrated description
is given by a Liouville action
\cite{ZZ_Liouville_gravity}.
Here we recover this description for $\eps\Lambda=-1$
from the generalized $T\bar T$-like trace flow \eqref{eq:weyl-flownew}.
Although the $\eps\Lambda=1$ cases do not admit the
same direct asymptotic limit, their holographic
dictionaries originate from the $\eps\Lambda=-1$
deformation flow and thus inherit the Liouville
description at the level of the seed theory.
For flat bulk, we instead identify a JT-type limit
by considering Weyl fluctuations around the asymptotic
boundary that scale linearly with the cutoff regulator
$\epsilon$.
Both the Liouville description and the JT-type limit
were already anticipated by the fluctuating bulk cutoff
analysis of section \ref{sec:fluct}. Here we argue for
their field-theoretic origin.

While for DBC these actions encode the asymptotic Weyl
response of the boundary theory, upon imposing NBC or CBC
the corresponding geometric degrees of freedom become
dynamical, and the Liouville and JT-type actions acquire
a gravitational interpretation. This interpretation is
developed further in section \ref{subsec:matter-gravity},
where we formulate the finite-cutoff boundary theory
in terms of matter coupled to dilaton gravity. 

\paragraph{Curved bulk: Liouville theory.} To expose the asymptotic seed theory, we use $\Phi=\sigma-2\log\epsilon$ and consider the $\epsilon \rightarrow 0$ limit. For $\eps\Lambda=-1$, we consider the asymptotic
behaviour associated with regular asymptotically
AdS$_3$ or dS$_3$ bulk data, consistent with the
potential \eqref{eq:V} on the positive branch, $\langle T_{\mu\nu}\rangle
	=\frac{\eps c}{6}(T_0-1)e^\Phi\gamma_{\mu\nu}
	+\mathcal O(1)$. 
For generic $T_0\ne1$, the stress tensor retains a
power-law divergence. A finite renormalized
holographic stress tensor therefore requires
$T_0=1+\mathcal{O}(\epsilon^2)$. Then, the $T\bar{T}$-like trace flow \eqref{eq:weyl-flownew} reduces to the trace anomaly equation of the seed CFT together with the tension-dependent volume contribution
\begin{equation} \label{eq:asymptoticweylflow-1}
	\varepsilon \Lambda=-1, \; T_0=1+\mathcal{O}(\epsilon^2), \; \epsilon \rightarrow 0: \qquad  \langle T_{\mu\nu}\gamma^{\mu\nu}\rangle=-\frac{c}{12}(R_{\gamma}-\Box \sigma)+\frac{\varepsilon c}{3}\frac{T_0-1}{\epsilon^2}e^{\sigma}. 
\end{equation}
In the asymptotic limit, the relation between the Weyl response of the generating functional and the stress-tensor trace,
\begin{equation}
	\frac{4\pi}{\sqrt{|\gamma|}}\frac{\delta W_{T\bar T\text{-like}}[\gamma,\Phi]}
	{\delta\Phi}
	=-
	\vev{T_{\mu\nu}\gamma^{\mu\nu}}, \label{eq:weylresponseforLiou}
\end{equation}
can be straightforwardly integrated into the Liouville description of the CFT Weyl anomaly \cite{ZZ_Liouville_gravity}
\begin{align}\label{eq:anomaly-general-tension}
	&\varepsilon \Lambda=-1: \nonumber
	\\
	&W_{CFT}^{(T_0)}[e^{\sigma}\gamma]
	=W_{CFT}[\gamma]+\frac c{48\pi}\int\!\dd^2x\sqq
	\left[\sigma R_\gamma+\frac12(\nabla\sigma)^2
	+\frac{4\eps(1-T_0)}{\epsilon^2}e^\sigma\right].
\end{align}
Here, consistent with \eqref{varepsilonLambda-1seedCFT}, we introduced the notation
\begin{align} \label{eq:WWCFTnotation}
	\varepsilon \Lambda=-1: \begin{cases}
	&\lim\limits_{\epsilon \rightarrow 0}W_{T\bar{T}-\text{like}}[\gamma,\Phi=\sigma-2\log\epsilon]=W_{CFT}^{(T_0)}[e^{\sigma}\gamma], 
	\\
	&\lim\limits_{\epsilon \rightarrow 0}W_{T\bar{T}-\text{like}}[\gamma,\Phi=\sigma-2\log\epsilon]\Big|_{T_0=1}=W_{CFT}[e^{\sigma}\gamma], 
	\\
	& \lim\limits_{\sigma \rightarrow 0}W_{CFT}[e^{\sigma}\gamma]=W_{CFT}[\gamma].
\end{cases}
\end{align}
As we previously mentioned,  from the CFT perspective the $T_0$ superscript denotes a particular choice of subtraction scheme, with the standard holographic renormalization scheme in the DBC context corresponding to $T_0=1$. The particular choice of subtraction scheme for the $\sigma$-independent $W_{CFT}[\gamma]$ in \eqref{eq:anomaly-general-tension}, defined via \eqref{eq:WWCFTnotation}, amounts to a choice of integration constant in integrating \eqref{eq:weylresponseforLiou}. 

For the family
$T_0=1+\tau\epsilon^2+\mathcal O(\epsilon^4)$ parameterized by $\tau$,
which includes the asymptotic NBC/CBC saddles
previously considered (under \eqref{eq:asyLioufluct}), the potential remains
finite and gives
\begin{equation} \label{eq:WCFTT0L}
	\varepsilon \Lambda=-1: \qquad W_{CFT}^{(T_0)}[e^{\sigma}\gamma]=W_{CFT}[\gamma]+S_L[\gamma,\sigma],
\end{equation}
with the Liouville action
\begin{equation}\label{eq:liouville}
	S_L[\gamma,\sigma]=\frac c{48\pi}\int\!\dd^2x\sqq
	\left[\sigma R_\gamma+\frac12(\nabla\sigma)^2-4\eps\tau e^\sigma\right].
\end{equation}
The same Liouville description follows from the $\varepsilon \Lambda=-1$ asymptotic expansion of our local functional \eqref{eq:eff}, using \eqref{eq:WWCFTnotation} together with the asymptotic behaviour of the functions \eqref{eq:Dlogfixed} and \eqref{eq:V}, i.e. $D(\Phi)=\Phi+O(1)$, $V(\Phi)=4\eps(1-T_0)e^\Phi+2k+O(e^{-\Phi})$, and
 $E(\Phi)=1+\mathcal{O}(e^{-\Phi})$. The latter is the assumption made in
 \eqref{T0Easycurved} to determine the asymptotic
 order of the four-derivative terms.
 Under the asymptotic stress-tensor condition $\langle T_{\mu\nu}\rangle =\frac{\eps c}{6}(T_0-1)e^\Phi\gamma_{\mu\nu} +\mathcal{O}(1)$, integrating the Weyl response
 \eqref{eq:weylresponseforLiou} reproduces its
 leading kinetic coefficient. A $\sigma$-independent logarithmic curvature
 divergence is included in the reference
 functional $W_{CFT}[\gamma]$, but may be subtracted by an alternative choice of subtraction scheme \cite{deHaro:2000vlm,Skenderis:2002wp}. We will return to this observation in section \ref{subsec:undeformed-matter}.

\paragraph{Bulk derivation of the integrated Weyl anomaly
	for $\eps\Lambda=-1$.}
In equations \eqref{eq:hatSWWT01} and \eqref{eq:asyLioufluct}
of section \ref{sec:fluct}, we showed how a Liouville
theory emerges in the asymptotic limit for
$\varepsilon\Lambda=-1$, by evaluating the bulk action
up to a fluctuating radial or time cutoff within
the warped ansatz \eqref{eq:warp}.
Its identification with the Liouville description of the
integrated Weyl anomaly, given in
\eqref{eq:WCFTT0L}--\eqref{eq:liouville},
was explained in \cite{Callebaut:2025thw} for
AdS$_3$ with unit tension and generalized to arbitrary
tension in \cite{Callebaut:2026hso}, providing a holographic interpretation of Carlip's original calculation \cite{Carlip:2005tz}.
An essential ingredient in this holographic interpretation
is the `bulk triangle' representation of Brown--Henneaux
diffeomorphisms introduced in \cite{Callebaut:2025thw}.
It exploits the invariance of the on-shell gravitational
action under a passive coordinate transformation relating
a reference bulk geometry with a fluctuating cutoff to
a Brown--Henneaux-transformed geometry with a fixed cutoff.
The holographic Weyl response can thus equivalently be
computed by varying the cutoff profile within the
reference geometry.
Using a general Fefferman--Graham gauge, this construction
relates the asymptotic Weyl mode $\phi$ of the CFT
background metric $g_{(0)}$ to the bulk cutoff fluctuation
$\tilde\phi$.
In the asymptotic limit, the Weyl modes and cutoff fluctuation coincide,
\begin{equation}
	\varepsilon\Lambda=-1:\qquad
	\phi=\lim_{\epsilon\rightarrow0}\sigma
	=\lim_{\epsilon\rightarrow0}2\tilde\phi,
\end{equation}
allowing us to translate between the boundary
Liouville description \eqref{eq:liouville},
the fluctuating-cutoff result \eqref{eq:asyLioufluct}
and the more general Fefferman--Graham language.
The extension of this bulk derivation of the
Weyl anomaly-induced Liouville action to dS$_3$/CFT$_2$ follows directly from
our previous AdS$_3$/CFT$_2$ analysis, since the AdS$_3$
and dS$_3$ geometries, including their FG expansions
and asymptotic symmetries, can be related via analytic
continuation of the curvature radius,
$\ell_{AdS_3}^2\rightarrow -\ell_{dS_3}^2$
\cite{Skenderis:2002wp,Spradlin:2001pw}.

\paragraph{Flat bulk: a JT-type limit.}\label{subsec:flat-holo}
For $\Lambda=0$, the Carrollian holographic dictionary
discussed in section \ref{subsec:common-holo} motivates
the study of the asymptotic Weyl response in relation
to that of Carrollian CFTs.
Weyl and boost anomalies of such theories
have been investigated both from the field-theoretic
and holographic perspectives
\cite{Barnich:2012rz,CaldeiraCosta:2013ovp,Bagchi:2021gai,Campoleoni:2022wmf,Delfante:2026ads,Delfante:2026qxe,Hartong:2026rbr,Ecker:2026lel},
including proposals for a Carrollian analogue of the
anomaly-induced Liouville action.
An additional subtlety is the holographic renormalization
of asymptotically flat spacetimes, which has been studied
in various settings
\cite{Mann:2005yr,Detournay:2014fva,CaldeiraCosta:2013ovp,Ammon:2025jmy}.

We can nevertheless investigate the asymptotic Weyl
dependence directly from the local action
\eqref{eq:eff}. For $\Lambda=0$, $k=\varepsilon$, the
exact functions \eqref{eq:Dflat} and \eqref{eq:V} are
\begin{equation}
	\Lambda=0,\quad k=\varepsilon:\qquad
	D(\Phi)=2e^{\Phi/2},\qquad
	V(\Phi)=4\varepsilon
	\left(e^{\Phi/2}-T_0e^\Phi\right).
\end{equation}
We use $\Phi=\sigma-2\log\epsilon$, introduced in \eqref{eq:Phisigmaeps}, and define the
boundary counterpart of the subtraction \eqref{eq:hatSepsilon},
\begin{equation}
	\hat S_\epsilon[\gamma,\sigma]
	=
	W[\gamma,\sigma-2\log\epsilon]
	-
	\left.W[\gamma,-2\log\epsilon]\right|_{T_0=\epsilon}.
	\label{eq:flatWeylsubtraction}
\end{equation}
In the following, we consider only the local
contribution to this difference. Substitution in \eqref{eq:eff} gives, through
two derivatives,
\begin{align}
	\hat S_\epsilon[\gamma,\sigma]
	=\frac{c}{48\pi}\int\!\dd^2x\sqq\Bigg[
	&\frac{2}{\epsilon}
	\left(e^{\sigma/2}-1\right)R_\gamma
	+\frac12E(\sigma-2\log\epsilon)(\nabla\sigma)^2
	\nonumber\\
	&+\frac{4\varepsilon}{\epsilon}e^{\sigma/2}
	-\frac{4\varepsilon T_0}{\epsilon^2}e^\sigma
	\Bigg]
	+\text{higher derivative terms}.
	\label{eq:flatWeylresponse}
\end{align}
For fixed finite $\sigma$, the $\epsilon\rightarrow0$
expansion contains power-law divergences.
Unlike the $\varepsilon\Lambda=-1$ case, these cannot
generally be removed by exploiting the tension $T_0$: the curvature coupling itself
contains a $\sigma$-dependent divergence that is
independent of $T_0$.
Moreover, divergent higher-derivative contributions can arise
at the same asymptotic order, as discussed below
\eqref{eq:fourderivativeflatasym}.
Obtaining a finite generating functional for finite
Weyl fluctuations would therefore require a more
general holographic renormalization prescription,
which is beyond the scope of this work.

A finite asymptotic description can instead be obtained
by holding the bulk-cutoff fluctuation $\tilde\phi$
fixed and finite, as discussed in section \ref{subsec:smallfluct}. Let us reformulate the bulk perspective of that section in terms of the Weyl mode $\sigma$ and the UV cutoff $\epsilon$. The relation
\eqref{eq:flatsigmatildephi} gives, at lowest order
in derivatives,
\begin{equation}
	\Lambda=0,\quad k=\varepsilon:\qquad
	\sigma=2\log(1+\epsilon\tilde\phi)
	=2\epsilon\tilde\phi+\mathcal O(\epsilon^2).
\end{equation}
For finite $\tilde{\phi}$, this relation implies that $\sigma=\mathcal O(\epsilon)$. 
We consider the asymptotic family relevant to the asymptotic JT limit,  
\begin{equation}
	\Lambda=0,\quad k=\varepsilon:\qquad
	T_0=\epsilon+\tau\epsilon^2+\mathcal O(\epsilon^3),
	\qquad
	E(\Phi)=\frac{e^{\sigma/2}}{\epsilon}+O(1), 
\end{equation}
consistent with the asymptotics \eqref{T0Easyflat}
motivated by the bulk analysis of
	section~\ref{subsec:smallfluct}. 
	At fixed smooth $\tilde\phi$, the kinetic term is
$\mathcal O(\epsilon)$, and the higher-derivative terms in \eqref{eq:flatWeylresponse}, cf.~\eqref{eq:fourderivativeflatasym}, are subleading in the asymptotic expansion. Expanding
\eqref{eq:flatWeylresponse}, the surviving local contribution in the asymptotic limit is 
\begin{equation}
	\sigma=\mathcal{O}(\epsilon): \qquad \lim\limits_{\epsilon\rightarrow0}\hat S_\epsilon[\gamma,\sigma]
	=
	\frac{c}{48\pi}\int\!\dd^2x\sqq
	\left[
	\frac{\sigma}{\epsilon}(R_\gamma-2\varepsilon)
	-4\varepsilon\tau
	\right].
	\label{eq:flatWeylJT}
\end{equation}
Using $\lim_{\epsilon\rightarrow0}(\sigma/\epsilon)=2\tilde\phi$
and $c=3/(2G)$, this reproduces the bulk result
\eqref{eq:flatJTasymptotic}. We have thus shown that
the local integrated Weyl response for fluctuations
$\sigma=\mathcal O(\epsilon)$ admits a finite JT-type
limit, given the asymptotic NBC/CBC tension and the
assumed behaviour of $E(\Phi)$.
This provides a boundary interpretation of the
asymptotic flat-bulk JT description of section
\ref{subsec:smallfluct}, with the rescaled Weyl mode
playing the role of the JT dilaton.
Extending the analysis to finite Weyl fluctuations and establishing contact with the literature on Carrollian
Weyl anomalies would require
both an appropriate null-boundary limit of the induced
metric and stress tensor and a corresponding
renormalization prescription. We leave these questions for future work.

\subsection{Matter/gravity splits}\label{subsec:matter-gravity}
Upon setting its background geometry free, the boundary theory defined by the
$T\bar T$-like trace flow can be interpreted as a matter QFT coupled
to dilaton gravity.\footnote{Although it is only for NBC that the reference metric $\gamma$ is promoted to a dynamical field in the set-free prescription \eqref{eq:holographicsetfree}, we will adopt the same terminology for CBC, because the dynamical Weyl factor $\Phi$ is interpreted as a gravitational degree of freedom (in the sense that it encodes information about the boundary geometry $g$).} This interpretation is familiar from the perspective of braneworld
holography: following the braneworld constructions of
\cite{Randall:1999vf,Karch:2000ct}, it was proposed that a bulk region bounded by a dynamical
brane admits a holographic description in terms of a cutoff
CFT coupled to the induced gravity
\cite{Gubser:1999vj,Verlinde:1999fy,
	Giddings:2000mu,Arkani-Hamed:2000ijo}. The connection between this cutoff CFT and the holographic $T\bar{T}$-deformed CFT of \cite{McGough:2016lol} (or $T^2$-deformed CFT for higher bulk dimensions \cite{Hartman:2018tkw}) in the context of AdS/CFT was established in \cite{Callebaut:2025thw}.\footnote{See also \cite{Geng:2023qwm} for an earlier version of the statement.}

The split into matter and gravity is not unique, a
freedom familiar from the renormalization of
semiclassical gravity and its generalized entropy
\cite{Susskind:1994sm,deBoer:1999tgo,Verlinde:1999xm,Almheiri:2020cfm}. 
In the context of $T\bar T$ deformations, the possibility
of assigning the deformation contributions to either the matter or
the gravitational sector is particularly natural, given
the alternative formulations of the deformed theory
in terms of undeformed matter coupled to gravity
\cite{Dubovsky:2017cnj,Cardy:2018sdv,Dubovsky:2018bmo,Callebaut:2019omt,Tolley:2019nmm,Torroba:2022jrk}, and related holographic realizations
\cite{Guica:2019nzm,Caputa:2020lpa}.
Here we exploit this freedom to organize the finite-cutoff
deformation dependence in different ways.
Different choices of matter sector lead to different
gravitational actions, while their sum gives
the same complete functional $W[\gamma,\Phi]$.
Once the boundary geometry is integrated over,
these descriptions therefore give the same
NBC/CBC theory.

The asymptotic Weyl response discussed in section
\ref{subsec:anomaly-seed} provides a natural starting
point for identifying the gravitational sector.
For the curved-bulk dictionaries, the different splits
can thus be understood in relation to a common
Liouville description at the level of the seed theory.

Here we consider three complementary choices, in analogy with the AdS/CFT setup discussed in \cite{Callebaut:2026hso}.
First, in section \ref{subsec:ttlike-matter}, we retain an undeformed Liouville gravitational
sector at finite cutoff and incorporate the remaining
deformation dependence into $T\bar{T}$-like deformed matter, deriving the
corresponding modified matter trace flow.
Second, in section \ref{app:split}, we choose the finite-cutoff theory at
$\sigma=0$ and unit tension as the $T\bar{T}$-deformed matter sector, assigning
all dynamical Weyl dependence to gravity.
This provides a finite-cutoff extension of the
integrated Weyl response in terms of a
$T\bar T$-like deformed dilaton gravity theory,
whose curvature coupling and potential we determine
in closed form. For $\eps\Lambda=-1$, it is a $T\bar{T}$-like deformed Liouville gravity, for which we explicitly
compute contributions at first order in the
deformation parameter in appendix \ref{app:deformed-Liouville}, providing a boundary counterpart to the
fluctuating bulk cutoff description of section
\ref{sec:fluct}.
Third, in section \ref{subsec:undeformed-matter}, we retain the undeformed seed theory as
matter and assign all deformation-dependent
terms to gravity, a description particularly useful
for the island application of section
\ref{subsec:ds-island}.

We develop these descriptions most explicitly for
$\eps\Lambda=-1$, where the relation to the
Weyl anomaly-induced Liouville action follows directly
from the asymptotic analysis.
The $\eps\Lambda=1$ dictionaries inherit this
Liouville origin through their common seed theory.
For flat bulk, some of the decompositions can still
be performed formally.
We leave for future work a detailed investigation
of the different splits for $\eps\Lambda=1$ and
their possible generalizations for flat bulk in
relation to the asymptotic JT-type limit of section
\ref{subsec:anomaly-seed}.

Independent of these asymptotic considerations,
the second split exhibits a universal small-fluctuation
description at finite cutoff.
For all admitted bulk cosmological constants and
brane signatures, expanding around constant-Weyl
NBC/CBC saddles with nonzero tension, we obtain a $T\bar{T}$-deformed CFT coupled to JT gravity (at linear order) or to a Liouville-like theory (through quadratic order). This provides a field-theoretic derivation of the emergence
of JT and Liouville gravity at finite cutoff,
allowing for a direct comparison with the bulk
small-fluctuation analysis of section
\ref{subsec:smallfluct}.

\subsubsection{$T\bar T$-like deformed matter and undeformed Liouville gravity}\label{subsec:ttlike-matter}
It is apparent from \eqref{eq:action} that the entire tension dependence of the $T\bar{T}$-like deformed effective action $W[\gamma,\Phi]=W_{T\bar{T}\text{-like}}[\gamma,\Phi]=S_{tot}[g]$ in \eqref{eq:eff} can be separated as an area term contribution to the gravitational sector as
\begin{equation} \label{eq:areaterm}
	W_{T\bar{T}\text{-like}}[\gamma,\Phi]=W_{T\bar{T}\text{-like}}[\gamma,\Phi]\big|_{T_0=1}+\frac{c}{48\pi}\int d^2x \sqrt{|\gamma|}4\varepsilon (1-T_0)e^{\Phi}.
\end{equation}
The corresponding matter functional $W_{T\bar{T}\text{-like}}[\gamma,\Phi]\big|_{T_0=1}$ satisfies the unit-tension restriction of the trace flow \eqref{eq:weyl-flownew}, i.e.
\begin{equation} \label{eq:weylflowT01}
	\begin{aligned}
		\vev{T_{\mu\nu}\gamma^{\mu\nu}}\big|_{T_0=1}={}&-\frac c{12}(R_\gamma-\Box\Phi)
		+\frac c6e^\Phi(\eps +\Lambda)\\
		&+t e^{-\Phi}\vev{T_{\mu\nu}T_{\alpha\beta}
			\gamma^{\mu\alpha}\gamma^{\nu\beta}-(T_{\mu\nu}\gamma^{\mu\nu})^2}\big|_{T_0=1}.
	\end{aligned}
\end{equation}
By itself, the area term in \eqref{eq:areaterm} does not contain any derivative terms and would thus not encode any independent gravitational dynamics. A minimal choice to obtain a dynamical gravitational sector is to additionally borrow a curvature coupling and kinetic term from the matter functional. The following choice of decomposition
\begin{align}\label{eq:TTlikesplitnormalization}
 W[\gamma,\Phi]=\widetilde W_{T\bar T\text{-like}}[\gamma,\Phi]
 +\widetilde S[\gamma,\Phi]
\end{align}
assigns to the gravitational sector the undeformed Liouville action
\begin{equation}
	 \widetilde S[\gamma,\Phi]
	=\frac c{48\pi}\int\!\dd^2x\sqq
	\left[\Phi R_\gamma+\frac12(\nabla\Phi)^2
	+4\eps(1-T_0)e^\Phi\right]. \label{eq:TTlikeLiouvillesplit}
\end{equation}

This is a particularly natural choice for the curved bulk cases ($\Lambda \neq 0$), where the Liouville action describes the integrated Weyl anomaly of an undeformed seed theory, as discussed in section \ref{subsec:anomaly-seed}. In fact, up to a constant shift in the curvature coupling, this gravitational sector coincides with the Liouville action in \eqref{eq:anomaly-general-tension}, i.e.
\begin{equation}
	\widetilde S[\gamma,\Phi=\sigma-2\log\epsilon]=S_L[\gamma,\sigma]-\frac{c}{24\pi}\int d^2x\sqrt{|\gamma|}(\log\epsilon) R_{\gamma}.
\end{equation}
The corresponding matter functional $\widetilde W_{T\bar T\text{-like}}[\gamma,\Phi]$ must absorb the shifts in the curvature coupling and kinetic terms accordingly:
\begin{align}\label{eq:TTlikematterlocal}
 \widetilde W_{T\bar T\text{-like}}[\gamma,\Phi]= &\; W_{T\bar{T}\text{-like}}[\gamma,\Phi]\big|_{T_0=1}-\frac{c}{48\pi}\int d^2x \sqrt{|\gamma|}\left[\Phi R_{\gamma}+\frac{1}{2}(\nabla \Phi)^2\right] 
 \\
 &=\frac c{48\pi}\int\!\dd^2x\sqq
 \Big[(D(\Phi)-\Phi)R_\gamma
 +\tfrac12(E(\Phi)-1)(\nabla\Phi)^2 \nonumber \\
 &\qquad +4\eps e^\Phi(F(\Phi)-1)\Big]
 +\text{higher derivatives}+\text{non-local}.
\end{align}
We used \eqref{eq:eff} in the second line. When keeping $c$ fixed and treating the deformation coupling $t$ as an independent parameter, the shift in the curvature coupling and kinetic term in \eqref{eq:TTlikematterlocal} can simply be understood as a different choice of
integration constant in solving the deformation flow
\begin{equation}
	t\frac{\partial \widetilde W_{T\bar{T}\text{-like}}[\gamma,\Phi]}{\partial t}=\frac{1}{4\pi}\int d^2x \sqrt{|\gamma|}\langle T_{\mu\nu}\gamma^{\mu\nu}\rangle|_{T_0=1}.
\end{equation}
Nonetheless, this $\Phi$-dependent integration
functional modifies both the matter stress tensor
and its Weyl response. Defining
\begin{equation}
	\vev{\widetilde T_{\mu\nu}}
	=\frac{4\pi}{\sqq}
	\frac{\delta\widetilde W_{T\bar T\text{-like}}
		[\gamma,\Phi]}{\delta\gamma^{\mu\nu}},
\end{equation}
direct metric variation of the transferred terms in \eqref{eq:TTlikematterlocal} gives
\begin{equation}
	\vev{\widetilde T_{\mu\nu}\gamma^{\mu\nu}}
	=
	\vev{T_{\mu\nu}\gamma^{\mu\nu}}\big|_{T_0=1}
	-\frac c{12}\Box\Phi.
\end{equation}
Rewriting also the quadratic stress-tensor operator
in \eqref{eq:weylflowT01} yields, through two derivatives,
\begin{align}
		\vev{\widetilde T_{\mu\nu}\gamma^{\mu\nu}}
		={}-\frac c{12}R_\gamma
		+\frac c6e^\Phi(\eps+\Lambda)+\frac c{12}\big(1-F(\Phi)\big)\Box\Phi&+t e^{-\Phi}
		\vev{\widetilde T_{\mu\nu}\widetilde T_{\alpha\beta}
			\gamma^{\mu\alpha}\gamma^{\nu\beta}
			-(\widetilde T_{\mu\nu}\gamma^{\mu\nu})^2}
		 \nonumber \\
		&+\text{higher derivative terms}.
\end{align}
The $F(\Phi)$-dependent term arises from the cross
term between the zero-derivative matter stress
and the transferred curvature stress.
The Weyl-factor variation of the transferred
functional in \eqref{eq:TTlikematterlocal} instead gives
$-c(R_\gamma-\Box\Phi)/12$.
Combining these two variations, in the normalization
of \eqref{eq:weylresponseforLiou}, the matter
Weyl response is therefore
\begin{equation}
	\frac{4\pi}{\sqq}
	\frac{\delta\widetilde W_{T\bar T\text{-like}}
		[\gamma,\Phi]}{\delta\Phi}
	=
	-\vev{\widetilde T_{\mu\nu}\gamma^{\mu\nu}}
	-\frac c{12}R_\gamma.
\end{equation}
This choice of split constitutes a convenient
organization of the functional $W[\gamma,\Phi]$,
as it assigns a particularly simple form to the
gravitational sector, while retaining all the
derivative and non-local deformation terms within
the matter theory. 

\subsubsection{$T\bar{T}$-deformed matter and $T\bar{T}$-like deformed dilaton gravity}\label{subsec:ttbar-matter}\label{app:split}
A second useful matter-gravity split consists in transferring all dynamical Weyl dependence to the gravitational sector, providing a natural extension into the bulk of the integrated Weyl response discussed in section \ref{subsec:anomaly-seed}. Recall the notation $\Phi=\sigma-2\log\epsilon$ and
\begin{equation}
	g=e^{\sigma}\hat{g}(\gamma)=e^{\sigma}\frac{\gamma}{\epsilon^2},
\end{equation}
where $\hat{g}(\gamma)$ is a rescaled reference metric which naturally possesses the constant-cutoff scale $\epsilon$. We thus introduce the split
\begin{equation}\label{eq:mattergravity}
\begin{aligned}
 W_{T\bar{T}\text{-like}}[\gamma,\Phi]
 =W_{T\bar T}[\hat g(\gamma)]+\hat S[\gamma,\sigma],
\end{aligned}
\end{equation}
where the matter is given by a $T\bar{T}$-deformed theory on the reference metric $\hat{g}(\gamma)$, defined as
\begin{equation} \label{eq:WTTbarhatg}
	 W_{T\bar{T}}[\hat{g}(\gamma)]=W[\gamma,\Phi=-2\log\epsilon]\big|_{T_0=1}.
\end{equation}
Clearly, by this choice of matter, all the dependence of $ W_{T\bar{T}\text{-like}}[\gamma,\Phi]$ on the Weyl fluctuation $\sigma$ must be encoded within the gravitational action $\hat{S}[\gamma,\sigma]$. The total stress-tensor decomposes into a corresponding matter and gravitational contribution
\begin{equation}\label{eq:splitstress}
	\vev{T_{\mu\nu}}=\vev{\hat T_{\mu\nu}}+t_{\mu\nu},\qquad \langle \hat{T}_{\mu\nu}\rangle=\frac{4\pi}{\sqrt{|\gamma|}}\frac{\delta W_{T\bar{T}}[\hat{g}(\gamma)]}{\delta \gamma^{\mu\nu}} ,\qquad
	t_{\mu\nu}=\frac{4\pi}{\sqq}\frac{\delta\hat S}{\delta\gamma^{\mu\nu}}.
\end{equation}
The trace flow equation obeyed by the $T\bar{T}$-deformed matter with generating functional  $W_{T\bar{T}}[\hat{g}(\gamma)]$ is the unit-tension restriction of the trace flow \eqref{eq:weyl-flownew} (with $\Phi=-2\log \epsilon$), i.e. 
\begin{equation}\label{eq:weylflowT01hat}
	\begin{aligned}
		\vev{\hat T_{\mu\nu}\gamma^{\mu\nu}}
		={}&-\frac c{12}R_\gamma
		+\frac{c}{6\epsilon^2}(\eps+\Lambda)\\
		&+\tilde t\,
		\vev{\hat T_{\mu\nu}\hat T_{\alpha\beta}
			\gamma^{\mu\alpha}\gamma^{\nu\beta}
			-(\hat T_{\mu\nu}\gamma^{\mu\nu})^2},
		\qquad \tilde t=\epsilon^2t.
	\end{aligned}
\end{equation}
Here we have introduced the rescaled deformation
parameter $\tilde t$. For $\eps\Lambda=-1$, the
potential term vanishes and we recover the ordinary
$T\bar{T}$ trace flow. We write the following ansatz for the gravitational action
\begin{equation}\label{eq:dSgravity}
	\begin{aligned}
		\hat S[\gamma,\sigma]={}&\frac c{48\pi}\int\!\dd^2x\sqq
		\left[\hat D(\sigma)R_\gamma
		+\frac12\hat E(\sigma)(\nabla\sigma)^2+\hat V(\sigma)\right]\\
		&+\text{higher derivatives and non-local terms}.
	\end{aligned}
\end{equation}
Using our definition \eqref{eq:WTTbarhatg} and the result \eqref{eq:eff}, the generating functional of the matter theory takes the form
\begin{equation}\label{eq:dSmatterexplicit}
 W_{T\bar T}[\hat g(\gamma)]
 =\frac c{48\pi}\int\!\dd^2x\sqq
 \left[D(-2\log\epsilon)R_\gamma
 +\frac{4\eps}{\epsilon^2}
 \left(\sqrt{\eps(k\epsilon^2-\Lambda)}-1\right)\right]+\text{non-local},
\end{equation}
while the local coefficients of $\hat S$ corresponding to the solutions discussed in section \ref{subsec:solving} are\footnote{For the sake of compactness, we restrict to the positive $F(\Phi)>0$ branch results in the following.}
\begin{equation}\label{eq:hatD-general}
 \hat D(\sigma)=
 \begin{cases}
 2\log\!\left(\dfrac{e^{\sigma/2}+\sqrt{e^\sigma+\eps k\epsilon^2}}
 {1+\sqrt{1+\eps k\epsilon^2}}\right),&\eps\Lambda=-1,\\[5pt]
 2\left[\arcsin\!\left(\dfrac{e^{\sigma/2}}\epsilon\right)
 -\arcsin\!\left(\dfrac1\epsilon\right)\right],&\eps\Lambda=1,\ k=\eps,\\[5pt]
 \dfrac2\epsilon(e^{\sigma/2}-1),&\Lambda=0,\ k=\eps,
 \end{cases}
\end{equation}
\begin{equation}\label{eq:hatV-general}
 \hat V(\sigma)=\frac{4\eps}{\epsilon^2}
 \left[e^\sigma\left(\sqrt{\eps(k\epsilon^2e^{-\sigma}-\Lambda)}-T_0\right)
 -\sqrt{\eps(k\epsilon^2-\Lambda)}+1\right], 
\end{equation}
\begin{equation}
	\hat E(\sigma)=E(\sigma-2\log\epsilon).
\end{equation}
For the saddles that are fully determined by the local sector in \eqref{eq:dSmatterexplicit}, the matter stress-tensor takes the form\footnote{A general state retains its full matter stress tensor in place of the isotropic $\alpha$.}
\begin{equation}\label{eq:alpha}
\begin{aligned}
 \vev{\hat T_{\mu\nu}}&=\alpha\gamma_{\mu\nu},\qquad
 \alpha=\frac{\eps c}{6\epsilon^2}
 \left[1-\sqrt{\eps(k\epsilon^2-\Lambda)}\right],
\end{aligned}
\end{equation}
where $\alpha$ is obtained by solving the quadratic equation $ 2\alpha=-\frac{ck}{6}+\frac{c}{6\epsilon^2}(\eps+\Lambda)
-2\tilde t\alpha^2$  derived from the matter trace flow \eqref{eq:weylflowT01hat}.
Writing $t^\mu{}_{\mu}=t_{\mu\nu}\gamma^{\mu\nu}$ and
$\cO_{t\bar t}=t_{\mu\nu}t_{\alpha\beta}\gamma^{\mu\alpha}\gamma^{\nu\beta}-(t^\mu{}_{\mu})^2$, the quadratic operator is
\begin{equation}\label{eq:cross}
 \vev{\cO_{T\bar T}}=\cO_{t\bar t}-2\alpha t^\mu{}_{\mu}-2\alpha^2.
\end{equation}
Combining \eqref{eq:splitstress}, \eqref{eq:alpha} and \eqref{eq:cross}, we find that the $T\bar{T}$-like trace flow \eqref{eq:weyl-flownew} for the full stress-tensor $\langle T_{\mu\nu}\rangle $ implies the following trace flow for the gravitational stress-tensor $t_{\mu\nu}$,
\begin{align}\label{eq:gravitytraceflow}
 (T_0+2\tilde t e^{-\sigma}\alpha)t^\mu{}_{\mu}
 ={}&-\frac c{12}(R_\gamma-\Box\sigma)
 +\frac{c}{6\epsilon^2}e^\sigma(\eps T_0^2+\Lambda)\nonumber\\
 &+\tilde t e^{-\sigma}\cO_{t\bar t}
 -2\tilde t e^{-\sigma}\alpha^2-2T_0\alpha.
\end{align}
The gravitational sector is thus given by a
$T\bar{T}$-like deformed dilaton gravity theory for dilaton $\sigma$. 
As a consistency check, one can verify that the
exact curvature coupling \eqref{eq:hatD-general}
and potential \eqref{eq:hatV-general}, supplemented
by the non-local contribution discussed in appendix
\ref{app:derivative}, solve the above gravitational
trace flow through two derivatives.

\paragraph{$T\bar{T}$-like deformed Liouville gravity.}
For $\eps\Lambda=-1$, the gravitational sector is more specifically
given by a $T\bar{T}$-like deformed Liouville theory
that extends the integrated Weyl anomaly to finite
cutoff and represents the boundary analogue of the
bulk description of section \ref{sec:fluct}.
The full boundary theory is thus given by a
$T\bar{T}$-deformed CFT coupled to $T\bar{T}$-like
deformed Liouville gravity, obeying the trace flows
\eqref{eq:weylflowT01hat} and \eqref{eq:gravitytraceflow},
respectively. The gravitational sector for $\eps\Lambda=1$
inherits this Liouville origin through the common
seed theory, as discussed in section
\ref{subsec:anomaly-seed}, but we leave a detailed
investigation of the corresponding deformed
Liouville description to future work.

In appendix \ref{app:deformed-Liouville}, we solve
the gravitational trace flow perturbatively in the
rescaled deformation coupling $\tilde t=t\epsilon^2$,
starting from the Weyl anomaly-induced Liouville action
in the undeformed limit. The resulting action
\eqref{eq:dSfirstaction} reproduces the first subleading
contributions to the curvature coupling and potential,
as well as the asymptotically leading four-derivative
and non-local contributions to the effective action
\eqref{eq:eff}.
The kinetic function at this order and the full
non-local completion remain undetermined.
This extends the AdS analysis of
\cite{Callebaut:2026hso} to dS/CFT.

These results can be compared directly with the bulk analysis of section \ref{sec:fluct} and in particular with the asymptotically expanded on-shell bulk action \eqref{eq:Wtilderhoasym} in terms of the fluctuating cutoff, which is related to the Weyl fluctuation via $\sigma=2\tilde\phi+O(\epsilon^2)$. The potential and curvature coupling match through
the displayed asymptotic order, as does the leading
kinetic term.
Moreover, analogous four-derivative structures emerge
at order $\epsilon^2$. Matching their coefficients
requires the full conformal-gauge relation
$\sigma(\tilde\phi)$, including derivative corrections.
For $k=0$ and $T_0=1$, this relation was determined to first subleading order of the asymptotic expansion
in \cite{Callebaut:2026hso} for a timelike brane in AdS$_3$, including
non-local contributions, and extends to spacelike branes in dS$_3$ by
analytic continuation of the curvature radius. It ensures agreement through
cubic order in the fluctuations, including the
$(\nabla\tilde\phi)^2\Box\tilde\phi$ term, without
invoking the small-fluctuation approximation at
finite cutoff considered in the next paragraph.

\paragraph{Small fluctuations at finite cutoff: JT and Liouville.}
We now return to either brane signature and all admitted
bulk cosmological constants and investigate how the gravitational sector $\hat{S}[\gamma,\sigma]$
coupled to the unit-tension $T\bar{T}$-deformed matter theory
gives JT and Liouville-like gravity in a small-Weyl-fluctuation
expansion, allowing us to compare with the small bulk-cutoff fluctuation
analysis of section \ref{subsec:smallfluct}.

For simplicity, we expand again around a
constant-Weyl NBC/CBC saddle with nonzero tension
at finite cutoff. With $\Phi=\sigma-2\log\epsilon$, we choose the
reference tension so that the saddle lies at
$\sigma=0$:
\begin{equation}
	T_0=\dot{A}(\bar{\rho})=F(-2\log\epsilon)\ne0.
\end{equation}
Expanding the exact coefficients
\eqref{eq:hatD-general} and \eqref{eq:hatV-general}
gives
\begin{align}
	\hat D(\sigma)
	&=\frac{\sigma}{T_0}
	+\frac{\eps k\epsilon^2}{4T_0^3}\sigma^2
	+O(\sigma^3),\\
	\hat V(\sigma)
	&=\frac{4\eps(1-T_0)}{\epsilon^2}
	-\frac{2k}{T_0}\sigma
	-\left(
	\frac{k}{T_0}
	+\frac{\eps k^2\epsilon^2}{2T_0^3}
	\right)\sigma^2
	+O(\sigma^3).
\end{align}
Since $\hat E(\sigma)=E(\sigma-2\log\epsilon)$,
the kinetic coefficient through quadratic order
in the fluctuation is $E(-2\log\epsilon)$.\footnote{Expanding
	$E(\sigma-2\log\epsilon)
	=E(-2\log\epsilon)+E'(-2\log\epsilon)\sigma+\cdots$,
	the linear correction multiplies
	$(\nabla\sigma)^2$ and therefore contributes only
	at cubic order in the fluctuation.}
Substitution in \eqref{eq:dSgravity} therefore
gives the local action through two derivatives,
\begin{align}
	\hat S[\gamma,\sigma]
	=\frac c{48\pi}\int\!\dd^2x\sqq\Bigg[
	&\frac{4\eps(1-T_0)}{\epsilon^2}
	+\frac{\sigma}{T_0}(R_\gamma-2k)
	+\frac12E(-2\log\epsilon)(\nabla\sigma)^2
	-\frac{k}{T_0}\sigma^2
	\nonumber\\
	&\qquad \qquad \qquad \qquad +\frac{\eps k\epsilon^2}{4T_0^3}
	\sigma^2(R_\gamma-2k)
	\Bigg]+O(\sigma^3).
	\label{eq:boundary-small-split}
\end{align}
The linear term gives the JT coupling, independent 
of the kinetic coefficient. Through quadratic order,
we can organize the same expression as
\begin{align}
	\hat S[\gamma,\sigma]
	=\frac c{48\pi}\int\!\dd^2x\sqq\Bigg[
	&\frac{4\eps(1-T_0)}{\epsilon^2}
	+\frac{2k}{T_0}
	+\frac1{T_0}\left(
	\sigma R_\gamma+\frac12(\nabla\sigma)^2
	-2ke^\sigma\right)
	+\frac{\eps k\epsilon^2}{4T_0^3}
	\sigma^2(R_\gamma-2k)
	\nonumber\\
	&\qquad \qquad 
	+\frac12\left(E(-2\log\epsilon)-\frac1{T_0}\right)
	(\nabla\sigma)^2
	\Bigg]+O(\sigma^3). \label{eq:boundary-small-split1}
\end{align}
The expression in round brackets multiplied by $1/T_0$ is the
Liouville action density.
For $E(-2\log\epsilon)=1/T_0$, the remaining
kinetic correction vanishes. Besides the fluctuation-independent terms, the gravitational action retains
the additional $\sigma^2(R_\gamma-2k)$ term,
which combines contributions from the quadratic
expansions of $\hat D$ and $\hat V$.

We now compare \eqref{eq:boundary-small-split}-\eqref{eq:boundary-small-split1} with the bulk results
\eqref{eq:bulk-small-quadratic}--\eqref{eq:bulk-small-Liouville}
of section \ref{subsec:smallfluct}.
At lowest order in derivatives,
$\Phi=2A(\bar\rho+\tilde\phi)$ gives\footnote{We use \eqref{eq:warp-eq}--\eqref{eq:saddle}.}
\begin{equation}
	\sigma
	=2T_0\tilde\phi-\eps k\epsilon^2\tilde\phi^2
	+O(\tilde\phi^3),
	\qquad
	\tilde\phi
	=\frac{\sigma}{2T_0}
	+\frac{\eps k\epsilon^2}{8T_0^3}\sigma^2
	+O(\sigma^3). \label{eq:fluctrel}
\end{equation}
With the Brown-Henneaux relation $c=3/(2G)$,
the boundary coupling
$c\,\sigma(R_\gamma-2k)/(48\pi T_0)$
equals the bulk JT coupling
$\tilde\phi(R_\gamma-2k)/(16\pi G)$.
The quadratic correction to the fluctuation
relation \eqref{eq:fluctrel} produces the additional
$\sigma^2(R_\gamma-2k)$ term in
\eqref{eq:boundary-small-split}.
The remaining quadratic potential and the
fluctuation-independent contribution also agree,
with $e^{2A(\bar\rho)}=\epsilon^{-2}$, while the kinetic terms match if
$E(-2\log\epsilon)=1/T_0$.

\subsubsection{Undeformed conformal matter}
\label{subsec:undeformed-matter}
A third useful split retains undeformed conformal
matter and assigns the remaining finite-cutoff
dependence to gravity.
We work explicitly with $\eps\Lambda=-1$,
where the undeformed matter functional follows
from the $\epsilon\rightarrow0$ limit of the
unit-tension $T\bar{T}$-deformed theory $W_{T\bar T}[\hat g(\gamma)]$
defined in \eqref{eq:WTTbarhatg}. 

Although unit tension removes the power-law
divergence arising in the asymptotic limit, a logarithmic curvature divergence
remains. The undeformed matter functional may also be
defined after its subtraction
\cite{deHaro:2000vlm,Skenderis:2002wp}\footnote{To avoid introducing additional notation, we retain the
	notation $W_{CFT}[\gamma]$ of section \ref{subsec:anomaly-seed}, although its definition
	here differs by the subtraction of the logarithmic curvature divergence.}
\begin{equation}\label{eq:undeformed-limit}
	\eps\Lambda=-1:\qquad
	W_{CFT}[\gamma]
	=
	\lim_{\epsilon\rightarrow0}
	\left[
	W_{T\bar T}[\hat g(\gamma)]
	+\frac{c}{24\pi}\log\epsilon
	\int\!\dd^2x\sqq R_\gamma
	\right],
\end{equation}
such that the logarithmic
divergence is removed, while the anomalous behaviour of the stress-tensor is unchanged.
Indeed, the matter trace flow
\eqref{eq:weylflowT01hat} reduces to
\begin{equation}
	\lim_{\epsilon\rightarrow0}
	\vev{\hat T_{\mu\nu}\gamma^{\mu\nu}}
	=-\frac c{12}R_\gamma.
\end{equation}
This relation is unaffected by the topological term in \eqref{eq:undeformed-limit}. We therefore consider the split
\begin{equation}\label{eq:undeformed-split}
	W[\gamma,\Phi]
	=
	W_{CFT}[\gamma]+\bar S[\gamma,\Phi].
\end{equation}
All dependence on the dynamical Weyl factor,
the physical tension and the finite-cutoff
deformation is assigned to $\bar S$.
Relative to the preceding split, we replace
the deformed reference matter functional with
its renormalized undeformed limit and include
their difference in gravity. Note that the asymptotic limit is taken only in the reference matter
functional: the full effective action
remains at finite cutoff. 

Using the local part of the reference functional
\eqref{eq:dSmatterexplicit}, its asymptotic
limit with the choice of holographic renormalization prescribed by \eqref{eq:undeformed-limit} gives
\begin{equation}\label{eq:undeformed-reference}
	W_{CFT}[\gamma]
	=
	\frac c{48\pi}\int\!\dd^2x\sqq
	\left[
	2\log\left(\frac{2}{2-k^2}\right)R_\gamma+2k
	\right]
	+\text{non-local}.
\end{equation}
Subtracting these local reference terms from
\eqref{eq:eff}, we determine the following action for the corresponding gravitational sector
\begin{align}
	\bar S[\gamma,\Phi]
	=\frac c{48\pi}\int\!\dd^2x\sqq\Bigg[
	&2\log\!\left(
	\frac{e^{\Phi/2}+\sqrt{e^\Phi+\eps k}}{2}
	\right)R_\gamma
	+\frac12E(\Phi)(\nabla\Phi)^2+4\eps e^\Phi(F(\Phi)-T_0)-2k
	\Bigg]
	\nonumber\\
	&\qquad \qquad 
	+\text{higher derivatives}+\text{non-local}.
	\label{eq:undeformed-gravity}
\end{align}

For $\eps\Lambda=1$, a real flow does not
admit the $\epsilon\rightarrow0$ limit used above.
Nevertheless, in view of the linking of deformation
trajectories discussed in section
\ref{subsec:common-holo}, an analogous split can be
envisaged in which the undeformed seed CFT is retained
as matter and all contributions accumulated along
the joined deformation trajectories are incorporated
into the gravitational sector, which can thus be
viewed as a deformation of the Liouville description
of the seed's integrated Weyl anomaly.
An analogous undeformed-matter split should also be
possible for flat bulk, but its construction requires
a better understanding of holographic renormalization
in asymptotically flat spacetimes
\cite{Mann:2005yr,Detournay:2014fva,CaldeiraCosta:2013ovp,Ammon:2025jmy},
and of the relation to the asymptotic Carrollian
seed theory, as discussed in section
\ref{subsec:anomaly-seed}.
We leave these extensions for future work.

The undeformed-matter split is particularly suggestive
in view of the formulations of $T\bar{T}$-deformed
theories in terms of undeformed matter coupled to
dynamical gravity
\cite{Dubovsky:2017cnj,Cardy:2018sdv,Dubovsky:2018bmo,
	Callebaut:2019omt,Tolley:2019nmm,Torroba:2022jrk}.
From the bulk perspective, it is also suggestive
of an interpretation in terms of the deconstruction
of the annular region between the finite-cutoff
and asymptotic boundaries
\cite{Caputa:2020lpa,Ondo:2022zgf,Callebaut:2026hso}.

Besides its conceptual interest, this choice of split
has useful applications.
We will employ it in the island calculation of
section \ref{subsec:ds-island}, and in section
\ref{subsec:spectrum-ceff} we discuss how it may
also provide an interpretation for CBC
thermodynamics.

\section{Thermal states and CBC thermodynamics}
\label{sec:spectrum}

In the preceding sections, we focused mostly on  
the local part of the brane effective action $W[\gamma,\Phi]$
and its holographic interpretation as the generating
functional $W_{T\bar{T}\text{-like}}[\gamma,\Phi]$
of a $T\bar{T}$-like deformed CFT set free. This allowed us to recover the NBC and CBC amplitudes for a class of vacuum saddles on maximally symmetric geometries without global identifications. However, thermal preparations also involve global state data that cannot be recovered from the local action alone. In section \ref{subsec:solving}, we write the full Dirichlet
functional as
\begin{equation}\label{eq:thermaldecomposition}
	W[\gamma,\Phi]
	=W_{loc}[\gamma,\Phi]+W_{nonloc}[\gamma,\Phi].
\end{equation}
The local sector $W_{loc}$ contains the potential,
curvature coupling and derivative terms of
\eqref{eq:eff}, while $W_{nonloc}$ includes the
explicit contribution \eqref{eq:nonlocal-main},
derived in appendix \ref{app:derivative}, as well
as further contributions which may encode global state
and preparation data. 

In the following, we consider cylindrical branes ($k=0$) with constant Weyl factor and the corresponding Euclidean tori.   
For these configurations, the curvature coupling
and the derived derivative contributions in the effective action vanish, while the local potential supplies the isotropic part
of the boundary stress tensor.
In section \ref{subsec:unified-spectrum}, we determine the remaining state-dependent
contributions by solving the trace flow, which
fixes the energy spectrum and the partition function for the $T\bar{T}$-like deformed CFT on the cylinder and torus respectively. For simplicity, we restrict to states with vanishing angular momentum.
Through our set-free prescription \eqref{eq:holographicsetfree}, the Weyl extrema of selected contributions to the (analytically continued)  torus generating functional are used to reproduce known CBC amplitudes and thermodynamics in section \ref{subsec:spectrum-ceff}. Finally, section \ref{subsec:thermal-bulk} introduces the corresponding dual bulk solutions and branes, demonstrating how the energy spectrum, torus generating functional, CBC amplitude and thermodynamics are reproduced from direct evaluation of the gravitational action. Since the dual branes are generally not umbilic, they do not represent valid NBC saddles, but they are allowed by CBC. 

The $T\bar T$ spectrum, torus $T\bar T$ constructions and their finite-cutoff DBC holographic interpretation are established in \cite{Zamolodchikov:2004ce,Smirnov:2016lqw,Cavaglia:2016oda,McGough:2016lol,Aharony:2018bad}, while their $T\bar T+\Lambda$ generalizations have been studied in \cite{Gorbenko:2018oov,Torroba:2022jrk,Shyam:2021ciy,Coleman:2021nor,Batra:2024kjl,Coleman:2022lii}. The AdS$_3$ and dS$_3$ CBC torus amplitudes and conformal thermodynamics have been studied in \cite{Coleman:2020jte,Anninos:2024wpy,Allameh:2025gsa,Galante:2025tnt,Hamdan:2026olq}, with related flat-space CBC thermodynamics investigated in \cite{Banihashemi:2024yye,Hamdan:2026olq}. Here these results provide a test of our common $(\Lambda,\eps)$ set-free prescription and its holographic interpretation for CBC. We will mostly keep $\eps$ general, although
a standard thermodynamic interpretation is
available only for timelike branes ($\eps=1$). 

\subsection{$T\bar{T}$-like deformed energy spectra and torus amplitudes}\label{subsec:unified-spectrum}
Let us fix the reference metric to a cylinder 
\begin{equation}\label{eq:cylinderstateW}
 \gamma=-\eps \, \beta^2\,\dd t^2+ \dd\phi^2,\qquad\phi\sim\phi+1.
\end{equation}
We write the brane metric as
\begin{equation} \label{gBL}
   g=e^{\Phi}\gamma=-\eps \, B^2 \, dt^2+L^2 \, d\phi^2, \qquad L=e^{\Phi/2}, \qquad B= L \beta,
\end{equation}
and restrict to constant Weyl factors $\Phi$. Here $L=e^{\Phi/2}$ is the proper circumference of the cylinder, while $\beta$ and $B$ play the role of the reference and proper lapse functions, respectively.  For a stationary, translation-invariant state with zero angular momentum, labeled by the index $n$, the reference energy and pressure are\footnote{For $\eps=-1$, these are formal stress-tensor responses rather than energies and pressures.}
\begin{equation}\label{eq:spectrumstressdefinitions}
 E_n=-\frac{\eps}{2\pi \beta^2}\vev{T_{tt}}_n,\qquad
 p_n=-\frac1{2\pi}\vev{T_{\phi\phi}}_n.
\end{equation}
The proper energy and pressure are\footnote{At fixed stationary state, a constant lapse change only rescales the time coordinate, so the proper energy and pressure do not depend on $B$.}
\begin{equation} \label{eq:properenergydef}
	\mathcal E_n(L)=E_n/L, \qquad  \mathcal P_n=p_n/L^2.
\end{equation}
Varying the proper lapse
$B$ and the spatial circumference $L$ independently, one obtains
\begin{equation}\label{eq:cylindermetricvariation} 
 \delta W_n=\Delta t \left(-\,\mathcal E_n(L)\,\delta B
 +B \, \mathcal{P}_n \, \delta L\right).
\end{equation}
Here we used $\delta W=(4\pi)^{-1}\int\sqrt{|g|}\,\vev{\cT_{\mu\nu}}\delta g^{\mu\nu}$ and $\langle T_{\mu\nu}\rangle=\langle \mathcal{T}_{\mu\nu}\rangle$. Equality of mixed metric variations $\partial_B \partial_L W_n=\partial_L\partial_B W_n$ then implies $\mathcal P_n=-\partial_L\mathcal E_n(L)$.
Substituting into the $T\bar{T}$-like trace flow equation \eqref{eq:weyl-flownew} with $R_\gamma=0$ and $\Box \Phi=0$ gives
\begin{equation}\label{eq:unifiedenergyODE}
 T_0(\mathcal E_n+L\partial_L\mathcal E_n)
 =\frac{c}{12\pi}(\eps T_0^2+\Lambda)L+\frac{12\pi \eps}{c} \mathcal E_n\partial_L\mathcal E_n.
\end{equation}
This is a first-order nonlinear spectral equation, analogous to the inviscid Burgers equation governing ordinary \(T\bar T\)-deformed spectra \cite{Smirnov:2016lqw,Cavaglia:2016oda}. It can be integrated directly, since
\begin{equation}
	\partial_L\left[\left(T_0L-\frac{12\pi\varepsilon}{c}\mathcal E_n\right)^2+\eps\Lambda L^2\right]=0.
\end{equation}
The proper-energy spectrum is thus\footnote{Although the other square-root sign is also a solution, here we display only the branch with the standard holographic $T\bar{T}$ interpretation. From the gravitational perspective discussed in section \ref{subsec:thermal-bulk}, the other branch describes the complementary bulk region (retaining the opposite side of the EOW brane).}
\begin{equation}\label{eq:unifiedenergyspectrum}
 \mathcal E_n(L)=\frac{c\eps}{12\pi}\left(T_0L-\sqrt{C_n-\eps\Lambda L^2}\right).
\end{equation}
$C_n$ is an integration constant for each chosen state. Assuming a holographic dual, it can be fixed by matching the Brown--York energy of the corresponding bulk geometry, as we do in section \ref{subsec:thermal-bulk}. Equivalently, for $\eps\Lambda=-1$ and critical tension $T_0=1$, one can use the CFT seed from the large-$L$ limit. Matching $\mathcal E_n(L)\sim a_n/L$ gives
\begin{equation}\label{eq:spectrumCFTconstant}
 C_n=-\frac{24\pi\varepsilon}{c} a_n,\qquad
 a_n=2\pi\left(\Delta_n-\frac c{12}\right).
\end{equation}
Here $a_n$ is the standard circle-CFT energy coefficient in the selected zero-momentum sector, with the vacuum Casimir energy corresponding to $\Delta_{vac}=0$ and thus $C_{\text{vac}}=4\varepsilon\pi^2$ \cite{Cardy:1986ie}. In timelike AdS$_3$ this recovers the ordinary $T\bar T$ spectrum with $\mu=24\pi/c=16\pi G$ \cite{Smirnov:2016lqw,Cavaglia:2016oda,McGough:2016lol}. The energy spectrum formula \eqref{eq:unifiedenergyspectrum} is also familiar from $T\bar T+\Lambda$ \cite{Gorbenko:2018oov,Torroba:2022jrk,Shyam:2021ciy,Coleman:2021nor,Batra:2024kjl}. When $\eps\Lambda=1$, as in the $T\bar T+\Lambda$ construction or Cauchy-slice holography \cite{WallAraujo-Regado:2022gvw}, the constant $C_n$ is supplied by continuation and matching of deformation trajectories. A non-critical tension $T_0\neq1$ simply adds the state-independent area contribution $c\varepsilon (T_0-1)L/12\pi$ to the spectral response.

We now consider tori ($k=0$), which in the $\eps=1$ case are obtained from Wick rotation to Euclidean time, 
again with constant Weyl factor $\Phi$. 
While $B$ and $L$ in \eqref{gBL} are the independent lapse and spatial-scale sources used on the cylinder, 
they take the role of the torus' thermal and spatial circumferences, while $\beta=B/L$ parametrizes the torus conformal shape.\footnote{We normalize the Euclidean thermal coordinate to have unit period.} 
The Euclidean compactification of the cylinder into a torus 
allows us to discuss thermodynamics. 
However, rather than changing the signature from Lorentzian to Euclidean only in this section of the paper, we discuss an analytically continued version of the torus, retaining factors of $\Delta t$ and working with bulk Lorentzian-signature convention. Throughout, references to the torus are to be understood in this analytically continued sense (for $\eps=1$), with the focus being on the matching of bulk and boundary/brane perspectives.

A stationary state contributes
$W_n(B,L)=-\Delta t B\mathcal E_n(L)$.
The full thermal Dirichlet amplitude involves a
sum over states. In the following, we work at
leading semiclassical order with selected
zero-angular-momentum saddle contributions,
denoting their generating functionals by $W$.
Their variation reads
\begin{equation}\label{eq:torusactionvariation}
\delta W=-\frac{\Delta t}{2\pi}
\left(L\vev{\cT^t{}_t}\delta B
+B\vev{\cT^\phi{}_\phi}\delta L\right),
\end{equation}
where $ \mathcal{T}^{\alpha}_{\;\;\;\nu}=g^{\mu\alpha}\mathcal{T}_{\mu\nu}$. The $T\bar{T}$-like trace flow equation \eqref{eq:weyl-flownew} on the torus is therefore
\begin{equation}\label{eq:torusunfactoredflow}
 -\frac{T_0}{\Delta t}\left(\frac{\partial_BW}{L}
 +\frac{\partial_LW}{B}\right)
 =\frac{c}{12\pi}(\eps T_0^2+\Lambda)
 +\frac{12\pi\eps}{c(\Delta t)^2}
 \frac{\partial_BW}{B}\frac{\partial_LW}{L}.
\end{equation}
For $W_n=-\Delta t B\mathcal E_n(L)$ this is precisely
\eqref{eq:unifiedenergyODE}. In standard CFT language,
 a torus partition function is a trace over states propagated along one
 cycle: exchanging the quantization and propagation cycles gives the
 complementary channel, related by modular exchange \cite{Cardy:1986ie,Aharony:2018bad}.
The spatial-circle vacuum contribution is
 $-\Delta t B\mathcal E_{vac}(L)$, while the exchanged vacuum channel
 is $-\Delta t L\mathcal E_{vac}(B)$. We write $W^{\mathrm{sp}}_{T\bar{T}\text{-like}}$ and $W^{\mathrm{th}}_{T\bar{T}\text{-like}}$
 for these two contributions to $W[\gamma,\Phi]\equiv W_{T\bar{T}\text{-like}}[\gamma,\Phi]$,
 where the superscripts refer to the spatial and
 thermal channels, respectively.\footnote{As discussed in section \ref{subsec:thermal-bulk}, they indicate which circle contracts in the corresponding bulk filling.}
The dominant contribution
 depends on the ratio $\beta= B/L$. The torus trace flow \eqref{eq:torusunfactoredflow} is solved by\footnote{Once again, we chose the branch reducing to the standard holographic interpretation. Holographically, the opposite square-root sign corresponds to retaining the complementary bulk region.}
\begin{align}
 W_{T\bar{T}\text{-like}}^{\mathrm{sp}}(B,L)&=-\frac{c\eps \Delta t}{12\pi}B
 \left(T_0L-\sqrt{C-\eps\Lambda L^2}\right), \label{eq:spectrumtorusactionssp}\\
 W_{T\bar{T}\text{-like}}^{\mathrm{th}}(B,L)&=-\frac{c\eps \Delta t}{12\pi} L
 \left(T_0B-\sqrt{C-\eps\Lambda B^2}\right). \label{eq:spectrumtorusactionsth}
\end{align}
In terms of the reference metric $\gamma(\beta)$ and the Weyl factor $\Phi$, these expressions take the form
\begin{gather}
	\boxed{
		W_{T\bar{T}\text{-like}}^{\mathrm{sp}}[\gamma,\Phi]
		=-\frac{c \eps \Delta t}{12\pi}\beta
		\left[T_0e^\Phi-
		\sqrt{C e^\Phi-\eps\Lambda e^{2\Phi}}
		\right]
	}\label{eq:spectrumtorusactionsspnew}
	\\[6pt]
	\boxed{
		W_{T\bar{T}\text{-like}}^{\mathrm{th}}[\gamma,\Phi]
		=-\frac{c \eps \Delta t}{12\pi}\beta
		\left[T_0e^\Phi-
		\sqrt{(C/\beta^2)e^\Phi-\eps\Lambda e^{2\Phi}}
		\right] 
	} \, . \label{eq:spectrumtorusactionsthnew}
\end{gather}
Here $C\equiv C_{\text{vac}}$ denotes the integration constant of the selected vacuum state, fixed by the corresponding CFT seed or bulk preparation. For $\eps\Lambda=-1$ and asymptotic tension
$T_0=1+\mathcal{O}(e^{-\Phi})$,
taking the undeformed limit $\Phi\rightarrow\infty$
at fixed conformal shape $\beta$ and using
$C=C_{\mathrm{vac}}=4\eps\pi^2$ reproduces,
up to the tension-dependent area term, the
undeformed CFT vacuum-channel contributions
\begin{equation}\label{eq:undeformed-torus}
	W^{\mathrm{sp}}_{\mathrm{CFT}}[\gamma]
	=\Delta t\frac{\pi c}{6}\beta,
	\qquad
	W^{\mathrm{th}}_{\mathrm{CFT}}[\gamma]
	=\Delta t\frac{\pi c}{6\beta}.
\end{equation}

The relation to the local sector of our effective action \eqref{eq:eff} can be made explicit. As we already mentioned, on these tori the curvature coupling and terms involving derivatives of the Weyl factor vanish since $R_{\gamma}=0$ and $\Phi$ is constant. The local potential \eqref{eq:V} instead gives a non-trivial contribution. For example, the cycle-exchanged
contribution \eqref{eq:spectrumtorusactionsth} decomposes as
\begin{equation}\label{eq:spectrumlocalsplit}
	W^{\mathrm{th}}_{T\bar{T}\text{-like}}
	=
	\underbrace{
		\frac{c\eps \Delta t }{12\pi}L B(\sqrt{-\varepsilon \Lambda}-T_0)
	}_{W_{loc}=\frac{c}{48\pi}\int d^2x \sqrt{|\gamma|} \, V(\Phi)}
	+
	\underbrace{
		\frac{c\eps \Delta t}{12\pi}\frac{L}{B}
		\left(\frac{C}{\sqrt{(C/B^2)-\eps\Lambda}+\sqrt{-\varepsilon \Lambda}}\right)
	}_{W_{nonloc,\mathrm{th}}}.
\end{equation}
The first term is precisely the local potential of \eqref{eq:eff} evaluated on the torus, while the second is the restriction of the remaining
non-local contribution to the selected preparation. It contains the global state information absent from the
local action and supplies the anisotropic stress-tensor response
that cannot be recovered from a zero-derivative local stress
tensor proportional to the metric.

The Dirichlet thermal energy and entropy of each torus contribution are defined as
\begin{equation}
	\mathcal E_{D}^{a}
	=-\frac{1}{\Delta t}\partial_B W^a_{T\bar{T}\text{-like}},
	\qquad
	\mathcal S_{D}^a
	=\frac{1}{\Delta t}(1-B\partial_B)W^a_{T\bar{T}\text{-like}},
	\qquad a=\mathrm{sp},\mathrm{th},
\end{equation}
where derivatives are taken at fixed $L$, and can be related directly to the cylinder spectrum. We find that the spatial-circle channel has the vacuum energy
of the cylinder spectrum and vanishing semiclassical
entropy
\begin{align} \label{EDsp}
	\mathcal E_{D}^{\mathrm{sp}}
	=\mathcal E_{\mathrm{vac}}(L)
	=\frac{c\eps}{12\pi}
	\left(T_0L-\sqrt{C-\eps\Lambda L^2}\right), \qquad
	\mathcal S_{D}^{\mathrm{sp}}=0,
\end{align}
while the thermal-circle channel follows from
exchanging the torus cycles
\begin{align} 
	\mathcal E_{D}^{\mathrm{th}}
	&=L\partial_B\mathcal E_{\mathrm{vac}}(B)
	=\frac{ c \eps }{12\pi}L
	\left(T_0+\frac{\eps\Lambda B}
	{\sqrt{C-\eps\Lambda B^2}}\right), \label{EDth}
	\\
	\mathcal S_{D}^{\mathrm{th}}
	&=L\left[B\partial_B\mathcal E_{\mathrm{vac}}(B)
	-\mathcal E_{\mathrm{vac}}(B)\right]
	=\frac{c\eps C L}
	{12\pi\sqrt{C-\eps\Lambda B^2}}. \label{SDth}
\end{align}

\subsection{Setting the torus free: CBC thermodynamics}
\label{subsec:spectrum-ceff}

We now apply the set-free prescription \eqref{eq:holographicsetfree}
to each selected (continued) torus contribution  to obtain the corresponding semiclassical CBC amplitudes:
\begin{equation}\label{eq:spectrumCBCscale}
	\mathcal A_{\text{CBC}}(\gamma)=\int\mathcal D\Phi\,
	e^{iW_{T\bar{T}\text{-like}}[\gamma,\Phi]\big|_{T_0=K/2}}=e^{iW_{T\bar{T}\text{-like}}[\gamma,\Phi^{\star}]\big|_{T_0=K/2}}.
\end{equation}
CBC fixes the
conformal shape $\beta=B/L$ in the reference metric \eqref{eq:cylinderstateW} and the trace of the extrinsic curvature $K=2T_0$,
while leaving the Weyl factor dynamical. We use $	L=e^{\Phi/2}$ and $B=\beta e^{\Phi/2}$. For each channel $a=\mathrm{th},\mathrm{sp}$,
the CBC saddle $\Phi^\star_a$ satisfies
$\delta W^a_{T\bar{T}\text{-like}}[\gamma,\Phi]/\delta\Phi=0$ at fixed
$\gamma$ (thus fixed $\beta$) and fixed vacuum constant $C$.
The corresponding $T\bar{T}$-like deformed generating functionals are given by \eqref{eq:spectrumtorusactionsspnew} and \eqref{eq:spectrumtorusactionsthnew}, i.e.
\begin{align}\label{eq:spectrumCBCactions}
	W^{\mathrm{th}}_{T\bar{T}\text{-like}}[\gamma,\Phi]
	&=-\frac{c \eps \Delta t}{12\pi} \beta
	\left(\frac{K}{2}e^\Phi-
	\sqrt{(C/\beta^2)e^\Phi-\eps\Lambda e^{2\Phi}}
	\right),\nonumber\\
	W^{\mathrm{sp}}_{T\bar{T}\text{-like}}[\gamma,\Phi]
	&=-\frac{c \eps \Delta t}{12\pi} \beta
	\left(\frac{K}{2}e^\Phi-
	\sqrt{C e^\Phi-\eps\Lambda e^{2\Phi}}
	\right),
\end{align}
in terms of the dynamical Weyl factor $\Phi$, the fixed conformal shape $\beta$ and trace of extrinsic curvature $K$. For the thermal channel, the equation of motion reads
\begin{equation}\label{eq:explicitCBCstationarity}
	K=\frac{(C/\beta^2)-2\eps\Lambda e^\Phi}
	{\sqrt{(C/\beta^2)e^\Phi-\eps\Lambda e^{2\Phi}}}.
\end{equation}
For the spatial channel, simply replace $C/\beta^2$ by
$C$. The saddle values for the Weyl factor are 
\begin{align}\label{eq:spectrumCBCsaddles}
	\Lambda=\pm1: \qquad e^{\Phi^\star_{\mathrm{th}}}
	=\frac{C}{2\eps\Lambda\beta^2}
	\left(1\mp\frac{K}{\sqrt{K^2+4\eps\Lambda}}\right),
	\;\;\;
	e^{\Phi^\star_{\mathrm{sp}}}
	=\frac{C}{2\eps\Lambda}
	\left(1\mp\frac{K}{\sqrt{K^2+4\eps\Lambda}}\right)
\end{align}
and
\begin{equation}
	\Lambda=0: \qquad e^{\Phi^\star_{\mathrm{th}}}
	=\frac{C}{K^2\beta^2},\qquad
	e^{\Phi^\star_{\mathrm{sp}}}
	=\frac{C}{K^2}.
\end{equation}
Setting the $T\bar{T}$-like deformed CFT on the torus free thus produces the following CBC amplitudes
\begin{equation} \label{eq:acbcth}
	\boxed{-i\log\mathcal A^{\mathrm{th}}_{\text{CBC}}=W_{T\bar{T}\text{-like}}^{\mathrm{th}}[\gamma,\Phi^\star_{\mathrm{th}}]=\Delta t \frac{\pi c_{conf}}{6\beta}}
\end{equation}
\begin{equation} \label{eq:acbcsp}
	\boxed{-i\log\mathcal A^{\mathrm{sp}}_{\text{CBC}}=W_{T\bar{T}\text{-like}}^{\mathrm{sp}}[\gamma,\Phi^\star_{\mathrm{sp}}]=\Delta t \frac{\pi c_{conf}\beta}{6}}
\end{equation}
where we defined the CBC central charge
\begin{equation}\label{eq:spectrumceffpartition}
	\boxed{c_{conf}=\frac{\eps \, C}{2\pi^2}\frac{c}{K\pm\sqrt{K^2+4\eps\Lambda}}} \, . 
\end{equation}
The negative branch in \eqref{eq:spectrumCBCsaddles}
and positive branch in \eqref{eq:spectrumceffpartition}
apply for $C>0$, while the opposite branches apply
for $C<0$ when admissible. Real saddles require
$K>2$ for $\eps\Lambda=-1$, $C>0$ for
$\eps\Lambda=1$, and both $C>0$ and $K>0$
for $\Lambda=0$.

The CBC thermal energy $\mathcal{E}_{conf}$, entropy $\mathcal{S}_{conf}$ and heat capacity $\mathcal{C}_{conf}$ are given by
\begin{align}
	&\mathcal{E}_{conf}^{a}=-\frac{1}{\Delta t}\partial_{\beta} W^a_{T\bar{T}\text{-like}}[\gamma,\Phi^{\star}_a],
	\\
	& \mathcal{S}_{conf}^a=\frac{1}{\Delta t}(1-\beta \partial_{\beta})W^a_{T\bar{T}\text{-like}}[\gamma,\Phi^{\star}_a],
	\\
	& \mathcal{C}_{conf}^a=-\beta \partial_{\beta}\mathcal{S}_{conf}^a.
\end{align}
Thus, for the thermal and spatial channels we obtain respectively
\begin{equation}
	\mathcal{E}_{conf}^{\text{th}}=\frac{\pi c_{conf}}{6\beta^2}, \qquad \qquad \mathcal{S}_{conf}^{\text{th}}=\mathcal{C}_{conf}^{\text{th}}=\frac{\pi c_{conf}}{3\beta},
\end{equation}
and
\begin{equation}
	\mathcal{E}_{conf}^{\text{sp}}=-\frac{\pi c_{conf}}{6}, \qquad \qquad \mathcal{S}_{conf}^{\text{sp}}=\mathcal{C}_{conf}^{\text{sp}}=0.
\end{equation}
For positive CBC central charge, the entropy in the thermal channel has the Cardy-like square-root behaviour
\begin{equation}\label{eq:SconfCardy}
	\boxed{\mathcal{S}_{conf}^{\text{th}}=2\pi\sqrt{\frac{c_{conf}\mathcal E_{conf}^{\text{th}}}{6\pi}}}
\end{equation}
The results of this section reproduce known CBC amplitudes and conformal thermodynamics corresponding to the dual bulk geometries with a CBC EOW brane \cite{Coleman:2020jte,Anninos:2024wpy,Banihashemi:2024yye,Allameh:2025gsa,Hamdan:2026olq}, as we review in the next section. Remarkably, as already observed in the above-mentioned
works, these quantities take the same
functional form as those of an undeformed CFT, but
with a modified central charge $c_{conf}$. Our unified derivation emphasizes the independence
of this feature from the bulk cosmological constant $\Lambda$.
This suggests a possible effective holographic
interpretation of 3D gravity with CBC branes which relates to an undeformed CFT with a $K$-dependent central charge.

From the holographic perspective, our derivations
provide a direct interpretation of the origin of $c_{conf}$ and the emergent CFT-like thermodynamics, either in terms of setting a $T\bar{T}$-like deformed CFT free (with $T\bar T$-like flow \eqref{eq:weyl-flownew} and set free prescription \eqref{eq:holographicsetfree}) 
or in terms of coupling the undeformed CFT to dynamical gravity. 
Indeed, the CBC
energies are related to the Dirichlet energies by $\mathcal E_{conf}^{a}=L_a^\star\mathcal E_D^a\big|_{\Phi=\Phi_a^\star}$ with $L_a^\star=e^{\Phi_a^\star/2}$.
In particular, the CBC spatial-channel energy can be identified with the reference energy of the $T\bar{T}$-deformed
vacuum evaluated at the set-free value of the Weyl
factor, $\mathcal E_{conf}^{\mathrm{sp}}=L_{\mathrm{sp}}^\star\mathcal E_{\mathrm{vac}}(L_{\mathrm{sp}}^\star)=-\frac{\pi c_{conf}}{6}$, while
the corresponding thermal-channel energy follows
from the exchanged vacuum channel in the same way. Moreover, an undeformed conformal-matter split of the type discussed
in section \ref{subsec:undeformed-matter}, i.e. $W_{T\bar{T}\text{-like}}[\gamma,\Phi]=W_{CFT}[\gamma]+\bar{S}[\gamma,\Phi]$, suggests a complementary effective interpretation for $c_{conf}$ in terms of undeformed
conformal matter coupled to gravity. From this perspective, the shift in central charge $c_{conf}-c$ may
be attributed entirely to the coupling with the gravitational sector, with $\bar S_{\mathrm{sp}}[\gamma,\Phi_{\mathrm{sp}}^\star]
=\Delta t\frac{\pi(c_{conf}-c)}{6}\beta$ and $\bar S_{\mathrm{th}}[\gamma,\Phi_{\mathrm{th}}^\star]
=\Delta t\frac{\pi(c_{conf}-c)}{6\beta}$.

\subsection{Energies and torus actions from the bulk}\label{subsec:thermal-bulk}
In section \ref{subsec:unified-spectrum}, we derived the cylinder spectrum and torus generating functional of the $T\bar{T}$-like deformed CFT from the trace flow equation \eqref{eq:weyl-flownew}, and we obtained the corresponding CBC amplitudes and thermodynamics by setting it free in section \ref{subsec:spectrum-ceff}. Here, we introduce the dual bulk geometries and reproduce the previous results from evaluating the on-shell gravitational action with DBC or CBC at the EOW brane. In particular, we first obtain the energy at fixed bulk state parameter
from the Brown--York tensor, for either value of $\eps$, and match it to the $T\bar{T}$-like deformed energy spectrum \eqref{eq:unifiedenergyspectrum}. We then specialize
to timelike boundaries ($\eps=1$) and evaluate the on-shell total action with DBC on the corresponding bulk geometries, distinguishing between contractible thermal or spatial circles. These on-shell bulk actions 
reproduce the $T\bar{T}$-like deformed generating functionals on the torus \eqref{eq:spectrumtorusactionssp}-\eqref{eq:spectrumtorusactionsth} and their thermodynamics \eqref{EDsp}-\eqref{SDth}. Finally, we show that the on-shell total action with CBC matches the set-free amplitudes \eqref{eq:acbcth}-\eqref{eq:acbcsp} and thus the conformal thermodynamics. Throughout, we use
$S_{tot}=S_{EH}+S_{GH}+S_{T_0}$ for the Einstein--Hilbert,
Gibbons--Hawking and EOW brane tension terms in \eqref{eq:action}. A unified bulk analysis of CBC torus amplitudes
and conformal thermodynamics for arbitrary $\Lambda$,
also encompassing non-uniform conformal boundaries,
was recently presented in \cite{Hamdan:2026olq}.

Consider the following bulk solutions ($R_{MN}=2\Lambda G_{MN}$)
\begin{equation}\label{eq:finitewallmetric}
	G_{MN}(X)dX^M dX^N=\frac{\eps\,d r^2}{f(r)}-\eps f(r)d\tau^2+r^2 d\phi^2,\quad f(r)=C_b-\eps\Lambda r^2,\quad\phi\sim\phi+1.
\end{equation}
This metric describes several familiar locally
constant-curvature geometries, depending on
$(\Lambda,\eps,C_b)$, as summarized in
Table~\ref{tab:bulk-geometries}.
For $f(r)>0$, constant-$r$ hypersurfaces are
timelike for $\eps=1$ and spacelike for $\eps=-1$.
The corresponding regions can be related across
horizons by changing the sign of $\eps$ and $C_b$.
\begin{table}[b]
	\centering
	\small
	\renewcommand{\arraystretch}{1.25}
	\setlength{\tabcolsep}{5pt}
	\begin{tabular}{|c|c|c|l|l|}
		\hline
		$\eps$ & $\Lambda$ & $C_b$
		& \textbf{Bulk geometry} & \textbf{Retained region} \\
		\hline
		$+1$ & $-1$ & $-r_h^2$
		& non-rotating BTZ exterior & $r_h<r\leq L$ \\
		$+1$ & $-1$ & $4\pi^2$
		& Thermal AdS$_3$ & $0\leq r\leq L$ \\
		$+1$ & $0$ & $4\pi^2$
		& Flat space & $0\leq r\leq L$ \\
		$+1$ & $+1$ & $4\pi^2$
		& Static dS$_3$ (pole filling)
		& $0\leq r\leq L<2\pi$ \\
		$+1$ & $+1$ & $r_h^2$
		& Static dS$_3$ (cosmic filling)
		& $L\leq r\leq r_h$ \\
		\hline
		$-1$ & $-1$ & $r_h^2$
		& non-rotating BTZ interior & $0<r<r_h$ \\
		$-1$ & $0$ & $C_b>0$
		& Flat Milne region & $r>0$ \\
		$-1$ & $+1$ & $-r_h^2$
		& dS$_3$ cosmological region
		& $r>r_h$ \\
		\hline
	\end{tabular}
	\caption{Selected bulk geometries described by
		the metric ansatz \eqref{eq:finitewallmetric} with $f(r)>0$.
		For $\eps=1$, the thermal and spatial-circle
		fillings are distinguished by the cycle
		that contracts smoothly. For $\eps=-1$,
		the geometries describe cosmological regions
		with spacelike constant-$r$ hypersurfaces.}
	\label{tab:bulk-geometries}
\end{table}
We insert a cylindrical EOW brane at the constant location 
\begin{equation}
\text{EOW:} \qquad r=L.
\end{equation}
The brane is timelike for $\eps=1$
and spacelike for $\eps=-1$. Rescaling the coordinate $\tau$ and its integration domain $\Delta \tau$ as 
\begin{equation}\label{eq:thermalbulkmetric}
	\tau=\frac{B}{\sqrt{f(L)}}\, t, \qquad \Delta\tau=\frac{B}{\sqrt{f(L)}}\,\Delta t 
\end{equation}
puts the induced metric on the brane in the form
\eqref{gBL}. Retaining the $r<L$ side of the bulk, the brane's extrinsic curvature has the following components
\begin{equation}
	K^t{}_t=\frac{f'(L)}{2\sqrt{f(L)}},\qquad
	K^\phi{}_\phi=\frac{\sqrt{f(L)}}{L}.
\end{equation}
Using the definition of the quasi-local energy in terms of the Brown--York stress-tensor \eqref{eq:BY} \cite{Brown:1992br}, we obtain
\begin{equation}\label{eq:finitewallenergy}
	\mathcal E_{bulk}=\frac{\eps L}{2\pi B^2}T_{tt}^{BY}=\frac{\eps}{\kappa}
	\left(T_0L-\sqrt{C_b-\eps\Lambda L^2}\right).
\end{equation}
This reproduces the $T\bar{T}$-like deformed energy spectrum on the cylinder \eqref{eq:unifiedenergyspectrum}
upon identifying $C_n=C_b$. Thus the bulk
state parameter $C_b$ directly fixes the spectral integration constant $C_n$.
Reversing the retained side reverses the normal and selects the other
square-root branch.

To reproduce the torus generating functionals from the bulk, we restrict for simplicity to timelike branes ($\eps=1$). There are two distinct smooth fillings,
distinguished by which torus cycle contracts. 
Let us start from the contributions corresponding to a contracting thermal circle, which are associated to $W_{T\bar{T}\text{-like}}^{\text{th}}$ in \eqref{eq:spectrumtorusactionsth}. As summarized in Table~\ref{tab:bulk-geometries}, the metric \eqref{eq:finitewallmetric} includes the exterior of a
nonrotating BTZ black hole ($\Lambda=-1$, $C_b=-r_h^2$, $r_h\le r\le L$) and the cosmic patch of static dS$_3$ ($\Lambda=1$, $C_b=r_h^2$, $L\le r\le r_h$). For $\Lambda=\pm1$, the thermal circle closes smoothly at the horizon
$r=r_h$. Regularity fixes \cite{Gibbons:1976ue,Gibbons:1977mu}
\begin{equation}\label{eq:thermalregularity}
	\Delta\tau=\frac{2\pi \Delta t}{r_h},\quad \qquad
	r_h=\frac{2\pi L}{\sqrt{4\pi^2-\Lambda B^2}}.
\end{equation}
Direct evaluation of the three terms in the on-shell gravitational action \eqref{eq:action} gives
\begin{align}\label{eq:thermalbulkintegrals}
	\Lambda=\pm1: \;\;\;\; S_{EH}^{\mathrm{th}}=\frac{\Delta\tau}{\kappa}(r_h^2-L^2), \;\;\; S_{GH}^{\mathrm{th}}=\frac{\Delta\tau}{\kappa}(2L^2-r_h^2), \;\;\; S_{T_0}^{\mathrm{th}}=-\frac{\Delta\tau}{\kappa}T_0L\sqrt{f(L)}.
\end{align}
The bulk geometry corresponding to the contracting thermal circle contribution for $\Lambda=0$ is compactified (flat) Rindler space \cite{Banihashemi:2024yye}, with
metric
\begin{equation}\label{eq:rindlerfinitewall}
	G_{MN}(X)dX^MdX^N=\dd R^2-(2\pi R)^2 d t^2+L^2 d\phi^2,
	\qquad \phi\sim\phi+1.
\end{equation}
At $R=R_b$, we have $B=2\pi R_b$, $K=R_b^{-1}$ and
the Einstein--Hilbert term vanishes. For all $\Lambda$ cases, the total on-shell action corresponding to the contracting thermal circle contribution evaluates to
\begin{equation}\label{eq:thermalbulksum}
	 S_{tot}^{\text{th}}=-\frac{\Delta t}{\kappa} L
	\left(T_0B-\sqrt{4\pi^2-\Lambda B^2}\right).
\end{equation}
Thus, we see that the on-shell total action with the DBC brane in the relevant BTZ, static dS$_3$ and flat Rindler patches agrees with the cycle-exchanged contribution to the generating functional of the $T\bar{T}$-like deformed CFT on the torus \eqref{eq:spectrumtorusactionsth} with $C=4\pi^2$, i.e. $W_{T\bar{T}\text{-like}}^{\text{th}}=S^{\text{th}}_{tot}$. The corresponding bulk energy \eqref{eq:finitewallenergy} takes the form
\begin{equation}\label{eq:thermalenergyactionrelation}
	\mathcal E_{bulk}^{\text{th}}=-\frac{1}{\Delta t}\partial_BS_{tot}^{\text{th}}	=\frac{L}{\kappa}
	\left(T_0+\frac{\Lambda B}
	{\sqrt{4\pi^2-\Lambda B^2}}\right),
\end{equation}
and can be identified with the Dirichlet thermal energy \eqref{EDth}. Note that for $\Lambda=1$, the retained side is $r>L$, hence the opposite square root branch should be used in \eqref{eq:finitewallenergy}. For the thermal Rindler geometry we have
$\mathcal E_{bulk}^{\text{th}}=T_0L/\kappa$, corresponding to the fixed-state
cylinder parameter $C_n=0$, and we can conveniently define $L\equiv r_h$. Then, for all $\Lambda$ cases, the bulk entropy is given by the Bekenstein--Hawking horizon
entropy
\begin{equation}
 \mathcal S_{bulk}^{\text{th}}=\frac{1}{\Delta t}(1-B\partial_B)S_{tot}^{\text{th}}=\frac{ 4\pi^2 L}
 {\kappa\sqrt{4\pi^2-\Lambda B^2}}=\frac{r_h}{4G}=\mathcal S_{\mathrm{hor}},
\end{equation}
and matches the Dirichlet entropy \eqref{SDth}. The total on-shell action can thus be rewritten as 
\begin{equation}
	S_{tot}^{\text{th}}=\Delta t(\mathcal S_{\mathrm{hor}}-B\mathcal E_{bulk}^{\text{th}}).
\end{equation}
We can now focus on the patches corresponding to a contracting spatial circle, which are associated to $W_{T\bar{T}\text{-like}}^{\text{sp}}$ in \eqref{eq:spectrumtorusactionssp}. For the solutions \eqref{eq:finitewallmetric} with $0\le r\le L$, the $\phi$ circle contracts at $r=0$. Because $\phi$ has period one, smoothness fixes $C_b=4\pi^2$,
independent of $\Lambda$. These bulk solutions correspond to thermal AdS$_3$ ($\Lambda=-1$), the pole patch of static dS$_3$ ($\Lambda=1$) and circular flat space ($\Lambda=0$). The three terms in the on-shell gravitational action \eqref{eq:action} evaluate to
\begin{align}\label{eq:thermalpoleintegrals}
	S_{EH}^{\text{sp}}=\frac{\Delta\tau}{\kappa}\Lambda L^2,\qquad 
	S_{GH}^{\text{sp}}=\frac{\Delta\tau}{\kappa}(4\pi^2-2\Lambda L^2),\qquad
	S_{T_0}^{\text{sp}}=-\frac{\Delta\tau}{\kappa}T_0L\sqrt{f(L)}.
\end{align}
Their sum gives
\begin{equation} \label{eq:spatialbulksum}
	S_{tot}^{\text{sp}}
	=-\frac{\Delta t}{\kappa}B\left(T_0L-\sqrt{4\pi^2-\Lambda L^2}\right).
\end{equation}
We then find that the on-shell total action with the DBC brane in thermal AdS$_3$, the pole patch of static dS$_3$ and circular flat space agrees with the spatial channel contribution to the generating functional of the $T\bar{T}$-like deformed CFT on the torus \eqref{eq:spectrumtorusactionssp} with $C=4\pi^2$, i.e. $W_{T\bar{T}\text{-like}}^{\text{sp}}=S^{\text{sp}}_{tot}$. The associated bulk energy \eqref{eq:finitewallenergy} is thus identified with the corresponding Dirichlet thermal energy \eqref{EDsp}
\begin{equation}
	\mathcal E_{bulk}^{\text{sp}}=-\frac{1}{\Delta t}\partial_BS_{tot}^{\text{sp}}	=\frac{1}{\kappa}
	\left(T_0L-\sqrt{4\pi^2-\Lambda L^2}\right)=-\frac{S_{tot}^{\text{sp}}}{B \Delta t},
\end{equation}
consistent with the vanishing of the bulk entropy
\begin{equation}
	\mathcal S_{bulk}^{\text{sp}}=\frac{1}{\Delta t}(1-B\partial_B)S_{tot}^{\text{sp}}=0.
\end{equation}
The set-free amplitudes \eqref{eq:acbcth}-\eqref{eq:acbcsp} can be recovered directly from the bulk on-shell actions with CBC at the brane. For the smooth thermal and spatial fillings, the CBC condition $K=2T_0$ and bulk regularity determine $B$ and $L$, respectively, as
\begin{equation}
		B^{\mathrm{th}}(K)=L^{\mathrm{sp}}(K)=
	\begin{cases}
		\displaystyle \sqrt{\frac{2\pi^2}{\Lambda}
		\left(1-\frac{K}{\sqrt{K^2+4\Lambda}}\right)},
		& \Lambda=\pm1,\\[12pt]
		\displaystyle \frac{2\pi}{K},
		& \Lambda=0.
	\end{cases}
\end{equation}
The remaining cycle length is fixed by the conformal modulus $\beta=B/L$. Substituting these values, together with $T_0=K/2$, into the corresponding bulk on-shell actions \eqref{eq:thermalbulksum} and \eqref{eq:spatialbulksum} reproduces the given CBC amplitudes and effective central charges:
\begin{equation}
	\boxed{S^{\text{th,sp}}_{tot}\big|_{\text{CBC}}=-i\log\mathcal A^{\text{th,sp}}_{\text{CBC}}=W_{T\bar{T}\text{-like}}^{\text{th,sp}}[\gamma,\Phi^{\star}_{th,sp}]} \, .
\end{equation}
The conformal energies and the conformal entropy in
the thermal channel can be identified respectively with the
rescaled quasi-local Brown--York energies and the
Bekenstein--Hawking horizon entropy evaluated with CBC, i.e.
$\mathcal E_{conf}^{\mathrm{sp}}
=L^{\mathrm{sp}}(K)\mathcal E_{bulk}^{\mathrm{sp}}\big|_{\mathrm{CBC}}$,
$\mathcal E_{conf}^{\mathrm{th}}
=\frac{B^{\mathrm{th}}(K)}{\beta}
\mathcal E_{bulk}^{\mathrm{th}}\big|_{\mathrm{CBC}}$
and
$\mathcal S_{conf}^{\mathrm{th}}
=\mathcal S_{\mathrm{hor}}\big|_{\mathrm{CBC}}$.

\section{$T\bar{T}$ entanglement as a Wald entropy on the brane}\label{sec:entanglement}
The function $D(\Phi)$ in the curvature coupling of the brane effective action \eqref{eq:eff} has a direct entropic interpretation: through the Wald formula, it provides a notion of gravitational braneworld entropy at each point on the brane. On the one hand, from the holographic perspective, it controls a common quantum-information
observable: for the $T\bar{T}$-like deformed CFT on the symmetric backgrounds discussed in section
\ref{subsec:boundarycomparison}, it is captured by a replica entropy, which admits an interpretation as entanglement entropy for timelike branes or pseudo-entropy for spacelike branes \cite{Nakata:2020luh,Doi:2022iyj}. On the other hand, on the bulk side of the duality, the same quantity relates to the length of geodesic segments, according to appropriate generalizations of the Ryu-Takayanagi formula.\footnote{Generalizations of the Ryu--Takayanagi
	prescription have been proposed in the contexts of
	glue-on AdS/$T\bar T$ holography
	\cite{Apolo:2023vnm,Apolo:2023ckr}, involving signed
	geodesic lengths, and of holographic timelike
	entanglement entropy
	\cite{Heller:2024whi,Heller:2025kvp,Bernamonti:2026pxo}, involving complex
	extremal surfaces. In the presence of EOW branes of
	arbitrary signature, the holographic description may
	also require a complexification of the bulk and brane
	geometries \cite{Ori:2026lyk}.}
 
In section \ref{subsec:replica-universal}, we first derive the local contribution to the boundary replica
entropy and match it to the length of a bulk geodesic segment. Then, we 
identify the same quantity with the corresponding brane Wald entropy, establishing a
boundary--brane--bulk triality for all the studied $(\Lambda,\eps,k)$ cases.
We collect the explicit results in Table \ref{tab:waldexamples}. Finally, in section \ref{subsec:ds-island}, we formulate an island prescription for pseudo-entropy and test it directly in a dS/CFT braneworld setup, using the undeformed conformal-matter
split of section \ref{subsec:undeformed-matter}.

\subsection{Boundary replica entropy, bulk geodesic lengths and brane Wald entropy}\label{subsec:replica-universal}
We consider the $T\bar{T}$-like deformed CFT on the sphere ($k=1$) or hyperbolic space ($k=-1$), with metric
\begin{equation} \label{eq:greplica1}
	g_{\mu\nu}dx^{\mu}dx^{\nu}=r^2\left[\dd\chi^2+ f_k(\chi)\dd\theta^2\right],
	\qquad \theta\sim\theta+2\pi,
	\qquad
	f_k(\chi)=\begin{cases}(\sin\chi)^2,&k=1,\\ (\sinh\chi)^2,&k=-1.\end{cases}
\end{equation}
The radius and Weyl factor are related by $r=e^{\Phi/2}$. For $\varepsilon=1$, these backgrounds represent a Euclidean continuation of the Lorentzian brane's geometry. The generating functional of the field theory is given in \eqref{eq:symmetricboundaryW}. We take the interval $A$ on the sphere to be the meridian that joins the two poles, i.e. $A: \{\theta=0, \; 0\le \chi \le \pi\}$. On the hyperbolic space, the interval $A$ denotes a half-line extending from the center to the boundary, i.e. $A: \{\theta=0, \; 0\le \chi \le \infty\}$. We can thus construct the replica manifold, consisting of $n$ copies of the background geometry \eqref{eq:greplica1} glued cyclically along the branch cuts $A$. The endpoints of $A$ are the replica branch points. Due to the rotational symmetry around these branch points, the metric on the replica manifold takes the simple form \cite{Donnelly:2018bef,Deng:2023pjs}
\begin{equation}\label{eq:constantcurvaturereplica}
	g_{\mu\nu}^{(n)}dx^{\mu}dx^{\nu}=r^2\left[\dd\chi^2+n^2 f_k(\chi)\dd\theta^2\right],
	\qquad \theta\sim\theta+2\pi.
\end{equation} 
Let
$Z_{T\bar{T}\text{-like}}(g^{(n)})$ be the partition function of the $T\bar{T}$-like deformed CFT on the $n$-fold replica geometry branched
along $A$. We
define the replica entropy
\begin{equation}\label{eq:unifiedreplica}
	\mathcal S_{rep}(A)
	=-\lim\limits_{n\rightarrow 1}\partial_n\log\left[\frac{ Z_{T\bar{T}\text{-like}}(g^{(n)})}{( Z_{T\bar{T}\text{-like}}(g))^n}\right]
	=\lim\limits_{n\rightarrow 1}(1-n\partial_n)\log Z_{T\bar{T}\text{-like}}(g^{(n)}) .
\end{equation}
For $\varepsilon=1$, this quantity may admit a standard holographic interpretation in terms of entanglement entropy $\mathcal S_{rep}(A)=\mathcal{S}_{ent}(A)=-\operatorname{Tr}\rho_A \log \rho_A$, where $\rho_A=\operatorname{Tr}_{\bar{A}}\rho$ is associated to a positive normalized density matrix $\rho=|\psi \rangle \langle \psi |$ and satisfies $\operatorname{Tr}\rho_A^n=Z_{T\bar{T}\text{-like}}(g^{(n)})/( Z_{T\bar{T}\text{-like}}(g))^n$. For $\varepsilon=-1$, the above replica entropy may be identified with a pseudo-entropy $	\mathcal S_{rep}(A)=\mathcal{S}_{pseudo}(A)=-\operatorname{Tr}\tau_A \log \tau_A$, defined in terms of the normalized
transition operator $	\tau_A=\operatorname{Tr}_{\bar A}[
(|\psi\rangle\langle\varphi|)/(\langle\varphi|\psi\rangle)]$, with $\operatorname{Tr}\tau_A^n=Z_{T\bar{T}\text{-like}}(g^{(n)})/( Z_{T\bar{T}\text{-like}}(g))^n$ \cite{Nakata:2020luh}. Its dS/CFT application and
relation to timelike interval continuations were studied in e.g.
\cite{Doi:2022iyj,Chen:2023eic}.

From the isotropy of the stress tensor, i.e. $\langle \mathcal{T}^{\mu}_{\mu}\rangle = 2 \langle \mathcal{T}^{\theta}_{\theta} \rangle$, it follows that
\begin{equation}
	\lim\limits_{n\rightarrow 1}\partial_n \log Z_{T\bar{T}\text{-like}}(g^{(n)})=-\frac{i}{4\pi}\int d^2 x \sqrt{|g|}\langle \mathcal{T}^{\mu}_{\mu}\rangle=\frac{r}{2}\partial_r \log Z_{T\bar{T}\text{-like}}(g).
\end{equation}
Consequently, as in the symmetric replica calculation of
\cite{Donnelly:2018bef,Deng:2023pjs,Apolo:2023ckr}, we have
\begin{equation}\label{eq:replicascaleidentity}
	\mathcal S_{rep}(A)=i\left(1-\frac r2\partial_r\right) W_{T\bar{T}\text{-like}}(g).
\end{equation}
Using \eqref{eq:symmetricboundaryW}, $D'(\Phi)=1/F(\Phi)$, $r\partial_r D(\Phi)=\frac2{F(\Phi)}$, and $r\partial_r F(\Phi)=-\frac{\eps k}{r^2F(\Phi)}$, we obtain the following replica entropy contribution:
\begin{equation}\label{eq:unifiedlocalentropy}
	\mathcal S_{rep,loc}(A)=\eps \sqrt{\eps} \, \frac{c \, N_A}{12} D(\Phi).
\end{equation}
Here $N_A$ is the number of interior branch points, with $N_A=2$ for the sphere ($k=1$) and $N_A=1$ for the hyperbolic disk ($k=-1$). In evaluating the Lorentzian-convention generating functional $W_{T\bar T\text{-like}}$ on the replica geometry, the volume factor is analytically continued as $V_2=-i\eps\sqrt{\eps}\,V_2^E=-2\pi i\eps\sqrt{\eps}\,N_A/k$, where $V_2^E$ denotes the Euclidean (renormalized for $H_2$) reference volume. For $\eps=1$, the factor $-i$ follows from the Wick rotation $t=-i\tau$ of the intrinsic timelike coordinate, whereas for $\eps=-1$ the brane geometry is already Euclidean and no such rotation is required. In the latter case, we choose the analytic-continuation branch that yields the negative imaginary pseudo-entropy convention adopted in \cite{Doi:2022iyj,Chen:2023eic}.
The ``local'' subscript in $	\mathcal S_{rep,loc}(A)$ refers to the contribution fixed by the curvature coupling $D(\Phi)$ with the integration constant chosen in section \ref{subsec:solving}. A general integration constant $D_0$ can contribute an additional $\Phi$-independent, and hence $r$-independent, term to the replica entropy, which may be associated with contributions from the state preparation (or reference filling, from the bulk perspective). We denote this remaining contribution by $\mathcal S_{ref}$, so that $\mathcal S_{rep}=\mathcal S_{rep,loc}+\mathcal S_{ref}$. 

As discussed in section \ref{sec:geometries}, the bulk geometries dual to the $T\bar{T}$-like deformed CFT considered in the replica entropy calculation above are described by the warped ansatz \eqref{eq:warp}, with an EOW brane at $\rho=\bar{\rho}$. Following a generalization of the Ryu-Takayanagi formula, we next compute the lengths of bulk geodesics normal to the brane and anchored at the branch points $\partial A$.
These are given by curves $\Gamma_A$ at fixed coordinates
of the reference metric, which obey\footnote{For $\eps=-1$, we choose the branch of the complex geodesic length that yields a negative imaginary contribution, consistent with the pseudo-entropy convention of \cite{Doi:2022iyj,Chen:2023eic}.}
\begin{equation}\label{eq:normalreplicacurve}
	d \mathcal L|_{\Gamma_A}=\eps\sqrt{\eps} \, d \rho.
\end{equation}
The geodesic length has thus the following contribution
\begin{equation}\label{eq:unifiedbulkentropy}
	\frac{\mathcal L(\Gamma_A)}{4G}=
	\frac{\eps\sqrt{\eps} \, N_A}{4G}\int_0^{\bar\rho}\! d \rho=\mathcal S_{rep,loc}(A).
\end{equation}
Here $N_A$ counts the radial segments associated with the fixed points of the rotational symmetry generated by $\partial_\theta$, which intersect the brane at the two poles of spherical slices ($N_A=2$) or at the center of hyperbolic slices ($N_A=1$). We used \eqref{eq:Dtobarrho-general}, i.e. $D(\Phi)=2\bar{\rho}$, according to the choice of integration constant fixed in sections \ref{subsec:solving} and \ref{sec:geometries}, which are consistent with retaining only the bulk subregion $\bar{\rho}>\rho>0$. A global completion of these geodesic segments may extend beyond the reference slice and involve additional Euclidean or complex portions, which can contribute to the preparation-dependent term $\mathcal S_{ref}$. In dS$_3$/CFT$_2$, the Euclidean bulk hemisphere used to prepare the Lorentzian bulk geometry provides an example of such a real contribution to pseudo-entropy \cite{Doi:2022iyj,Chen:2023eic}.

For timelike branes ($\eps=1$), these curves are spacelike. In particular, for $\Lambda=-1$, they consist of portions of RT
geodesics in a time-symmetric section, subject to endpoint and
homology conditions \cite{Ryu:2006bv}.\footnote{In general Lorentzian states
	the appropriate prescription is extremal rather than simply minimal
	\cite{Hubeny:2007xt}. The gravitational replica construction explains
	the corresponding extremality condition \cite{Lewkowycz:2013nqa}.} 
For spacelike branes ($\eps=-1$), these trajectories are timelike and
their continued lengths are imaginary, rather than RT minima on a
spatial slice. In dS/CFT they supply the timelike part of pseudo-entropy \cite{Doi:2022iyj}. More generally, complex extremal surfaces have been
proposed as the bulk duals of timelike entanglement
entropy \cite{Heller:2024whi,Heller:2025kvp}.
In AdS/bCFT, complex pseudo-entropies also arise in
the presence of EOW branes \cite{Hao:2025ocu,Ori:2026lyk},
and their holographic description may require a
complexification of the branes themselves
\cite{Ori:2026lyk}.
In our calculation, the local pseudo-entropy contribution
is instead captured by real timelike geodesic segments
with imaginary continued lengths.

We now reproduce the same result from the brane perspective. The local part of the brane effective action derived in section \ref{subsec:solving} includes the curvature coupling term
\begin{equation}\label{eq:waldlocalaction}
	W_{loc}\supset\frac1{32\pi G}
	\int\!\dd^2x\sqq\,D(\Phi)R_\gamma.
\end{equation}
The resulting two-dimensional Wald entropy contribution
\cite{Wald:1993nt,Iyer:1994ys} at each point $P$ on the brane is
\begin{equation}\label{eq:waldpoint}
	S_{Wald}(P)=\frac{D(\Phi(P))}{8G}.
\end{equation}

\begin{table}[t]
	\centering
	\small
	\renewcommand{\arraystretch}{1.7}
	\setlength{\extrarowheight}{5pt}
	\setlength{\tabcolsep}{8pt}
\makebox[\textwidth][c]{%
	\renewcommand{\arraystretch}{1}
	\begin{tabular}{|c|c|c|c|c|c|c|}
		\cline{2-7}
		\multicolumn{1}{c|}{}
		& \multicolumn{2}{c|}{$\Lambda=-1$}
		& \multicolumn{2}{c|}{$\Lambda=0$}
		& \multicolumn{2}{c|}{$\Lambda=+1$} \\
		\cline{2-7}
		\multicolumn{1}{c|}{}
		& $k=+1$ & $k=-1$
		& $k=+1$ & $k=-1$
		& $k=+1$ & $k=-1$ \\
		\hline
		\rule[-9pt]{0pt}{25pt}\textbf{$\mathcal{S}_{ent}(A)$}
		& $\displaystyle \frac{c}{3}\sinh^{-1}(r)$
		& $\displaystyle \frac{c}{6}\cosh^{-1}(r)$
		& $\displaystyle \frac{c}{3}\,r$
		& ---
		& $\displaystyle \frac{c}{3}\sin^{-1}(r)$
		& --- \\
		\hline
		\rule[-9pt]{0pt}{25pt}\textbf{$\mathcal{S}_{pseudo}(A)$}
		& ---
		& $\displaystyle -\frac{ic}{6}\sin^{-1}(r)$
		& ---
		& $\displaystyle -\frac{ic}{6}\,r$
		& $\displaystyle -\frac{ic}{3}\cosh^{-1}(r)$
		& $\displaystyle -\frac{ic}{6}\sinh^{-1}(r)$ \\
		\hline
	\end{tabular}%
}
	\caption{Replica entropies for the interval $A$ in $T\bar{T}$-like deformed CFT$_2$ on maximally symmetric curved branes of constant curvature radius $r=e^{\Phi/2}$, organized by bulk cosmological constant $\Lambda$ and intrinsic curvature sign $k$.
		The entanglement entropy corresponds to timelike
		branes ($\eps=1$), while the pseudo-entropy
		corresponds to spacelike branes
		($\eps=-1$), excluding possible
		preparation-dependent terms. For the trigonometric
		solutions, the table displays the $\sin\rho$
		warping-factor branches, while the corresponding
		$\cos\rho$ branches are obtained by replacing
		$\sin^{-1} (r)$ with $\cos^{-1} (r)$.}
	\label{tab:waldexamples}
\end{table}
We can thus identify the local part of the field theoretic replica entropy and its corresponding bulk geodesic length contribution, given in \eqref{eq:unifiedbulkentropy}, with the Wald entropy evaluated at the branch points $\partial A$: 
\begin{equation}\label{eq:waldunified}
	\boxed{\mathcal S_{rep,loc}(A)=\frac{\mathcal L(\Gamma_A)}{4G}=\eps\sqrt{\eps} \, S_{Wald}(\partial A)}
\end{equation}
Here we denoted $S_{Wald}(\partial A)\equiv\sum_{P\in\partial A}S_{Wald}(P)$. From the Lorentzian brane perspective (understood with the appropriate analytic continuation of \eqref{eq:greplica1}), the branch points $\partial A$ can be identified with
the bifurcation points of a horizon $H$. For $k=1$, it is the cosmological horizon of a static
dS$_2$ patch, with two bifurcation points, while for
$k=-1$ it is an AdS$_2$ Rindler horizon
\cite{Hawking:2000da,Callebaut:2026hso}. The result \eqref{eq:waldunified} completes a
boundary--brane--bulk triality for entanglement entropy or pseudo-entropy within braneworld holography. Our entropic triality is exact in the cutoff $\bar{\rho}$ (or $r$ or $\Phi$), i.e. it does not require an asymptotic limit. This extends the asymptotic field-theoretic
AdS$_3$/dS$_2$ result of \cite{Hawking:2000da}
to finite cutoff and to the remaining $(\Lambda,\eps,k)$
cases, while providing a holographic interpretation
in terms of $T\bar{T}$-like deformed field theories. The resulting entropies for the various $(\Lambda,\eps,k)$ cases are summarized in Table \ref{tab:waldexamples}. Some of these formulas were already derived in previous literature from a $T\bar{T}$-deformed field-theory perspective and matched with the corresponding bulk calculation:  the timelike AdS$_3$ spherical and hyperbolic results
\cite{Donnelly:2018bef,Deng:2023pjs,Callebaut:2026hso}, the imaginary
part of the spacelike dS$_3$ spherical pseudo-entropy
\cite{Chen:2023eic}, the timelike dS$_3$ spherical result
\cite{Gorbenko:2018oov,Grieninger:2019zts} and the timelike flat spherical result
\cite{Torroba:2022jrk}. To our knowledge, the spacelike (A)dS$_3$/Mink$_3$
hyperbolic results are new.
Our analysis derives all these results within a common
$(\Lambda,\eps,k)$ framework and provides a unified
braneworld interpretation in terms of Wald entropy
through our proposed holographic NBC dictionary
\eqref{eq:holographicsetfree} and effective action
\eqref{eq:eff}.

\subsection{A dS/CFT island application}\label{subsec:ds-island}
We now apply the undeformed conformal-matter split of section
\ref{subsec:undeformed-matter} to an island calculation in a dS$_3$/CFT$_2$ setup.
This construction analytically continues the AdS$_3$/CFT$_2$  calculations of
\cite{Callebaut:2026hso}, which were in turn inspired by the setup of \cite{Suzuki:2022xwv}, using the dS/CFT pseudo-entropy proposal of \cite{Doi:2022iyj}.\footnote{See also \cite{Neuenfeld:2026hen} for a related
island construction connecting large-$c$ bCFTs with deformed boundaries to emergent JT gravity.} In particular, we conjecture an island formula for pseudo-entropy and show that, using our derived NBC dictionary, it correctly calculates the corresponding continued bulk geodesic length from the brane perspective.

\begin{figure}[t]
	\centering
	\includegraphics[width=\textwidth]{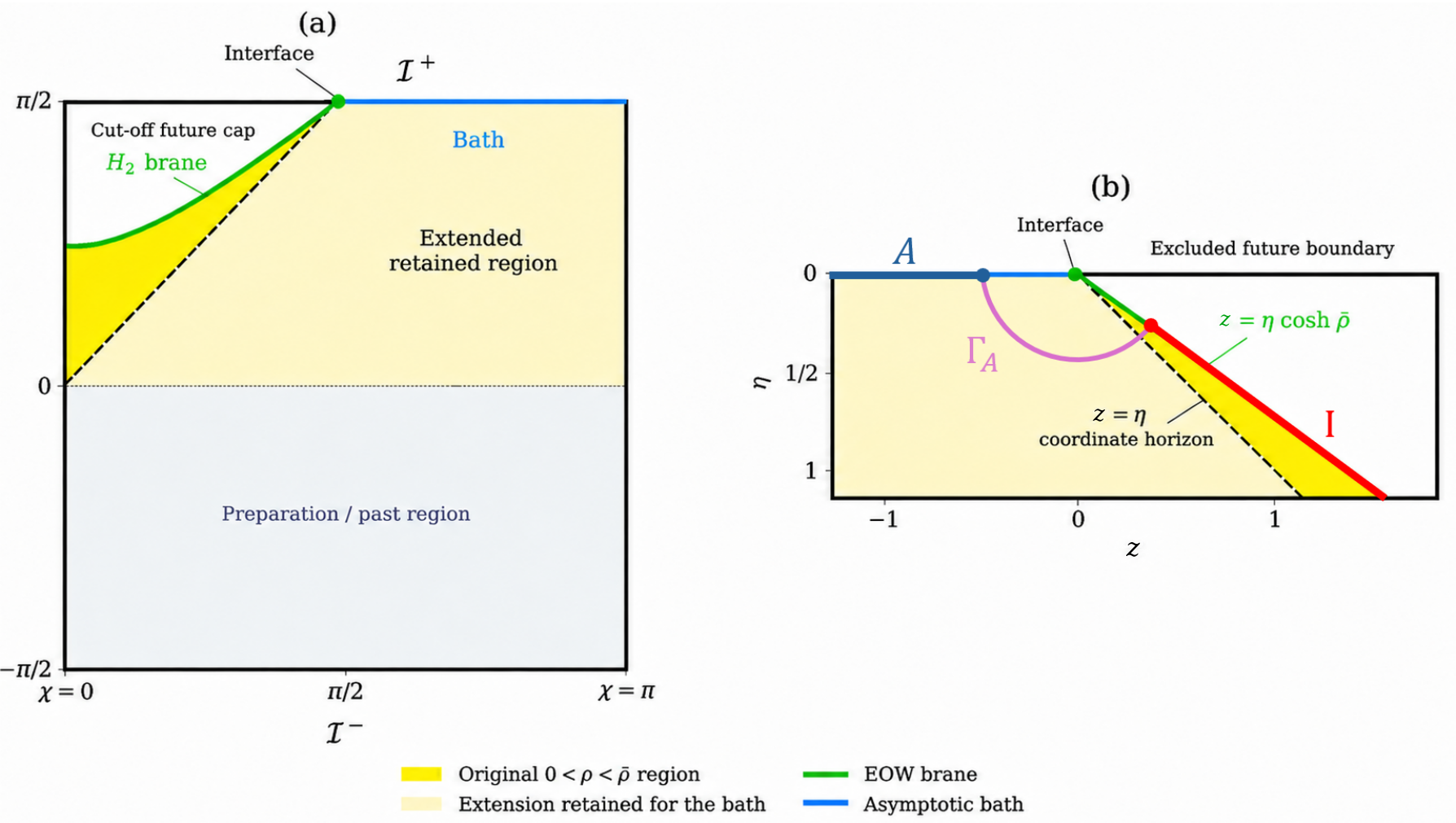}
	\caption{Bulk setup for our dS/CFT island construction.
		(a) Penrose diagram of global dS$_3$: the spacelike $H_2$ brane (green) ends on the
		equator of $\mathcal I^+$ and leaves a hemisphere as the bath. The
		bright yellow region is the original warped patch $0<\rho<\bar\rho$ in \eqref{eq:warp}.
		The pale yellow region extends the retained geometry beyond its
		coordinate horizon (dashed). The lower grey region indicates the
		past preparation region.
		(b) In planar coordinates the brane is at $z=\eta\cosh\bar\rho$.
		The retained region $z\le\eta\cosh\bar\rho$ includes the bath
		$z<0$ at $\mathcal I^+$. The bath subregion $A$ is a half-line with endpoint $\partial A$ at $z=-L$. The bulk curve $\Gamma_A$ connects the endpoint $\partial A$ to the brane, meeting it at an orthogonal angle and selecting the brane subregion $I$.}
	\label{fig:ds-island-bulk-regions}
\end{figure}

Consider the empty dS$_3$ bulk solution ($\Lambda=1$), foliated by flat or $H_2$ slices
\begin{equation}\label{eq:dsislandgeometry}
	\begin{aligned}
		G \, dX^2&=\frac{- d \eta^2+ d z^2+d y^2}{\eta^2}
		=-d \rho^2+(\sinh \rho)^2\frac{d u^2+d y^2}{u^2},
	\end{aligned}
\end{equation}
with $\eta=\frac u{\sinh\rho}$ and $z=u\coth\rho$. We insert a spacelike EOW brane $(\eps=-1)$ at the constant timelike location
\begin{equation}
	\text{EOW}: \qquad \rho=\bar\rho>0,
\end{equation}
and retain the bulk region $\rho<\bar{\rho}$. The dS$_3$ embedding of this spacelike $H_2$ brane ($\eps=-1, k=-1$) and the $0<\rho<\bar{\rho}$ portion of the retained bulk subregion are depicted in figure \ref{fig:ds} (c). The $H_2$ brane reaches future infinity at $z=\eta=0$. We retain $z\le\eta\cosh\bar\rho$, imposing NBC at the brane and DBC on the $z<0$ region at
$\mathcal I^+$, which supplies the bath. In global coordinates, the brane obeys
$\cosh t\cos\chi=\cosh\bar\rho$ and approaches the equator
$\chi=\pi/2$ at $\mathcal I^+$. Thus the retained region contains
the southern hemisphere of $\mathcal I^+$ as a bath. This requires
extending the retained geometry beyond the original $H_2$ warped
coordinate patch \eqref{eq:warp}, as shown in figure \ref{fig:ds-island-bulk-regions}.
As discussed in section \ref{sec:geometries}, the corresponding NBC brane saddle satisfies 
\begin{equation} \label{eq:gbraneisland}
	g=e^{\Phi^{\star}}\gamma=(\sinh\bar{\rho})^2 \gamma, \qquad \gamma \, dx^2 \equiv H_2 \; (k=-1), \qquad T_0=\coth \bar{\rho}.
\end{equation}
For the sake of regularization, we let the effective bath sit a distance $\eta=\delta$ away from the asymptotic boundary, with the regulator $0<\delta\ll1$ much smaller than any other scale. We fix its induced metric to
\begin{equation}
	\begin{aligned}
		g_{bath}d x^2=G \, d X^2\big|_{\eta=\delta}=\frac{d z^2+d y^2}{\delta^2}.
	\end{aligned}
\end{equation}
We take the half-line $z<-L<0$ at $\eta=\delta$ and $y=0$ as the bath subregion $A$, and look for an extremal curve $\Gamma_A$ that connects its endpoint $\partial A$ to the brane orthogonally. The brane and bath cannot be joined by one
real geodesic segment. The bulk geodesic normal to the $H_2$ slices satisfies
$z^2-\eta^2=u^2$. The regulated bath endpoint
$(z,\eta)=(-L,\delta)$ has
\begin{equation}\label{eq:dsislandbulkendpoint}
	\rho_{bath}=-\cosh^{-1}(L/\delta)-i\pi.
\end{equation}
The continued geodesic length is thus
\begin{equation}\label{eq:dsislandbulkmatch}
	\frac{\mathcal L(\Gamma_A)}{4G}
	=\frac{\eps\sqrt{\eps} \, }{4G}\int_{\rho_{bath}}^{\bar\rho}\!d\rho=\frac{\pi c}{6}-\frac{ic}{6}
\bar\rho-\frac{ic}{6}\log\left(\frac{2L}{\delta}\right),
\end{equation}
where we used the UV bath limit $\delta \rightarrow 0$ in $\cosh^{-1}(L/\delta)=\log(2L/\delta)+\mathcal{O}(\delta^2/L^2)$. The geodesic probes a complex continuation of
the bulk geometry, in the spirit of the complex
extremal-surface prescriptions discussed in \cite{Heller:2024whi,Ori:2026lyk,Li:2026adq}. In the present configuration, however, its anchoring
point on the EOW brane remains real.

We now want to reproduce this bulk result from the brane perspective, using the holographic dictionary that we have developed. The bulk subregion $0<\rho< \bar{\rho}$, bounded by the EOW brane with NBC, is dual to the $(\Lambda=1, \eps=-1, k=-1)$ $T\bar{T}$-like deformed CFT$_2$ set free, with effective action $W[\gamma,\Phi]$. We recognize the $\bar{\rho}$-dependent piece in \eqref{eq:dsislandbulkmatch} as its local pseudo-entropy contribution $\mathcal{S}_{pseudo,loc}=-\frac{ic}{6}\bar{\rho}=-\frac{ic}{6}\sinh^{-1}(r)$ computed in section \ref{subsec:replica-universal}. We adopt the matter gravity split interpretation developed in section
\ref{subsec:undeformed-matter}, i.e.
\begin{equation}
	W[\gamma,\Phi]=W_{CFT}[\gamma]+\bar{S}[\gamma,\Phi],
\end{equation}
according to which we have a CFT$_2$ on the reference $H_2$ geometry ($k=-1$)
\begin{equation}
	\gamma \, dx^2=\frac{d\xi^2+dy^2}{\xi^2},
\end{equation}
where we introduced the new coordinate $u=-\xi$, coupled to the effective dilaton braneworld gravity with action
\begin{equation} \label{eq:Sbarisland}
	\bar{S}[\gamma,\Phi]=\frac{c}{48\pi}\int d^2x \sqrt{\gamma} \, \bar{D}(\Phi)R_{\gamma}+\dots, \qquad \bar{D}(\Phi)=2\sinh^{-1}(e^{\Phi/2})-2\log2.
\end{equation}
As shown in sections \ref{subsec:boundarysaddles} and \ref{sec:geometries}, this theory admits the NBC saddle \eqref{eq:gbraneisland}, i.e. $\gamma^{\star}dx^2=\gamma dx^2\equiv H_2$ and $\Phi^{\star}=2\log(\sinh(\bar{\rho}))$. Since the brane is joined to the fixed bath at $\eta=\delta$, this theory is effectively coupled to a CFT$_2$ on the non-gravitating region $g_{bath}=\frac{d\xi^2+dy^2}{\delta^2}$, with $z=-\xi$. In other words, we have a CFT$_2$ extending on the background geometry\footnote{The following identification of the brane and bath geometries at $\xi=-\delta$ defines an effective conformal gluing prescription.} 
\begin{equation} \label{eq:Phihat}
	e^{2\hat{\Phi}(x)}(d\xi^2+dy^2), \qquad \hat{\Phi}(x)=\begin{cases}
		&-\log(\delta), \qquad \xi>-\delta,
		\\
		&-\log(-\xi),\qquad \xi<-\delta,
	\end{cases}
\end{equation}
which is frozen for $\xi>-\delta$ and dynamical for $\xi<-\delta$, with the dynamics sourced by coupling the CFT$_2$ to the gravitational action \eqref{eq:Sbarisland}. This effective description requires imposing transparent boundary
conditions on the CFT$_2$ at the brane--bath
interface.

\begin{figure}[t]
	\centering
	\includegraphics[width=0.86\textwidth]{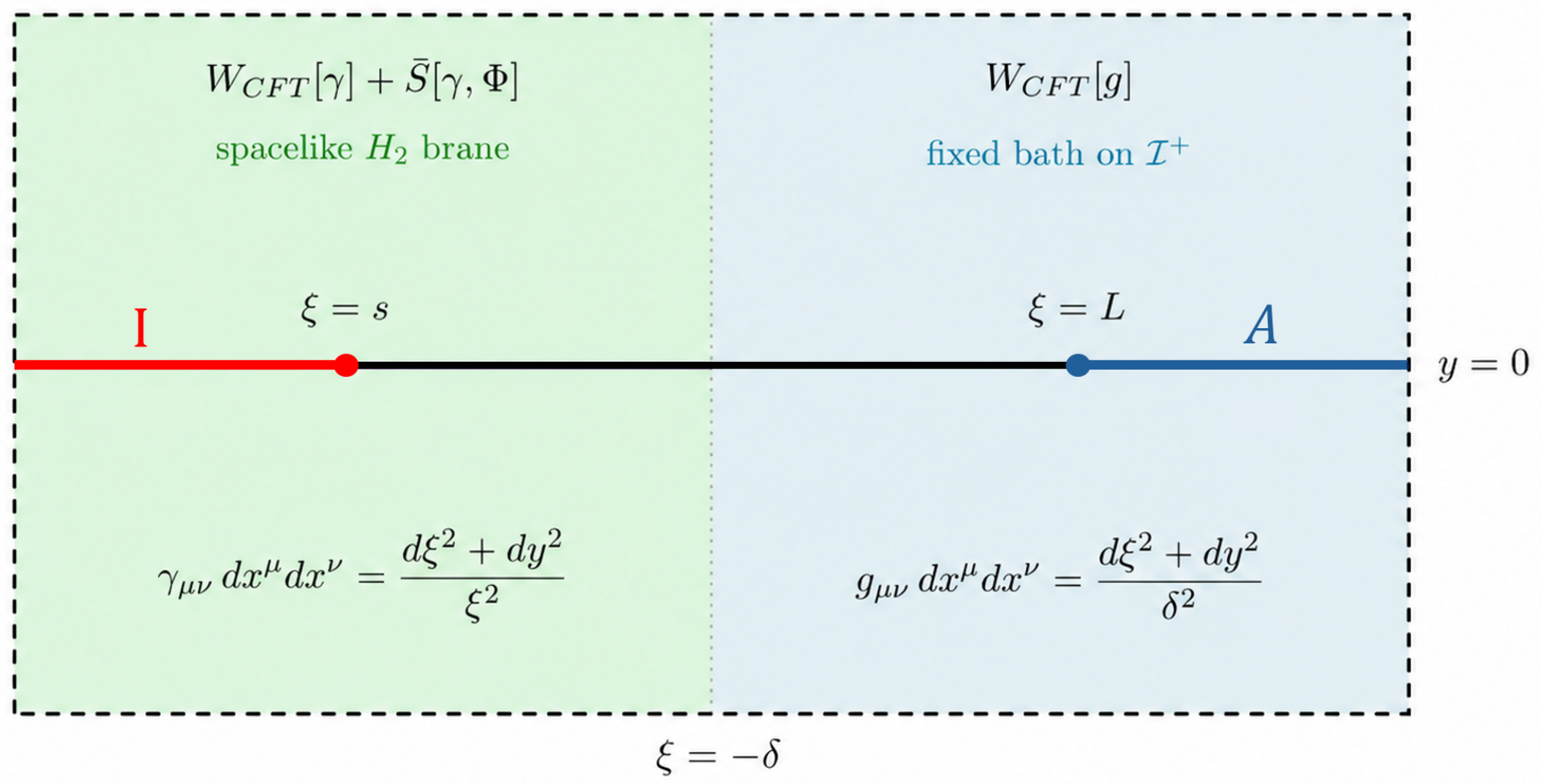}
	\caption{Brane description for our dS/CFT island setup. Undeformed
		conformal matter is coupled to the dilaton gravity sector $\bar S[\gamma,\Phi]$
		on the dynamical spacelike brane (green), with $H_2$ reference metric saddle, and extends over the bath region (blue) with a fixed flat metric. On the $y=0$ slice, the island candidate is
		$I=\{\xi<s<-\delta\}$ (red) and the bath subregion is $A=\{\xi>L>0\}$ (dark blue). An island
		extremum is found at $s^\star=-L$. }
	\label{fig:dS-CFT-island}
\end{figure}

Within this effective brane description, we show that the bulk geodesic length \eqref{eq:dsislandbulkmatch} is reproduced by an application of the following island rule for pseudo-entropy:\footnote{The analytic continuation of the ordinary island rule for entanglement entropy would suggest that, among the extremal candidates (including the no-island configuration), one should select the one with the maximal imaginary part of the generalized pseudo-entropy $\mathcal{S}_{pseudo}^{gen}(A \, \cup \, I)$. In analogy with the standard AdS/bCFT constructions \cite{Takayanagi:2011zk,Fujita:2011fp}, in the present half-line setup we only consider the non-vanishing island case, since the bulk homology constraint requires the extremal curve to end on the EOW brane.}
\begin{equation}\label{eq:dsislandpseudorule}
	\mathcal S_{pseudo}(A)
	= \underset{\partial I}{\operatorname{ext}}\;\mathcal{S}_{pseudo}^{gen}(A\cup I)= \underset{\partial I}{\operatorname{ext}} \; \big[
	\mathcal{S}^{mat}_{pseudo}(A\cup I)+\mathcal{S}_{grav}(\partial I)
	\big].
\end{equation}
The
structure follows the ordinary island prescription for entanglement entropy, e.g.
\cite{Almheiri:2019hni,Almheiri:2019qdq,Penington:2019kki}
and its AdS/CFT braneworld implementation \cite{Callebaut:2026hso}. Related subtleties concerning the island prescription
and complex extremal surfaces have been investigated
for dS$_2$ braneworlds in AdS$_3$
\cite{Hao:2024nhd,Ori:2026lyk}.
The matter term $\mathcal{S}^{mat}_{pseudo}$ in \eqref{eq:dsislandpseudorule} is the pseudo-entropy, defined by transition-operator
replicas \cite{Nakata:2020luh,Doi:2022iyj}, corresponding to the given matter sector. The gravitational term $\mathcal{S}_{grav}$ is sourced by the Wald entropy associated to the gravity sector. In our setup, the bath subregion $A$ is given by the half-line 
\begin{equation}
	A: \qquad \xi>L>0, \qquad y=0.
\end{equation}
We consider the
candidate island
\begin{equation}
	I: \qquad \xi<s<-\delta, \qquad y=0,
\end{equation}
i.e. a half-line extending over the gravitating brane region. Our brane--island setup is shown in figure \ref{fig:dS-CFT-island}. For the matter part, we insert the vacuum formula of \cite{Doi:2022iyj} for the entropy of the putative holographic CFT$_2$ dual to dS$_3$, on the conformally flat geometry \eqref{eq:Phihat}:
\begin{equation}\label{eq:smatisland}
	\mathcal{S}_{pseudo}^{mat}(A\cup I)
	=-\frac{ic}{3}
	\log\left(
	\frac{L-s}{
		\sqrt{e^{-\hat{\Phi}(L)}e^{-\hat{\Phi}(s)}}}
	\right)
	+\frac{\pi c}{6}
	=-\frac{ic}{3}
	\log\left(
	\frac{L-s}{\sqrt{\delta(-s)}}
	\right)
	+\frac{\pi c}{6}.
\end{equation}
The underlying vacuum pseudo-entropy formula follows from the standard AdS$_3$/CFT$_2$ interval entanglement entropy by the analytic continuation $c\rightarrow-ic$ and $\delta\rightarrow-i\delta$, with the appropriate choice of logarithmic branch.
Moreover, in \eqref{eq:smatisland} we used the purity of the vacuum state to compute the entropy from the complement interval $\overline{A \cup I}$, and we took account of the usual contributions from the Weyl factors $\hat{\Phi}$ evaluated at the end-points \cite{Calabrese:2004eu}.
For the gravitational term in $\mathcal{S}_{pseudo}^{gen}(A\cup I)$, we use the Wald formula
\begin{equation}
	\mathcal{S}_{grav}(\partial I)=\eps \sqrt{\eps} \, S_{Wald}(\partial I)=\eps \sqrt{\eps}\, \frac{\bar{D}(\Phi^{\star}(s))}{8G}=-\frac{ic}{6}(\bar{\rho}-\log 2).
\end{equation}
Note that here we inserted the curvature coupling $\bar{D}(\Phi)$ from the gravitational sector $\bar{S}[\gamma,\Phi]$ corresponding to the undeformed CFT split, rather than the curvature coupling $D(\Phi)$ of the full brane theory $W[\gamma,\Phi]$. This is consistent with the chosen matter--gravity split. Extremizing $\mathcal{S}_{pseudo}^{gen}(A\cup I)$ over the location of the island boundary, we find
\begin{equation}\label{eq:dsislandgeneralized}
	\partial_s \left[-\frac{ic}{3}\log\frac{L-s}{\sqrt{\delta(-s)}}
	-\frac{ic}{6}(\bar\rho-\log2)+\frac{\pi c}{6}\right]=0 \;\; \implies \;\; s^{\star}=-L,
\end{equation}
hence
\begin{equation}
	\boxed{\mathcal{S}_{pseudo}(A)	=\underset{\partial I}{\operatorname{ext}} \; \mathcal{S}_{pseudo}^{gen}(A\cup I)=	\frac{\mathcal L(\Gamma_A)}{4G}}
\end{equation}
We thus found that, within our derived effective braneworld dictionary, the bulk geodesic length \eqref{eq:dsislandbulkmatch} is reproduced by the island formula. The match is exact in the brane position $\bar{\rho}$ (while requiring the bath UV limit $\delta \rightarrow 0$). From a fully field-theoretic perspective, our bulk geometry may be thought of as dual to a bCFT$_2$ on the half-plane with non-vanishing boundary entropy, or equivalently as a $T\bar{T}$(--like) deformed CFT on $H_2$ (dual to the $0<\rho<\bar{\rho}$ bulk subregion and contributing to the $-\frac{i c}{6}\bar{\rho}$ term in the entropy) coupled to a bCFT$_2$ on the half-plane with vanishing boundary entropy (dual to the remaining retained bulk region and with entropy contribution $-\frac{i c}{6}\log (2L/\delta)$).

\section{Discussion and outlook}

In this paper, we have formulated a common holographic
interpretation of semiclassical 3D bulk gravity with arbitrary
cosmological constant $\Lambda$ and dynamical boundaries
(timelike or spacelike EOW branes with NBC or CBC)
in terms of setting a $T\bar{T}$-like deformed CFT free.
Nonetheless, many of our results can also be seen as purely gravitational
and do not necessarily rely on a holographic interpretation.
In particular, we have demonstrated how the set-free
prescription reproduces the semiclassical gravitational amplitudes
for various classes of umbilic and non-umbilic branes, even
without invoking a specific holographic dictionary for
the underlying Dirichlet theories.

We have derived effective actions for the brane theory
from both the boundary perspective, by solving the
$T\bar{T}$-like trace flow, and the bulk perspective,
by evaluating the gravitational action up to a
fluctuating cutoff.
We have explained how the brane theory can be interpreted
in terms of (deformed) conformal matter coupled to dilaton
gravity, with various complementary choices of matter/gravity
split. We have argued that the origin of the gravitational sector
is related to the asymptotic Weyl response of the
undeformed seed theory and investigated the emergence
of Liouville and JT-like descriptions, both asymptotically
and in a small-fluctuation expansion at finite cutoff.

Finally, we have presented two applications of our
holographic proposal.
The first concerns CBC thermodynamics.
Our derivations provide a direct interpretation of the
effective central charge and the emergent CFT-like
thermodynamics in terms of setting a $T\bar{T}$-deformed
CFT free, or, more speculatively, of coupling
undeformed conformal matter to dilaton gravity.
The second application concerns holographic quantum
information in braneworlds (NBC).
We have shown how, for particular entangling regions
on curved umbilic branes, the Wald entropy derived from
our effective actions provides the brane counterpart to $T\bar{T}$-like deformed
entanglement (or more generally replica) entropies
and the corresponding lengths of bulk geodesic segments,
completing a boundary--brane--bulk entropic triality.
In particular, for spacelike branes, the local replica
entropy is interpreted as pseudo-entropy, corresponding to
imaginary lengths of bulk geodesic segments.
Building on this interpretation, we have proposed an
island prescription for pseudo-entropy and tested it
in a dS/CFT braneworld setup using our holographic
NBC proposal.

\paragraph{Holographic dictionaries.}
While our holographic interpretation in terms of a CFT
seed relies on the dictionaries proposed in the literature
for the underlying Dirichlet theories, much of our
construction does not require the undeformed seed
theory to be conformal.
Rather, the essential ingredient is that the boundary
theory is governed by a generalized $T\bar{T}$-like
trace flow.
Conversely, the structure of this flow and the resulting
effective action may themselves teach us something about
the underlying holographic dictionaries and, in particular,
their seed theories. It would be interesting, for instance, to understand
how the JT-type asymptotic Weyl response found for
$\Lambda=0$ relates to proposals for flat-space
holography, including its Carrollian
\cite{Bagchi:2012xr,Duval:2014uva,Hartong:2015usd,
	Bagchi:2022emh,Donnay:2022aba,Bagchi:2025vri,
	Nguyen:2025zhg,Ruzziconi:2026bix,Isen:2026xoc,Freidel:2021fxf,Bagchi:2021gai,Campoleoni:2022wmf,
	Delfante:2026ads,Delfante:2026qxe}
and celestial formulations
\cite{deBoer:2003vf,Pasterski:2016qvg,Pasterski:2017kqt,
	Kapec:2016jld,Puhm:2019zbl,Donnay:2020guq,
	Pasterski:2021raf,Donnay:2023mrd,Geiller:2024bgf,
	Melton:2024akx,Sleight:2023ojm,Malherbe:2025qex},
as well as related approaches
\cite{Afshar:2019axx,Geiller:2021vpg,Afshar:2021qvi,
	Kar:2022vqy,Bhattacharjee:2022pcb,Adami:2026ijw,Melton:2026dbf,Neuenfeld:2025wnl}. Another possible route to a flat-space holographic
dictionary, which we have not explored in this work,
involves joining two deformation trajectories, in analogy
with the $T\bar{T}+\Lambda$ construction of dS/dS holography
\cite{Gorbenko:2018oov,Lewkowycz:2019xse,Torroba:2022jrk}.
For timelike branes with $k=1$, one may start from
the CFT$_2$ dual to AdS$_3$ and evolve it along the
$(\Lambda,\varepsilon)=(-1,1)$ flow up to the
shrinking-radius limit, before switching to the
$(\Lambda,\varepsilon)=(0,1)$ flow.
Similarly, for spacelike branes with $k=-1$,
one may envisage starting from the CFT$_2$ dual
to dS$_3$, evolving along the
$(\Lambda,\varepsilon)=(1,-1)$ flow and subsequently
switching to the $(\Lambda,\varepsilon)=(0,-1)$ flow.
In both cases, the corresponding bulk warp factors
$\sinh\rho$ and $\rho$ agree to leading order in the
shrinking-radius limit, suggesting the matching condition
\begin{equation}
	k=\varepsilon:\qquad
	\lim_{\Phi\to-\infty}
	Z^{(\Lambda=-\varepsilon)}_{T\bar{T}\text{-like}}
	(\gamma,\Phi)
	=
	\lim_{\Phi\to-\infty}
	Z^{(\Lambda=0)}_{T\bar{T}\text{-like}}
	(\gamma,\Phi).
\end{equation}
This matching is consistent with the derived semiclassical
generating functionals on maximally symmetric backgrounds.
The relation between these alternative holographic
dictionaries and those starting directly from an
asymptotic Carrollian seed theory remains an open question. Our results for spacelike branes in (A)dS$_3$
may also shed light on Cauchy slice holography
\cite{WallAraujo-Regado:2022gvw,Araujo-Regado:2022jpj,Araujo-Regado:2025elv}. Note that the various matter/gravity splits
discussed in section \ref{subsec:matter-gravity}
were developed most explicitly for $\varepsilon\Lambda=-1$,
while their detailed formulation and holographic
interpretation for the remaining cases deserve
further investigation.

\paragraph{Undeformed matter coupled to gravity.}
A particularly suggestive observation is the possibility
of reformulating the effective boundary theory in terms
of undeformed conformal matter coupled to gravity.
This choice of matter/gravity split proved useful both
for the interpretation of the emergent CFT-like CBC
thermodynamics and for the application of the island rule.
It also suggests a connection to the gravitational
formulations of $T\bar{T}$ deformations in terms of
undeformed matter coupled to dynamical gravity
\cite{Dubovsky:2017cnj,Cardy:2018sdv,Dubovsky:2018bmo,
	Callebaut:2019omt,Tolley:2019nmm,Torroba:2022jrk}
and related holographic interpretations
\cite{Guica:2019nzm,Caputa:2020lpa,Ondo:2022zgf,Hirano:2025cjg}.
We would like to explore this connection in more detail, understanding for example the extent to which
the effective conformal description of CBC extends
beyond the thermodynamic observables considered here.

\paragraph{Inhomogeneous branes and the effective action.}
In our analysis of CBC thermodynamics, we restricted
ourselves to constant-Weyl-factor saddles, corresponding
to branes at constant radial cutoff.
A natural extension is to allow for a fluctuating radial
cutoff in these thermal bulk geometries and investigate
whether our effective boundary description can reproduce
the inhomogeneous CBC saddles found in
\cite{Hamdan:2026olq}.
This could also provide a test of our holographic
framework in light of the limitations of the CBC
proposal of \cite{Allameh:2025gsa} discussed there.
Allowing for a position-dependent extrinsic curvature
trace $K(x)$ would constitute a further generalization. Even for fluctuations around umbilic branes, the
matching between the derivative terms in the bulk
and boundary derivations of the effective action
remains incomplete.
A better understanding of the derivative and non-local
sectors is desirable.
In this context, our analysis has revealed several
distinct expansions of the brane effective theory:
the semiclassical expansion in $G$ (or $1/c$),
the perturbative deformation expansion, the
small-fluctuation expansion in $\tilde\phi$ or $\sigma$,
the derivative expansion and the asymptotic expansion
in $\epsilon$.
It is important to distinguish these expansions,
as they probe different physical regimes of the
bulk and brane theories.
In particular, neither small nor slowly varying
fluctuations necessarily require an asymptotic cutoff.

\paragraph{Other dimensions and beyond the semiclassical limit.}
A natural direction is to extend the present analysis
to higher dimensions, building on the holographic
descriptions of finite-cutoff gravity in terms of
$T^2$ and $T^2+\Lambda$ deformations \cite{Taylor:2018xcy,Hartman:2018tkw,Shyam:2018sro,Caputa:2019pam,Banerjee:2019ewu,Belin:2020oib,WallAraujo-Regado:2022gvw,Silverstein:2024xnr,Araujo-Regado:2025elv,Blacker:2026jqa}.
In our previous work \cite{Callebaut:2025thw},
we already formulated the holographic proposal for
AdS gravity with NBC in arbitrary dimensions in terms
of setting a $T^2$-deformed CFT free.
Of particular relevance is the recent higher-dimensional
holographic proposal for AdS gravity with CBC
\cite{Allameh:2026qyl}, which involves a higher-dimensional
analogue of Liouville theory in even boundary dimensions.
We would like to develop a common framework for both
NBC and CBC in higher dimensions, allowing for arbitrary
bulk cosmological constant and brane signature, as we
have done here in three dimensions. It would equally be interesting to explore a
lower-dimensional analogue of our construction,
following recent developments in finite-cutoff
dilaton gravity and its holographic description
in terms of deformations of Schwarzian quantum
mechanics and SYK-type models
\cite{Engelsoy:2016xyb,Maldacena:2016upp,
	Callebaut:2018nlq,Gross:2019ach,Gross:2019uxi,
	Afshar:2019axx,Iliesiu:2020zld,Afshar:2021qvi,
	Narovlansky:2023lfz,Blommaert:2024ymv,
	Blommaert:2025avl,Griguolo:2025kpi,
	Aguilar-Gutierrez:2026ogo,Marini:2026zjk,
	Griguolo:2026eoi,Griguolo:2026ohu}.
Going beyond the semiclassical approximation employed
throughout this paper is a further challenge.
Building on the relation between
quantum $T^2$ flows and the Wheeler--DeWitt equation
\cite{Freidel:2008sh,Belin:2020oib,WallAraujo-Regado:2022gvw,
	Araujo-Regado:2022jpj,Blacker:2024rje,Araujo-Regado:2025elv},
one could investigate the set-free
prescription at the level of the full gravitational
path integral, rather than its semiclassical saddles.

\paragraph{Other bulk regions and boundary conditions.}
Further regimes of interest include the stretched horizon limit in
dS$_3$ \cite{Anninos:2025zgr}, as well as dynamical
boundaries probing cosmological and
BTZ black hole interiors. The NBC considered in this paper correspond
to a particular choice in which the momentum conjugate
to the induced brane metric is set to zero.
Our set-free prescription could be extended to more general Neumann boundary conditions
with prescribed non-vanishing conjugate momentum,
using the appropriate boundary term \cite{Krishnan:2016mcj}.
In particular, it would be worth exploring whether interesting NBC thermodynamics arise in this more general microcanonical ensemble.
Other boundary conditions deserving investigation in this context include the mixed boundary conditions relevant for the holographic $T\bar{T}$ proposal of \cite{Guica:2019nzm}.

\paragraph{Islands, entanglement dynamics and emergent gravity.}
It would be interesting to extend our holographic entanglement considerations to CBC \cite{Caceres:2026yvs} and our island calculations
to other braneworld setups \cite{Chen:2020tes,Dong:2020uxp,Fumagalli:2024msi,Hao:2024nhd,Ori:2026lyk},
as well as to black hole geometries, for instance an
AdS$_2$ brane in a BTZ spacetime.
In the latter case, one would want to reproduce the
phase transition in the time evolution of the
entanglement entropy from a dominant no-island saddle
to a dominant island saddle, thereby connecting our
framework more directly to the black hole information
paradox \cite{Chen:2020uac,Chen:2020hmv,Verheijden:2021yrb,Rozali:2019day}.
Our effective description of the brane gravity sector
may also provide a useful perspective on the relation
between island formation and the graviton mass
\cite{Geng:2020qvw,Geng:2023zhq,Geng:2025byh,Geng:2026sux}. More generally, we would like to investigate the
connection between entanglement dynamics and emergent
gravity from the braneworld perspective \cite{Jacobson:1995ab,Savonije:2001nd,VanRaamsdonk:2010pw,Verlinde:2010hp,Casini:2011kv,Faulkner:2013ica,Jacobson:2015hqa,Fujiki:2025rtx}.
A compelling question is to what extent the Liouville
and JT-like dynamics of entanglement entropy and
modular Hamiltonians of
(b)CFT$_2$ intervals are connected to the gravitational
equations of motion on the brane in holographic
braneworld theories, and how this relates to kinematic space
\cite{Czech:2015qta,deBoer:2015kda,Asplund:2016koz,Karch:2017fuh,
	Callebaut:2018xfu,Callebaut:2018nlq,Neuenfeld:2026hen}.

\section*{Acknowledgments}
We thank Youssef Darwish, Hao Geng, Victor Godet,
Blanca Hergueta, Roman Lange, Sébastien Malherbe,
Chawakorn Maneerat, Walker Melton, Fabio Ori, Christopher Tellinger and Ayngaran Thavanesan
for useful discussions and correspondence. The research of MS is funded by the Deutsche Forschungsgemeinschaft (DFG, German Research Foundation) -- Projektnummer 277101999 -- TRR 183.
ChatGPT (OpenAI) was used to assist with revising the manuscript, checking algebraic calculations, identifying relevant literature, and preparing the figures. The scientific direction and decisions concerning the content remained with the authors, who are responsible for the calculations and statements presented here.

\appendix

\section{Derivative terms and non-local contributions}\label{app:derivative}
This appendix provides further details on the analysis
of the trace flow at higher derivative orders
in section~\ref{subsec:solving}. In the first part, we consider the trace flow at two
derivatives and derive the explicit non-local
contribution \eqref{eq:nonlocal-main}.
In the second part, we evaluate the four-derivative
contribution to the quadratic stress-tensor operator
generated by the local two-derivative stress tensor
and discuss the corresponding contribution to the
effective action.
For $\eps\Lambda=-1$, this calculation yields
the leading asymptotic local four-derivative contribution
\eqref{eq:fourderivative}, at order $O(\epsilon^2)$.
For $\Lambda=0$, $k=\eps$, it instead provides the
power-counting estimate \eqref{eq:fourderivativeflatasym}:
at fixed finite $\sigma$, contributions at arbitrarily high derivative orders can enter at the same asymptotic
order $O(\epsilon^{-1})$.

\subsection{An explicit non-local contribution} \label{app:nonlocal}
Consider the following non-local contribution to the total functional $W=W_{loc}+W_{nonloc}$
\begin{equation}\label{eq:nonlocal}
 W_{nonloc}\supset \int\!\dd^2x\sqq\,G(\Phi)(\nabla\Phi)^2\Box^{-1}R_\gamma.
\end{equation}
It can be written in a localized form by introducing two auxiliary fields $\psi$ and $N$
\begin{equation}\label{eq:localizednonlocal}
 W_{nonloc}\supset \int\!\dd^2x\sqq\left[
 G(\Phi)(\nabla\Phi)^2\psi-\nabla_\mu N\nabla^\mu\psi-NR_\gamma\right].
\end{equation}
The $N$ and $\psi$ equations of motion impose respectively $\Box\psi=R_\gamma$ and $\Box N=-G(\Phi)(\nabla\Phi)^2$. Direct metric variation yields
\begin{align}\label{eq:nonlocalstress}
 \frac1{\sqq}\frac{\delta W_{nonloc}}{\delta\gamma^{\mu\nu}}\supset{}&
 G(\Phi)\psi\nabla_\mu\Phi\nabla_\nu\Phi
 -\tfrac12(\nabla_\mu N\nabla_\nu\psi+\nabla_\nu N\nabla_\mu\psi)\nonumber\\
 &-\tfrac12\gamma_{\mu\nu}\big(G(\Phi)(\nabla\Phi)^2\psi-\nabla_\alpha N\nabla^\alpha\psi\big)
 -\gamma_{\mu\nu}\Box N+\nabla_\mu\nabla_\nu N.
\end{align}
Its trace is $-\Box N=G(\Phi)(\nabla\Phi)^2$. Including this non-local contribution, the two-derivative trace becomes
\begin{equation}\label{eq:nonlocalmatching}
 F(\Phi)\left[\Box D(\Phi)+\frac{48\pi}{c}G(\Phi)(\nabla\Phi)^2\right]
 =\Box\Phi+\text{higher derivatives}.
\end{equation}
Since $D$ depends on spacetime through $\Phi$, the chain rule gives
\begin{equation}
\Box D(\Phi)
=\nabla_\mu\!\left(D'(\Phi)\nabla^\mu\Phi\right)
=D'(\Phi)\Box\Phi+D''(\Phi)(\nabla\Phi)^2.
\end{equation}
Thus \eqref{eq:nonlocalmatching} reads
\begin{equation}
F(\Phi)D'(\Phi)\Box\Phi
+F(\Phi)\left[D''(\Phi)+\frac{48\pi}{c}G(\Phi)\right]
(\nabla\Phi)^2=\Box\Phi+\text{higher derivatives}.
\end{equation}
Matching the coefficients of $\Box\Phi$ and $(\nabla\Phi)^2$ gives respectively
\begin{equation}\label{eq:Dderivatives}
 D'(\Phi)=\frac1{F(\Phi)},\qquad
 G(\Phi)=-\frac c{48\pi}D''(\Phi)
 =-\frac{c\eps k}{96\pi}\frac{e^{-\Phi}}{F(\Phi)^3}.
\end{equation}
This calculation applies to either sign of $F(\Phi)$,
provided $F(\Phi)\ne0$, and identifies a non-local
contribution that compensates the
$D''(\Phi)(\nabla\Phi)^2$ term in the two-derivative
trace flow. The full non-local sector remains
undetermined.

\subsection{The local four-derivative contribution}
Inserting the local stress
tensor \eqref{eq:localstress} in the quadratic operator $\mathcal{O}_{T\bar{T}}=T_{\mu\nu}T_{\alpha\beta}\gamma^{\mu\alpha}\gamma^{\nu\beta}-(T_{\mu\nu}\gamma^{\mu\nu})^2$, we denote its four-derivative contribution as 
\begin{align}\label{eq:operatorfourgeneral}
\vev{\cO_{T\bar T}}\big|_{(4),loc}
=\left(\frac c{12}\right)^2\Big[
&(D'(\Phi))^2\Big(
\nabla_\mu\nabla_\nu\Phi\nabla^\mu\nabla^\nu\Phi
-(\Box\Phi)^2\Big)\nonumber\\
&+D'(\Phi)\big(2D''(\Phi)-E(\Phi)\big)
\nabla^\mu\Phi\nabla^\nu\Phi\nabla_\mu\nabla_\nu\Phi\nonumber\\
&+D'(\Phi)\left(\frac{E(\Phi)}2-2D''(\Phi)\right)
(\nabla\Phi)^2\Box\Phi\nonumber\\
&+\left(\frac{E(\Phi)^2}{8}
-\frac{E(\Phi)D''(\Phi)}2\right)(\nabla\Phi)^4\Big].
\end{align}
To derive the corresponding four-derivative contribution $W_{loc}^{(4)}$ to the local part of the effective action $W_{loc}$, we treat the deformation parameter $t$ as an
auxiliary independent coupling, while holding the other quantities fixed and assuming $W_{loc}^{(4)}$ to vanish at $t=0$.\footnote{For $\eps\Lambda=-1$, the leading asymptotic
	contribution to \eqref{eq:operatorfourgeneral} is
	independent of $t$, justifying this integration at
	leading order in the asymptotic expansion.
	For $\Lambda=0$, $k=\eps$, restoring the leading
	coupling dependence of $D'$ and $E$ through the shift
	$\Phi\to\Phi-\log[-ct/(3\eps)]$ instead produces
	an overall factor $\log|t/t_{\rm ref}|$.
	Choosing a finite reference coupling with
	$ct_{\rm ref}$ fixed, this factor affects neither
	the local functional form nor the asymptotic or
	semiclassical power counting. In this case, the
	fixed-source integration is therefore used only
	as a power-counting estimate.} Combining the scale Ward identity $4\pi t\partial_t W=\int d^2x \sqrt{|\gamma|}\langle T_{\mu\nu}\gamma^{\mu\nu}\rangle$, following from the stress-tensor definition and the dimensionality of the deformation coupling, together with the $T\bar{T}$-like trace flow equation \eqref{eq:weyl-flow}, we infer the deformation flow
\begin{equation}\label{eq:fourflowgeneral}
\frac{\partial W_{loc}^{(4)}}{\partial t}
=\frac1{4\pi T_0}\int\!\dd^2x\sqq\,e^{-\Phi}
\vev{\cO_{T\bar T}}\big|_{(4),loc},
\qquad W_{loc}^{(4)}\big|_{t=0}=0,
\end{equation}
which we integrate to
\begin{equation}\label{eq:Wloc4app}
	W_{loc}^{(4)}=\frac{t}{4\pi T_0}\int\!\dd^2x\sqq\,e^{-\Phi}
	\vev{\cO_{T\bar T}}\big|_{(4),loc}.
\end{equation}
To simplify the expression \eqref{eq:Wloc4app}, we use integration by parts and neglect the 1-dimensional boundary terms. For an arbitrary function
$f(\Phi)$, integration by parts gives
\begin{align}\label{eq:weightedHessianIBP}
\int\!\dd^2x\sqq\,f(\Phi)
\nabla_\mu\nabla_\nu\Phi\nabla^\mu\nabla^\nu\Phi
=&\int\!\dd^2x\sqq\Big[
f(\Phi)(\Box\Phi)^2
-f(\Phi)R_{\mu\nu}\nabla^\mu\Phi\nabla^\nu\Phi\nonumber\\
&+f'(\Phi)(\nabla\Phi)^2\Box\Phi
-f'(\Phi)\nabla^\mu\Phi\nabla^\nu\Phi
\nabla_\mu\nabla_\nu\Phi\Big],
\end{align}
and
\begin{align}\label{eq:weightedCubicIBP}
\int\!\dd^2x\sqq\,f(\Phi)
\nabla^\mu\Phi\nabla^\nu\Phi\nabla_\mu\nabla_\nu\Phi
=-\frac12\int\!\dd^2x\sqq\Big[
&f(\Phi)(\nabla\Phi)^2\Box\Phi\nonumber\\
&+f'(\Phi)(\nabla\Phi)^4\Big],
\end{align}
up to the omitted boundary terms. Taking $f(\Phi)=e^{-\Phi}(D'(\Phi))^2$ in
\eqref{eq:weightedHessianIBP} and applying
\eqref{eq:weightedCubicIBP} gives
\begin{align}\label{eq:fourderivativegeneral}
	W_{loc}^{(4)}
	=-\frac{\eps c}{192\pi T_0}
	\int\!\dd^2x\sqq\,e^{-\Phi}\Bigg[
	&-\frac{R_{\mu\nu}[\gamma]
		\nabla^\mu\Phi\nabla^\nu\Phi}{F(\Phi)^2}+\left(\frac{E(\Phi)}{F(\Phi)}
	-\frac{3}{2F(\Phi)^2}\right)
	(\nabla\Phi)^2\Box\Phi
	\nonumber\\
	&+\left(\frac{E(\Phi)^2}{8}
	+\frac{E'(\Phi)-E(\Phi)}{2F(\Phi)}
	-\frac{\eps\Lambda}{2F(\Phi)^4}\right)
	(\nabla\Phi)^4\Bigg].
\end{align}
This result is valid for $F(\Phi)\neq 0$ and
$T_0\neq 0$, and therefore excludes the
$\Lambda=k=0$ case. It represents only the
contribution constructed from the two-derivative
local stress tensor following the above auxiliary prescription, rather than the full local
four-derivative sector.\footnote{As follows from
	\eqref{eq:action}, the complete higher-derivative
	sector must be independent of $T_0$, whose explicit
	dependence is confined to the area potential.
	The tension dependence of the partial result above should
	disappear once contributions from the
	four-derivative stress tensor are included.}
Nevertheless, for $\eps\Lambda=-1$, the contributions
to the four-derivative trace flow involving the stress
tensor generated by $W_{loc}^{(4)}$ and by the explicit
non-local term \eqref{eq:nonlocal-main} are asymptotically
subleading. The above calculation thus yields the
leading asymptotic local four-derivative contribution
\eqref{eq:fourderivative}.
For $\Lambda=0$, $k=\eps$, these contributions are
instead of the same asymptotic order, such that
\eqref{eq:fourderivativegeneral} only provides the
power-counting estimate \eqref{eq:fourderivativeflatasym}.

\section{Derivation of the action at a fluctuating cutoff}\label{app:bulk}
We give some extra detail regarding the calculation of the exact fluctuating-cutoff action \eqref{eq:bulk-fluct}.
We use the warped metric \eqref{eq:warp} and place the EOW brane at $\rho=\tilde\rho(x)$.
The determinant of the induced metric \eqref{eq:gfluct} and the unit outward normal are
\begin{align}\label{eq:graphnormal}
 \sqrt{|g|}&=e^{2A}\sqq\sqrt{1+\eps e^{-2A}(\nabla\tilde\rho)^2},\nonumber\\
 n^\rho&=\frac1{\sqrt{1+\eps e^{-2A}(\nabla\tilde\rho)^2}},\qquad
 n^\mu=\frac{-\eps e^{-2A}\gamma^{\mu\nu}\partial_\nu\tilde\rho}
 {\sqrt{1+\eps e^{-2A}(\nabla\tilde\rho)^2}}.
\end{align}
We require the induced metric
to remain non-degenerate and of the chosen signature, i.e. $1+\eps e^{-2A}(\nabla\tilde\rho)^2>0$. With these, the trace of the extrinsic curvature is calculated as $K=\nabla_Mn^M$. We obtain
\begin{align}\label{eq:graphK}
 \sqrt{|g|}K=\sqq\Bigg[&2e^{2A}\dot A
 +\frac{\eps\dot A(\nabla\tilde\rho)^2}
 {1+\eps e^{-2A}(\nabla\tilde\rho)^2}-\eps\Box\tilde\rho+\frac{e^{-2A}\nabla^\mu\tilde\rho\nabla_\mu((\nabla\tilde\rho)^2)}
 {2(1+\eps e^{-2A}(\nabla\tilde\rho)^2)}\Bigg].
\end{align}
Using \eqref{eq:identity}, the Einstein--Hilbert action up to the cutoff is
\begin{equation}\label{eq:EHfluct}
 S_{EH}=\frac1{16\pi G}\int\!\dd^2x\sqq
 \left[\tilde\rho R_\gamma-2\eps e^{2A}\dot A\right]\Big|_{\rho=\tilde\rho}.
\end{equation}
As in section \ref{sec:geometries}, we choose the lower
integration limit so that its contribution to the
Einstein--Hilbert term vanishes. The Gibbons--Hawking contribution is $\eps/(8\pi G)$ times the integral of \eqref{eq:graphK}, and the tension contribution is $-\eps T_0/(8\pi G)$ times the area in \eqref{eq:graphnormal}. Their sum gives \eqref{eq:bulk-fluct}. The $\Box\tilde\rho$ term in \eqref{eq:graphK} integrates to a total derivative and is thus discarded. 

\section{$T\bar T$-like deformed Liouville gravity}
\label{app:deformed-Liouville}

Adopting the matter/gravity split of section \ref{app:split} for the $\varepsilon \Lambda=-1$ cases, we argued that the gravitational sector is given by a $T\bar{T}$-like deformed Liouville theory that extends the integrated Weyl anomaly into the bulk and which represents the boundary analogue of the bulk result of section \ref{sec:fluct}. The full boundary theory for $\eps \Lambda=-1$ can thus be interpreted as a $T\bar{T}$-deformed CFT coupled to $T\bar{T}$-like deformed Liouville gravity, obeying the trace flows \eqref{eq:weylflowT01hat} and \eqref{eq:gravitytraceflow} respectively.

We saw in section \ref{subsec:anomaly-seed} that, given the definitions \eqref{eq:WWCFTnotation}, the choice of split \eqref{eq:mattergravity} reduces asymptotically to the Liouville description of the integrated Weyl anomaly, given in \eqref{eq:WCFTT0L}. In particular, the gravitational action $\hat{S}[\gamma,\sigma]$ reduces to the Liouville action \eqref{eq:liouville}. Since $\tilde{t}=t\epsilon^2$, the asymptotic limit is also equivalent to the undeformed limit $\tilde{t}\rightarrow 0$. Previously we have inferred $\hat{S}[\gamma,\sigma]$ directly from \eqref{eq:eff}, which was obtained by solving the $T\bar{T}$-like trace flow \eqref{eq:weyl-flownew} in a derivative expansion. Here we determine the gravitational sector $\hat{S}[\gamma,\sigma]$ by solving the $T\bar{T}$-like trace flow \eqref{eq:gravitytraceflow} in an asymptotic expansion, or equivalently expanding in the deformation coupling $\tilde{t}$.
For simplicity, we choose to expand around the $\sigma=0$ NBC/CBC saddles discussed in section \ref{subsec:boundarysaddles}, whose tension value is
\begin{equation}\label{eq:tensionasymp}
	\eps\Lambda=-1:\qquad
	T_0=\sqrt{1+\eps k\epsilon^2}
	=1+\frac{\eps k}{2}\epsilon^2
	-\frac{k^2}{8}\epsilon^4+O(\epsilon^6).
\end{equation}
In terms of the rescaled deformation coupling, we have
\begin{equation}
	T_0=\sqrt{1-ck\tilde t/3},\qquad
	\alpha=\frac{\sqrt{1-ck\tilde t/3}-1}{2\tilde t}.
\end{equation}
We thus use a perturbative expansion ansatz for the gravitational action and stress-tensor
\begin{equation}
	\hat S=\sum_{n\ge0}\tilde t^n\hat S^{(n)}, \qquad 
	t_{\mu\nu}=\sum_{n\ge0}\tilde t^n t^{(n)}_{\mu\nu}, 
\end{equation}
with the undeformed action and corresponding stress-tensor given by 
\begin{equation}\label{eq:dSseed}
	\hat S^{(0)}=\frac c{48\pi}\int\!\dd^2x\sqq
	\left[\sigma R_\gamma+\frac12(\nabla\sigma)^2-2ke^\sigma\right],
\end{equation}
and
\begin{equation}\label{eq:dSseedstress}
	t^{(0)}_{\mu\nu}=\frac c{12}\Big[\tfrac12\nabla_\mu\sigma\nabla_\nu\sigma
	-\tfrac14\gamma_{\mu\nu}(\nabla\sigma)^2
	+ke^\sigma\gamma_{\mu\nu}
	+\gamma_{\mu\nu}\Box\sigma-\nabla_\mu\nabla_\nu\sigma\Big].
\end{equation}
This solves the trace flow \eqref{eq:gravitytraceflow} at zeroth order
\begin{equation}
	t^{(0)\mu}{}_{\mu}=\frac c{12}\Box\sigma+\frac{ck}{6}e^\sigma.
\end{equation}
The first order correction is
\begin{equation}\label{eq:dSfirsttrace}
	t^{(1)\mu}{}_{\mu}=e^{-\sigma}\cO^{(0)}_{t\bar t}
	+\frac{ck}{6}(1+e^{-\sigma})t^{(0)\mu}{}_{\mu}
	-\frac{c^2k^2}{72}(1+e^{-\sigma}),
\end{equation}
where the seed deforming operator can be written as
\begin{align}\label{eq:dSseedoperator}
	\cO^{(0)}_{t\bar t}=\left(\frac c{24}\right)^2\Big[&
	\tfrac12(\nabla\sigma)^4+2(\nabla\sigma)^2\Box\sigma
	-4(\Box\sigma)^2+4\nabla_\mu\nabla_\nu\sigma\nabla^\mu\nabla^\nu\sigma\nonumber\\
	&-4\nabla_\mu\sigma\nabla_\nu\sigma\nabla^\mu\nabla^\nu\sigma
	-8ke^\sigma\Box\sigma-8k^2e^{2\sigma}\Big].
\end{align}
Following the prescription of appendix
\ref{app:derivative}, which must be supplemented
by an appropriate non-local completion, we obtain the following
contribution to the gravitational action\footnote{See also appendix D of \cite{Callebaut:2025thw}.}
\begin{align}\label{eq:dSfirstaction}
	\hat S[\gamma,\sigma]=&\hat S^{(0)}+\frac{c\epsilon^2}{48\pi}
	\int\!\dd^2x\sqq\Bigg[-\frac{\eps k}{2}(1-e^{-\sigma})R_\gamma
	+\frac12\hat E_2(\sigma)(\nabla\sigma)^2+\frac{\eps k^2}{2}(e^\sigma-e^{-\sigma}+1)\nonumber\\
	&-\frac{\eps e^{-\sigma}}{32}\Big((\nabla\sigma)^4
	-4\Box\sigma(\nabla\sigma)^2-8R_{\mu\nu}[\gamma]\nabla^\mu\sigma\nabla^\nu\sigma\Big)\Bigg]+\text{non-local }+O(\epsilon^4).
\end{align}
Here we defined $\hat E=1+\epsilon^2\hat E_2+O(\epsilon^4)$. The following explicit non-local contribution is required at two derivatives
\begin{equation}
	-\frac{\eps ck\epsilon^2}{96\pi}\int\!\dd^2x\sqq\,
	e^{-\sigma}(\nabla\sigma)^2\Box^{-1}R_\gamma.
\end{equation}
The kinetic function $\hat{E}_2$ and the full non-local completion are left undetermined by \eqref{eq:dSfirsttrace}.
Using \eqref{eq:hatD-general}--\eqref{eq:hatV-general} and thus
\begin{align}\label{eq:dSfirstcoefficients}
	\hat D(\sigma)&=\sigma-\frac{\eps k\epsilon^2}{2}(1-e^{-\sigma})+O(\epsilon^4),\nonumber\\
	\hat V(\sigma)&=-2ke^\sigma
	+\frac{\eps k^2\epsilon^2}{2}(e^\sigma-e^{-\sigma}+1)+O(\epsilon^4),
\end{align}
we see that the result \eqref{eq:dSfirstaction} matches the first subleading order in the asymptotic expansion of \eqref{eq:dSgravity},
as well as the asymptotically leading four-derivative and non-local contributions, given by \eqref{eq:fourderivative} and \eqref{eq:nonlocal-main} respectively.
This extends the AdS analysis of \cite{Callebaut:2026hso} to dS/CFT.

\bibliographystyle{JHEP}
\bibliography{referencesdynamicalboundaries}
\end{document}